# From Black Box to Glass Box:
## Explaining and Verifying Policy Effects in a Computable General Equilibrium Model of Korea

**Ji-Won Park[a],† and Woosung Kim[b],†**

[a] School of Business Administration and Economics, University of Ulsan · [b] Gyeonggi Research Institute · † Co-corresponding authors: Ji-Won Park, jp429@cornell.edu; Woosung Kim, woosungkim@gri.re.kr

## Highlights

- We open the black box with a computation chain that traces results to source data
- A simulated ₩10 trillion transfer cuts domestic real investment by ₩8.755 trillion
- The model uses a negative saving share for additional income, so recipients save less
- The chain reproduces the full model’s results within tolerance in 56 new cases
- Omitting a different equation can reverse the sign of the same path’s contribution

## Abstract

Computable general equilibrium (CGE) models are widely used in policy analysis but are often called “black boxes.” Prices, output, and income are determined jointly. This makes it difficult to see how data and assumptions shape policy effects. We propose a method that links the model’s equations in the order of calculation. We then trace policy results back through this computation chain to coefficients and source data. Using Korean data for 2020, we build a social accounting matrix and a static national CGE model. In our simulation, the central government transfers 10 trillion won to households in the lowest income quintile without additional financing. Real investment in domestically produced goods falls by 8.755 trillion won. Both the central government and the recipient households save less, leaving fewer funds for investment. The model applies the recipients’ negative average saving share in the benchmark year (−0.411) to additional income. Their net savings therefore fall even as their income rises. We examine two household saving rules, each with foreign savings either fixed or allowed to adjust. With the “Other” goods market equation omitted, each of the four models has exactly one economically admissible equilibrium for every transfer from 0 to 10 trillion won. In the base case, changing the omitted equation leaves the investment response unchanged within numerical tolerance. Yet the contribution assigned to the same transmission path changes sign. Turning the “black box” into a “glass box” helps us explain why results change with data and assumptions and test when these explanations hold.

## 1. Introduction

Computable general equilibrium (CGE) models are widely used to analyze how economic policies affect production, consumption, income, and prices (Johansen, 1960; Shoven and Whalley, 1992; Hosoe et al., 2010; Dixon and Jorgenson, 2013; Piyajitmetta and Puttanapong, 2025). In these models, prices, production, and income are determined together. Therefore, it is not easy to explain the paths through which a policy effect arises, even after the effect is calculated. CGE models are often called “black boxes” because the relationship between a policy and its results is hard to see (Devarajan and Robinson, 2002).

Several methods have been proposed to understand the structure of CGE models and to explain policy results. Britz and van der Mensbrugghe (2018) emphasized that documentation and code comments should be carefully written and maintained to prevent a model from becoming a black box to its users. Van der Mensbrugghe (2018) reimplemented the standard GTAP model, originally written in GEMPACK, in GAMS and compared the results of the two programs. He changed how foreign savings adjust and explained why the welfare effects of trade liberalization differ across regions.

Other studies have used the equations of a model to explain how policy effects arise. To find where the change in a variable of interest comes from, Pearson et al. (2002) analyzed how much each term of an equation contributes to that change. Dixon and Rimmer (2010) described how policy effects were explained in ORANI, a multisectoral general equilibrium model of the Australian economy, using a reduced model that summarizes its main economic relationships.

These studies have made CGE models more transparent and have helped us understand policy results. However, we still need to trace a policy result back to the source data through the equations and coefficients of a model. We also need to examine how the coefficients were obtained and under which assumptions they are used. For example, the household saving equation shows the saving share, but the equation alone does not tell us which data were used, how the share was calculated, or why the same share should apply to additional income.

The total policy effect alone may not show effects that work in opposite directions within it (Lee and Park, 2026). The method used to divide a policy effect into several factors can affect how the result is interpreted. Harrison et al. (1999) analyzed the welfare effects of trade liberalization and changed the order in which several exogenous shocks were applied. The total welfare change was the same, but the contribution assigned to some shocks changed sign. A single policy also affects the economy through several paths. Even when the total effect of a single policy is the same, could the contribution assigned to the same path differ depending on how the total effect is divided among the paths?

In this paper, we propose a method to open the black box of CGE models. The method traces which equations and data a policy result comes from. In our model, prices, production, and income are determined together, but the relationships among the equations allow the calculation of the equilibrium to be divided into several steps. The equations of the model are linked so that the values obtained in one step are used in the next. We call this sequence a “computation chain.” The equilibrium is found by following the computation chain. The policy result is then traced back to the source data through the equations and coefficients used to obtain it.

To do this, we extend the 2020 input–output tables of Korea to build a social accounting matrix (SAM) in which households are divided into five income quintiles. A static national CGE model is then calibrated to these data. The accounts of the SAM are designed based on the interregional SAM of Kim and Ga (2024). The source and allocation basis of each transaction are recorded in a transaction ledger.

Suppose that the central government transfers a total of 10 trillion won, without additional financing, to the 20% of households with the lowest income (the first income quintile, Q1). We focus on this policy experiment and answer the following six questions. The first three questions concern how the policy effect arises, and the other three concern how far the results and their explanations can be verified.

① How was the saving share of Q1 households obtained, and what data were used?

② Whose savings changed and by how much, and how did price adjustment affect domestic real investment?

③ How does the effect of the same transfer on domestic real investment change with the household saving rule or the way foreign savings adjust?

④ Under the same conditions, does an economically admissible equilibrium exist, and is it the only one?

⑤ In new cases with different policies or parameters, do the values obtained in advance with the computation chain agree with those obtained by solving the full model separately?

⑥ Does the contribution assigned to the same path change with how the variables are grouped or which equation is omitted in solving the model, even if the total investment response is the same?

Through these six questions, we aim to turn the “black box” of CGE models into a “glass box.” Researchers can follow the computation chain to trace which data and assumptions a policy result comes from and verify under which conditions the explanation of that result holds. They can also find the data and assumptions that strongly affect the policy result and decide what should be improved first.

Section 2 uses the six questions to compare how far previous studies and this paper explain and verify policy results. Section 3 describes how we built the SAM and the CGE model for Korea and how we designed the policy experiments. Section 4 presents the method for tracing and verifying policy results along the computation chain. Section 5 presents the results of the policy experiments and the verification, and Section 6 discusses the contributions of this paper and directions for future research.

# 2. Related literature and the scope of explanation

Various attempts have been made to open the black box of CGE models. Researchers have made the data and code of their models public so that others can reproduce the calculations. They have followed the equations of a model to explain how policy effects are transmitted. Other studies have changed data and assumptions to compare policy results, or have examined whether the equilibrium obtained from a model is the only one.

Section 2.1 examines how far previous studies have opened the black box of CGE models and what still needs to be checked. Section 2.2 explains how this paper answers the six questions presented in the introduction.

## 2.1. Achievements of existing methods and remaining tasks

To recalculate a policy effect, we need to know which data and programs were used and which variables were fixed or adjusted (Cantele et al., 2021). To explain why the effect arises, we need to examine through which equations and data the policy change leads to the result (Horridge and Pearson, 2011).

Table 1 compares how far 14 existing methods and this paper address the six questions in the introduction. Panel (a) covers the calculation and transmission of policy effects, and panel (b) covers comparisons of data and assumptions and the calculation and verification of equilibria. Each column shows which of the six questions a method addresses. Each row shows how far previous studies and this paper have examined the same question. The last column of each panel shows which questions this paper addresses. The symbol ● means that a question is addressed directly, △ means that related content is addressed but the object or scope differs, and — means that a question is outside the scope of comparison.

The row “② Calculation and transmission of results” in Table 1(a) and (b) shows that 13 of the 14 existing methods address this question directly. Pyatt and Round (1979) divided the multiplier effects of a SAM into transfers within groups of accounts, transmission between groups, and the circular flow of income. Defourny and Thorbecke (1984) used a SAM of Korea to calculate through which paths and by how much a change in one account is transmitted to another. Robinson and Roland-Holst (1988) and Böhringer et al. (2003) showed that even the direction of the change in production or sales can differ when factor constraints and price adjustment are considered.

Other methods explain policy effects using the equations of a model. Pearson et al. (2002) identified the equations related to a variable of interest and analyzed how much each term contributes to the change in that variable. Adams (2003) and Dixon and Rimmer (2010) used reduced models that summarize the main relationships of a large model, and Karney et al. (2025) used an analytical model to obtain the effect of each factor that determines the carbon leakage rate.

The influence of data and assumptions on policy results can be examined by analyzing the same policy under different conditions (question ③). Hosoe (2014) updated past input–output tables of Japan and compared the policy effects obtained from the updated tables and from the actual table. The two effects were generally closer when a more recent table and more detailed data were used.

Van der Mensbrugghe (2018) showed why the welfare effects of trade liberalization differ across regions depending on how foreign savings adjust. The increase in world welfare remained 0.18%, to two decimal places, when the adjustment of foreign savings was changed, but the welfare change in North America moved from −0.04% to +0.02%. Britz and van der Mensbrugghe (2018) used CGEBox and compared the results of changing the assumptions of a model one at a time with those of changing several assumptions together.

The order in which an equilibrium is calculated helps us understand how the model works. Alvarez and Lucas (2005) and Zhang (2023) first set factor prices to obtain prices and quantities demanded, and then adjusted the factor prices so that factor demand and supply match. Caliendo and Parro (2015) assumed wage changes in each country, obtained sectoral prices, expenditure shares, and total expenditure, and then adjusted wages so that the trade balance condition is met. We have to check separately whether the equilibrium obtained in this way is the only one (question ④). Alvarez and Lucas (2005) proved the existence and uniqueness of an equilibrium under certain conditions. Bobka et al. (2026) linked a CGE model with an energy model and showed that multiple equilibria can appear when the scaling factor of the demand passed to the energy model is raised.

Then, what should be checked to open the black box of CGE models further? In the rows “① From source data to coefficients,” “⑤ Reproduction of calculations in new cases,” and “⑥ Comparison of conventions for path contributions” in Table 1, all 14 existing methods are marked △ or —.

First, we need to trace the coefficients used in a model back to the source data. In the base case of this paper, the central government transferred 10 trillion won to Q1 households. Central government savings fell by 9.447 trillion won. However, the net savings of the Q1 households that received the transfer also fell, by 4.189 trillion won (Section 5.1). This is because their average saving share in the benchmark year is negative and the model applies this share to additional income. To know why this share is negative, we start from the saving equation, go back to the transaction values in the SAM, and then to the source data and allocation rules used to divide household income among the quintiles (question ①).

Next, we need to check whether the computation chain used to explain a policy result can also predict the results of the full model for other policies. In the column “Implementation and checking of the standard GTAP model” in Table 1(b), ② is marked ● and ⑤ is marked △. Van der Mensbrugghe (2018) checked the results by solving the same model in GAMS and GEMPACK. In this paper, the policy effect in a new case is first obtained with the computation chain. The full model is then solved separately, and the two results are compared (question ⑤).

Finally, we need to examine the conditions under which the contribution of a path to a policy effect changes. In the trade liberalization experiment of Harrison et al. (1999, Table 2), the total welfare change in North America was the same even when the order of removing import barriers was changed. However, the contribution assigned to the removal of import barriers among the member countries of Asia-Pacific Economic Cooperation changed sign. In this paper, we consider a single policy in which the central government transfers 10 trillion won to Q1 households. For the same policy equilibrium, we examine whether the contribution assigned to the same path changes with how the variables are grouped or which equation is omitted in solving the model (question ⑥).

In this way, we start from a single policy result and follow the computation chain to trace the equations, coefficients, and source data that produced it. We then verify whether the same policy result has the same explanation.

# Table 1. Comparison of existing methods of explanation and this paper

● Question addressed directly  △ Related content addressed, but the object or scope differs  — Outside the scope of comparison

## (a) Calculation and transmission of policy effects

| Method | SAM multiplier decomposition and structural path analysis | Jacobian multiplier decomposition | Before and after price adjustment | Decomposition by equation term | Reduced model | Effect decomposition in an analytical model | Decomposition by exogenous shock | This paper |
| --- | --- | --- | --- | --- | --- | --- | --- | --- |
| Main references | Pyatt and Round (1979)<br>Defourny and Thorbecke (1984) | Robinson and Roland-Holst (1988) | Böhringer et al. (2003) | Pearson et al. (2002)<br>AnalyseGE | Adams (2003) | Karney et al. (2025) | Harrison et al. (1999) | Sections 3–5 |
| ① From source data to coefficients | △ | △ | △ | △ | △ | △ | — | ● |
| ② Calculation and transmission of results | ● | ● | ● | ● | ● | ● | ● | ● |
| ③ Role of assumptions | ● | ● | ● | △ | △ | ● | — | ● |
| ④ Existence and global uniqueness of the solution | ●[a] | — | — | — | — | — | — | ●[d] |
| ⑤ Reproduction of calculations in new cases | — | — | △ | △ | △ | △ | △ | ● |
| ⑥ Comparison of conventions for path contributions | △ | — | — | — | — | △ | △ | ● |

## (b) Comparison of data and assumptions, and calculation and verification of equilibria

| Method | Updating of input–output tables | Implementation and checking of the standard GTAP model | Comparison of model structures | Sequential calculation and proof of uniqueness | Sequential calculation of a trade model | Adjustment of factor prices | Linked model | This paper |
| --- | --- | --- | --- | --- | --- | --- | --- | --- |
| Main references | Hosoe (2014) | van der Mensbrugghe (2018) | Britz and van der Mensbrugghe (2018), CGEBox | Alvarez and Lucas (2005) | Caliendo and Parro (2015) | Zhang (2023) | Bobka et al. (2026) | Sections 3–5 |
| ① From source data to coefficients | △ | △ | △ | △ | △ | △ | — | ● |
| ② Calculation and transmission of results | △ | ● | ● | ● | ● | ● | ● | ● |
| ③ Role of assumptions | ● | ● | ● | ● | ● | △ | △ | ● |
| ④ Existence and global uniqueness of the solution | — | — | — | ● | — | —[b] | △[c] | ●[d] |
| ⑤ Reproduction of calculations in new cases | △ | △ | — | △ | — | — | △ | ● |
| ⑥ Comparison of conventions for path contributions | — | — | — | — | — | — | — | ● |

Note: The symbols indicate the scope confirmed in each reference. This paper is shown in the last column of (a) and (b). The criteria for comparing the six questions are given in Section 2.2.

[a] When the accounting multiplier matrix of Pyatt and Round (1979) exists, the linear accounting equations have one solution for given external inflows.

[b] Zhang (2023) mentioned uniqueness but did not present a proof.

[c] Bobka et al. (2026) followed the solution that continues from the benchmark point. Their certification around interior solutions is limited by floating-point errors.

[d] For the system that is defined by the stored coefficients and omits the “Other” goods market equation, we certified that there is exactly one equilibrium for each transfer from 0 to 10 trillion won. This covers four models that combine the two closures with and without the saving response, while the household-to-government payment response is maintained. The residual of the omitted equation is positive over the whole interval (see Section 4.3).

## 2.2. The computation chain and the six questions

Why did the net savings of Q1 households fall when they received the transfer, and how was this change reflected in domestic real investment? Fig. 1 uses the case in the previous section to show how we answer the six questions in the introduction.

First, we trace the coefficients of the model back to the source data (question ①). The average saving share of Q1 households is obtained by dividing their net savings in the benchmark year by their total receipts. Both values can be found in the SAM. The transaction ledger shows the source of each value and how household income was divided among the quintiles. The baseline model applies this average saving share to additional income.

Next, we follow the computation chain to obtain domestic real investment (question ②). The closure of a model specifies which variables are fixed and which are adjusted (Lofgren et al., 2002; Hosoe et al., 2010). In the baseline closure, the exchange rate is fixed and foreign savings adjust.

A candidate value for the rate of return on capital is first set to obtain goods prices. These prices are then used to calculate output by industry and institutional income. Nominal investment funds are obtained by adding foreign savings to the savings of households, enterprises, and governments and accounting for the consumption of fixed capital and inventory adjustments. Dividing these funds by the investment price index gives domestic real investment, that is, real investment in domestically produced goods.

If the demand for and supply of capital do not match, the rate of return on capital is adjusted and the calculation is repeated. In the fixed-foreign-savings closure, the exchange rate is adjusted as well. This computation chain shows the steps for finding the static equilibrium and does not describe how the economy adjusts over time.

We introduce an intermediate state, State A, to examine the effect of price adjustment. In the base case, 10 trillion won is transferred, but the rate of return on capital is fixed at its pre-transfer level. Labor demand and supply are equal, while a difference between capital demand and supply is allowed. Goods prices remain at their pre-transfer levels. The change in investment from the benchmark equilibrium to State A is the fixed-price effect, and the change from State A to the policy equilibrium is the price-adjustment effect (Section 4.1).

To examine the role of each assumption, we change the household saving rule or the adjustment of foreign savings (question ③). In each setting, the income and expenditure of every account are balanced, and the equilibria before and after the transfer are calculated again. The changes in domestic real investment for the same transfer of 10 trillion won are then compared (Section 4.2).

We then examine whether another equilibrium exists under the same conditions (question ④). With the coefficients kept at their stored values, the existence and uniqueness of the equilibrium are checked in the system that omits the “Other” goods market equation. The check covers four models that combine the two closures with and without the household saving response, and all transfers from 0 to 10 trillion won. The whole range in which economically admissible solutions can lie is examined using mathematical arguments and interval arithmetic (Moore, 1966). The solution is then substituted into the “Other” goods market equation, and the sign of the residual is checked separately (Section 4.3).

We test whether the computation chain can predict the results of new cases (question ⑤). For each case with a different policy or parameter, the indicators and tolerances for comparison are set, and the predicted values are recorded. If no predicted value is obtained at first, the method of finding the solution is improved and the prediction is made again. The full model is then solved separately, and the results are compared with the predicted values (Section 4.4).

Finally, consider the path from the income of Q1 households through the rate of return on capital and enterprise income to domestic real investment. When the total change in investment is divided among paths, the amount by which each path increases or decreases investment can be expressed in money. This amount is the contribution assigned to the path. If the total change in investment is the same, is the contribution assigned to this path also the same? To answer this question, we compare the contribution of the same path when the grouping of the variables or the omitted equation is changed (question ⑥). We also examine the case in which only the form of an equation is changed, while the solution and the grouping of variables are kept the same.

In question ②, we divide the change in domestic real investment caused by the 10 trillion won transfer into a fixed-price effect and a price-adjustment effect. In question ⑥, we use a linear approximation of the change in investment near the benchmark equilibrium and divide it among paths (Section 4.5).

The lower part of Fig. 1 shows how the calculated values and their interpretation are checked. The values are independently recalculated using the original equations and input data, and the two sets of results are compared. Artificial intelligence (AI) is used to reduce the time and cost of reviewing the interpretation. An AI agent writes claims for review about income changes, path contributions, and data sources, and code checks their numbers, units, and permitted ranges. An AI agent that did not take part in the writing then compares each claim with the calculated results, the definitions of the variables, and the source records. Corrected claims are reviewed again. Section 4.4 and Online Appendix SI3.6 show how researchers can check the calculated values and their interpretation directly with the tables and equations, without AI.

The next section describes how we built the SAM and the CGE model for Korea and how we designed the policy experiments.

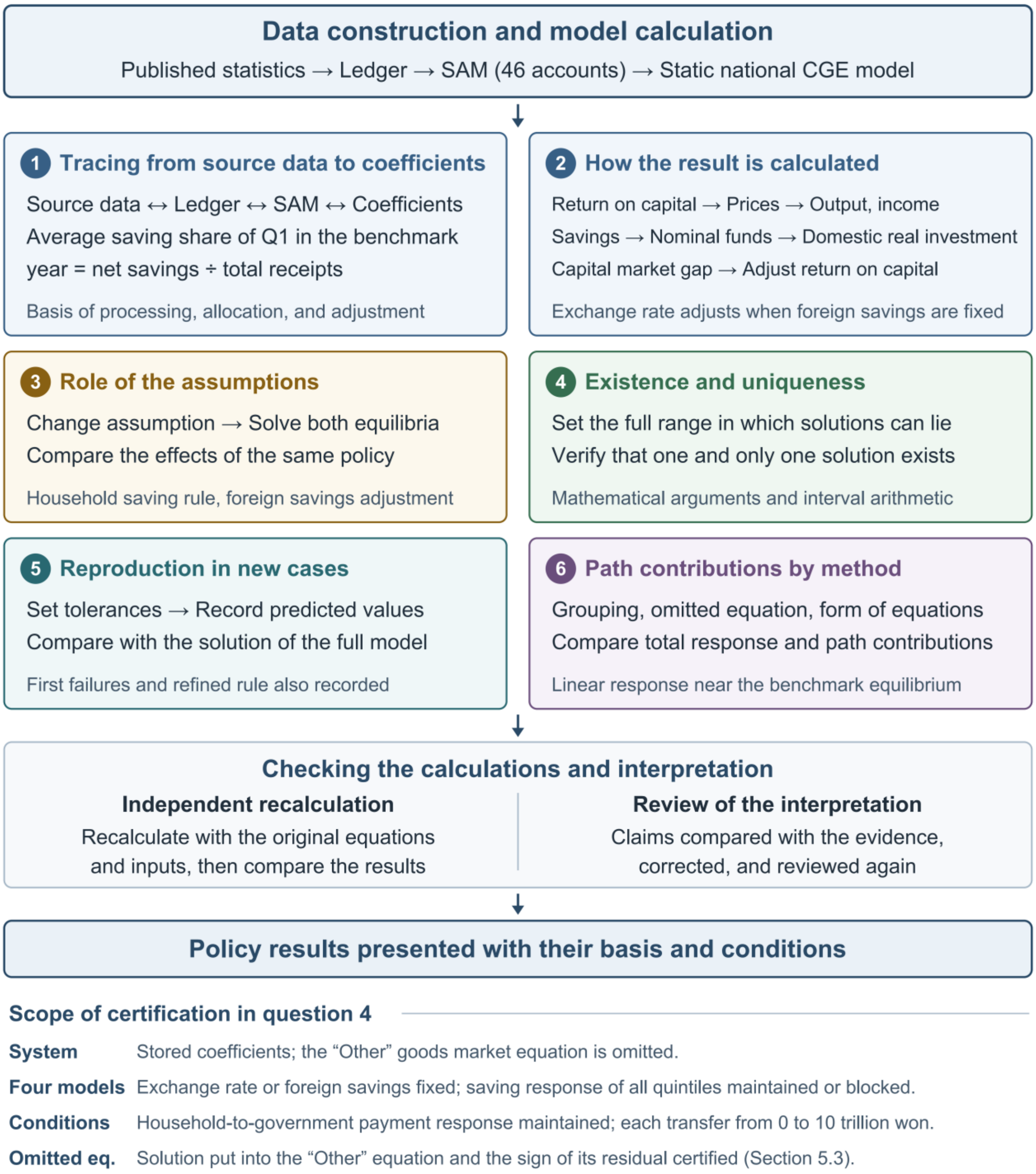

**Fig. 1. Six questions for tracing and verifying a policy result.** The numbers in the boxes correspond to the question numbers in the introduction and Table 1. Questions ①–③ examine which data and assumptions a policy result comes from and how it was calculated. Questions ④–⑥ check the existence and uniqueness of the equilibrium, the reproduction of calculations in new cases, and how the contributions of paths change with the method of calculation. The lower part shows how the values are independently recalculated and compared, and how their interpretation is reviewed against the equations and data.

## 3. Data, model, and policy experiments

This section introduces the data, model, and policy experiments used to answer the questions above. We first describe the account design taken from the SAM of Kim and Ga (2024) and the parts we changed, and then explain how the SAM was built from 2020 data (Section 3.1). Next, we examine how these data are connected to the production, consumption, and saving rules and to the market adjustments of the model (Section 3.2). Finally, we set the conditions for comparison and the scope of verification for the household transfer experiments (Section 3.3).

### 3.1. Extending the input–output tables and building the SAM

Using 2020 data, we built a national SAM for Korea based on the account design of Kim and Ga (2024). Their study used the 2015 regional input–output tables to build an interregional SAM that distinguishes Gyeonggi Province from the rest of the country. Transactions among institutional sectors were constructed from the national accounts. Households were divided into income quintiles using the income, consumption, and non-consumption expenditure shares in the Household Income and Expenditure Survey. We adopted their account design, which links industry transactions with the income and expenditure of institutional sectors. This link lets us trace how transfers affect household income, consumption, and savings and, in turn, the funds available for investment. Data from the Survey of Household Finances and Living Conditions were then used to allocate income by source, and the data and allocation basis of each cell were linked through a transaction ledger. The construction rules are compared with those of the previous study in Online Appendix SI1.

Production and use were constructed by aggregating the 2020 regional input–output tables of the Bank of Korea into 33 national sectors. Income and transfer transactions among households, enterprises, governments, and the rest of the world, which do not appear in the input–output tables, were linked through the income accounts by institutional sector in the national accounts. The total payments and receipts of each institution confirmed in the data were kept. Because some transactions by counterpart institution were not available, they were estimated to match the two totals using the iterative proportional adjustment method (RAS), which alternately matches the row and column totals. The method of balancing the accounts is based on previous studies of matrix adjustment (Bacharach, 1970; Robinson et al., 2001; Junius and Oosterhaven, 2003; Lenzen et al., 2007; Temurshoev et al., 2013). The scope of application and the detailed procedures are given in Online Appendix SI1.

Household income was allocated using household-level data from the 2021 Survey of Household Finances and Living Conditions. The income reference year of this survey is 2020. The quintile shares for each income source were calculated using the survey weights, and these shares were used as allocation keys to divide the corresponding total in the national accounts. The quintiles follow the official income quintile codes of the survey. They are defined at the household level by current household income and are not equivalized by household size.

The 2020 Household Income and Expenditure Survey was used for the distribution of consumption among the quintiles. Household consumption by commodity was constructed by linking consumption by purpose in the national accounts, consumption by commodity in the input–output tables, and the quintile shares in the household survey. The totals by commodity and by consumption purpose were matched together in this process, and consumption by quintile was obtained as a result of the allocation. Because the two household surveys are not linked at the household level, they were used after their classifications and totals were matched.

The SAM for data construction has 45 accounts. In the SAM for model input, the government is divided into central and local governments, which gives 46 accounts. Social security funds are included in the central government. In addition, imports included in the use of each commodity were moved to the external payments of each purchaser to distinguish the use of domestic goods from payments for imports.

The adjustments for model input were recorded in a separate adjustment ledger. The basis and data sources for dividing government transactions between central and local governments are given in Online Appendix SI1.3.

The data and the basis of the adjustments were kept in the transaction ledger. Each transaction row records the receiving and paying accounts, the transaction type, the amount, the source file and item, and the allocation key. Each amount is classified, by how it was constructed, as a total fixed from the source data (H), allocation by key (K), a constructed estimate (B), an assumption (A), or a residual (R). Each SAM cell is the sum of its transaction rows. Therefore, a calibrated coefficient of the model can be traced through the SAM cell and the transaction rows back to the source data. The total receipts and payments of each account were checked, and the sums of the transaction rows were compared with the cell values and the specified totals.

With the initial SAM and the aggregated keys, the 46-account SAM used in the analysis can be recalculated. The same survey data from MDIS are needed to obtain the allocation shares again from household-level income. The role of each data source, the allocation rules, and the checks of the constructed SAM are given in Online Appendix SI1.

Allocating household receipts across quintiles requires assumptions because the national accounts and household surveys differ in their coverage and definitions of income. The net savings of each household quintile were constructed as the residual obtained by subtracting consumption and other payments from total receipts. Therefore, net savings can differ depending on the rule for dividing income among the quintiles, even if the totals for all households are the same. To examine how this allocation rule affects the saving shares and the policy results, we constructed two SAMs from the same source data and quintile classification. The data used in the main analysis are called the “benchmark SAM,” and the data with a different allocation rule are called the “comparison SAM.”

In the benchmark SAM, an income matrix was formed by allocating the amount of each of five income sources to the five quintiles according to its allocation key. The initial allocation shares of capital income reflect the quintile shares of business income and property income in equal parts. The income matrix was then adjusted, with the total of each source unchanged, so that each quintile’s share of total receipts equals its share of current income in the household survey (Eq. (S5) in the Online Appendix).

The comparison SAM does not specify total receipts by quintile in advance but applies the corresponding allocation key to the total of each income source. Capital income is allocated in two parts. Mixed income is allocated in proportion to each quintile’s share of business income, and the remaining operating surplus is allocated in proportion to each quintile’s share of owner-occupied housing assets. Therefore, the comparison of the two SAMs reflects the differences in both the basis for allocating total receipts and the allocation shares of capital income. The results of the policy experiments with each SAM are compared in Section 5.2.

Table 2 shows the benchmark SAM used in the model. We grouped the 46 accounts into nine, with one account for Q1 households and another for households in Q2–Q5. Q1 households received 69.2 trillion won in total but spent 77.9 trillion won on domestically produced goods alone. Subtracting this expenditure and other payments of 19.7 trillion won from total receipts gives net savings of −28.4 trillion won.

**Table 2. Benchmark SAM of Korea, 2020 (nine accounts)**

| Receipts ↓ Payments → | Industries | Factors | Q1 | Q2–Q5 | Enterprises | Central govt. | Local govts. | Capital and inventories | Rest of the world | Total receipts |
|---|---|---|---|---|---|---|---|---|---|---|
| **Industries** | 2,031.4 | — | 77.9 | 811.9 | — | 184.9 | 164.7 | 570.2 | 716.3 | 4,557.2 |
| **Factors** | 1,444.0 | — | — | — | — | — | — | — | 0.9 | 1,444.9 |
| **Q1** | — | 13.3 | — | — | 21.2 | 26.9 | 5.6 | — | 2.2 | **69.2** |
| **Q2–Q5** | — | 1,076.1 | — | — | 248.8 | 167.0 | 34.6 | — | 30.3 | 1,556.8 |
| **Enterprises** | — | 352.7 | 4.6 | 136.8 | — | 27.3 | 0.3 | — | 21.0 | 542.7 |
| **Central govt.** | 112.4 | 1.0 | 6.3 | 304.4 | 90.7 | — | — | — | 4.6 | 519.4 |
| **Local govts.** | 78.7 | 0.1 | 0.3 | 16.2 | 10.6 | 110.3 | — | — | 0.3 | 216.6 |
| **Capital and inventories** | 423.3 | — | **−28.4** | 187.0 | 147.3 | −2.1 | 11.4 | 6.8 | −89.7 | 655.8 |
| **Rest of the world** | 467.4 | 1.7 | 8.5 | 100.6 | 24.1 | 5.0 | 0.1 | 78.7 | 1.2 | 687.2 |
| **Total payments** | 4,557.2 | 1,444.9 | 69.2 | 1,556.8 | 542.7 | 519.4 | 216.6 | 655.8 | 687.2 | 10,249.8 |

Note: Amounts are in trillion won. Rows show receipts and columns show payments. “—” denotes zero. For Q1 households, the 77.9 trillion won in the industries row excludes imports, which are included in payments to the rest of the world. Q1 consumption in Table 3 (85.705 trillion won) includes imports. Totals, and the saving shares in Table 3, were calculated from unrounded amounts. Online Appendix Table SI4(b) shows the household accounts by income quintile for both SAMs.

Table 3 shows the 2020 household accounts of the two SAMs used in the policy experiments. The totals of household receipts, consumption, and net savings are the same in the two SAMs, and the total of net savings is 158.578 trillion won in both. However, the net savings of Q1 are −28.405 trillion won in the benchmark SAM and −1.189 trillion won in the comparison SAM. The ratio of net savings to total receipts is also different (−0.411 and −0.012, respectively). The table shows that the saving shares by quintile differ with the allocation rule even with the same totals.

**Table 3. Household accounts of the two SAMs under different income allocation rules**

| Item | SAM | Q1 | Q2 | Q3 | Q4 | Q5 | Total |
| --- | --- | --- | --- | --- | --- | --- | --- |
| Total receipts | Benchmark | 69.158 | 158.010 | 258.586 | 389.246 | 750.964 | 1,625.963 |
| | Comparison | 96.375 | 173.135 | 253.362 | 372.627 | 730.465 | 1,625.963 |
| Consumption | Common | 85.705 | 132.177 | 177.775 | 236.256 | 352.174 | 984.088 |
| Net savings | Benchmark | −28.405 | −11.083 | 14.373 | 42.268 | 141.425 | 158.578 |
| | Comparison | −1.189 | 4.042 | 9.149 | 25.649 | 120.927 | 158.578 |
| Net savings/total receipts | Benchmark | −0.411 | −0.070 | 0.056 | 0.109 | 0.188 | 0.098 |
| | Comparison | −0.012 | 0.023 | 0.036 | 0.069 | 0.166 | 0.098 |

Note: The benchmark year is 2020, and amounts are in trillion won. Total receipts are the sum of labor and capital income and receipts from enterprises, governments, and the rest of the world, and they differ from disposable income. Net savings are the residual obtained by subtracting consumption and other payments from total receipts. In both SAMs, consumption and other payments together exceed total receipts for Q1, so its net savings are negative. Consumption is the final consumption of households in the SAM for data construction (45 accounts), and the sum of domestic goods and imports is 984.088 trillion won. In the model input, consumption of imports is moved to external payments. The benchmark SAM and the comparison SAM differ in the basis for allocating total receipts and in the allocation shares of capital income. The totals of receipts and of net savings are the same in the two SAMs. Amounts and shares are shown to three decimal places, and totals and shares were calculated from unrounded values.

The saving share constructed in this way is the average ratio of net savings to total receipts in the benchmark year. The model applies this share to additional income. The saving share of Q1 in the benchmark SAM is $-28.405 \div 69.158 \approx -0.411$. Therefore, in the model, savings fall by about 0.411 won when total receipts increase by 1 won. Consumption of imports is included in external payments in the model input. Therefore, about 0.285 won is allocated to other payments (payments to enterprises, governments, and the rest of the world). The budget for domestically produced goods and services (the domestic consumption budget) thus increases by about 1.126 won, or about 1.13 won.

The share of the domestic consumption budget is obtained by dividing domestic consumption in the model input, 77.869 trillion won, by total receipts, 69.158 trillion won. Consumption of 85.705 trillion won in Table 3 includes 7.837 trillion won of imports, which are classified as external payments in the model input. Each amount is rounded for display. Using the average saving share as the marginal response to additional income is a behavioral assumption. The role of this assumption in the policy results is examined in Section 5.2, and its empirical basis is examined in Online Appendix SI3.2.

## 3.2. The static national CGE model

We followed the basic framework of the single-country static CGE model that is widely used for policy analysis (Dervis et al., 1982; Hosoe et al., 2010). Why does domestic real investment change when the central government transfers income to households? To answer this question, we need to examine changes in both the investment funds raised from savings and the price of investment goods. The two changes can be obtained together in this model because it links transactions among industries across the country with the income and expenditure of each institution. It also allows us to compare equilibria with and without the additional transfer using data for the same benchmark year. The model was calibrated to the benchmark SAM built in Section 3.1 and consists of 33 industries and eight institutions: enterprises, households divided into five income quintiles, the central government, and local governments.

Production uses labor and capital, and the total quantity of each factor is fixed. Labor and capital are combined into value added using a constant elasticity of substitution (CES) function with an elasticity of substitution of 0.8. For the range of estimates for Korea, we referred to Jeong (2015). Output is divided between domestic sales and exports using a constant elasticity of transformation (CET) function with an elasticity of transformation of 2. Intermediate inputs, imports, taxes, and the consumption of fixed capital have fixed coefficients per unit of output, and world prices are fixed.

Households allocate their total receipts in fixed shares to the domestic consumption budget, other payments, and net savings. The domestic consumption budget is divided among commodities according to a Cobb–Douglas rule. Investment is determined by the funds raised from savings. Government real consumption is fixed, and government savings are the residual obtained by subtracting expenditure from revenue. The household saving rule and the revenue and expenditure of the governments are therefore linked to investment funds.

We compare two closures for the adjustment of the external sector. In the baseline closure, the exchange rate is fixed and foreign savings adjust. In the fixed-foreign-savings closure, foreign savings are fixed and the exchange rate adjusts. In both cases, the wage is set to 1 and serves as the numeraire for other prices, and the rate of return on capital is a single national value determined within the model.

The “Other” goods market equation is omitted from the 33 goods market equations when the model is solved, because one goods market equation follows from the remaining equilibrium conditions by Walras’ law when the accounting identities hold exactly. The omitted equation is checked separately by substituting the calculated solution into it. The choice of which equation to omit when solving the model is called an “omission convention.”

In the baseline closure, we solve directly for 67 unknowns: 33 prices, 33 outputs, and one rate of return on capital. The eight institutional incomes are calculated within this system as a set of linear simultaneous equations. In the fixed-foreign-savings closure, the exchange rate and the fixed-foreign-savings condition are added, and we solve for 68 unknowns. The two systems have 75 and 76 equations and unknowns, respectively, when institutional incomes are included explicitly.

With the structure of this model, the equilibrium can also be obtained step by step using a computation chain, in which the values obtained in one step are put into the next. We first set a candidate value of the rate of return on capital, $WK$, and solve the price equations. In the fixed-foreign-savings closure, a candidate value of the exchange rate, $e$, is also given. Because output and income do not enter the price equations directly, prices can be calculated first in this step. Once prices are given, 32 goods market equations, one labor market equation, and eight institutional income equations become a system of linear simultaneous equations in 41 variables: 33 outputs and eight institutional incomes.

This computational structure depends on constant returns to scale, perfect competition, common factor prices, and fixed-share rules for expenditure and payments. Section 4.1 gives the order in which the candidate values are adjusted to find the equilibrium. The price equations can have several solutions. Section 4.3 discusses the basis for choosing the price solution that corresponds to the economic equilibrium in this case.

Before a calculated solution is used, the equation residuals and the conditions of economic admissibility are checked. Prices, the rate of return on capital, and the exchange rate must be positive, and output, household income, consumption, and investment must not be negative. No sign condition is imposed on net savings or on the income of enterprises and governments. In the numerical calculation, small tolerances are used for the conditions of economic admissibility, and a tolerance of $10^{-8}$ is applied to the scaled residuals of the equations solved directly. For the omitted goods market equation, we check whether the residual normalized by average benchmark output is within $10^{-6}$. The certification in Section 4.3 applies the conditions of economic admissibility without tolerances, and in the certified solutions output, household income, consumption budgets, and investment are all positive.

In the two models that maintain both the household saving response and the payment response to governments, the transfer was set to 0 and 10 trillion won. These four cases are called the four endpoints of the original models. The numerical solutions at all four endpoints passed the residual check of the “Other” goods market equation. When the solutions were obtained more precisely with the same stored coefficients, the residuals before normalization were about $+4.2\times10^{-6}$ to $+4.5\times10^{-6}$ million won. When the coefficients were recalculated from the decimal values recorded in the SAM and the model was solved again, the residual at each of the four endpoints was between 95.2% and 95.5% of the residual obtained with the stored coefficients. At these four endpoints, most of the residual is explained by the small differences between the row and column sums of the accounts that arise when the SAM is stored to six decimal places.

The solution is the same within numerical tolerance under different omission conventions. However, the system of equations that is solved exactly differs slightly. Therefore, we choose one system for equilibrium certification. It is the square system of equations that omits the “Other” goods market equation, in which the stored coefficients are read as exact rational numbers and the exponents in the equations are also exact rational numbers. The equations and the criteria for checking are given in Online Appendix SI2. Table 4 summarizes the composition of the model, the method of calculation, and the scope of verification.

**Table 4. Composition of the model, method of calculation, and scope of verification**

| Category | Item | Setting and criteria |
| --- | --- | --- |
| Economic composition | Data | 2020 benchmark SAM, compared with a comparison SAM that uses a different income allocation rule |
| | Industries and institutions | 33 industries and 8 institutions. All industries are active; “Other” is a purely intermediate sector with no labor input or final demand |
| | Factors of production | Total labor and capital fixed. The wage is 1 as the numeraire, and the rate of return on capital $WK$ is a single national endogenous variable |
| | Production and sales | CES for labor and capital: elasticity of substitution 0.8. CET for domestic sales and exports: elasticity of transformation 2. Fixed coefficients per unit of output for intermediate inputs, imports, taxes, and the consumption of fixed capital. World prices fixed |
| | Consumption, savings, and investment | Household total receipts allocated in fixed shares to the domestic consumption budget, other payments, and net savings (the average saving share is used as the marginal response). Consumption by commodity follows a Cobb–Douglas rule. Government real consumption fixed, and government savings are the residual. Investment is determined by the funds raised from savings |
| | Two closures | Baseline closure: exchange rate fixed, foreign savings adjust. Fixed-foreign-savings closure: foreign savings fixed, exchange rate adjusts |
| Method of calculation | Solution of the full model | The baseline closure solves for 67 unknowns with 33 price equations, 32 goods market equations, and 2 factor market equations. The 8 institutional income equations are solved within the system as linear simultaneous equations. The fixed-foreign-savings closure has 68 unknowns. With institutional incomes written out, the numbers are 75 and 76, respectively |
| | Computation chain | Solve the price equations at candidate values of $WK$ and, where needed, $e$, and use the price solution that corresponds to the economic equilibrium. At the given prices, calculate 33 outputs and 8 institutional incomes with 32 goods market equations, 1 labor market equation, and 8 institutional income equations |
| | Omission convention | The “Other” goods market equation is omitted from the direct solution and checked separately by substituting the solution into it |
| Assessment of the solution | Conditions of economic admissibility | Prices, $WK$, and $e$ are positive. Output, household income, consumption, and investment are nonnegative; in the certified solutions, output, household income, domestic consumption budgets, and investment are positive. No sign condition on net savings or on the income of enterprises and governments |
| | Numerical tolerances | Scaled residuals of the equations solved directly: $10^{-8}$. Normalized residual of the omitted goods market equation: $10^{-6}$, normalized by average benchmark output |
| Equilibrium certification | System certified | Square system that omits the “Other” goods market equation, with the stored coefficients and the exponents in the equations treated as exact rational numbers. Uses mathematical arguments and interval arithmetic with outward rounding |
| | Global existence and uniqueness | Household-to-government payment response maintained ($\lambda_T = 1$). All transfers from 0 to 10 trillion won in four models that combine the two closures with and without the saving response |
| | Existence and local uniqueness | Household-to-government payment response blocked ($\lambda_T = 0$). In four models that combine the two closures with and without the saving response, existence of the solution that continues from the benchmark point and its uniqueness in its neighborhood |
| Other comparisons | Numerical calculation | Results for who bears the cost, how the transfer is allocated to recipients, and the comparison SAM are compared using numerical solutions whose residuals and conditions of economic admissibility were checked |

### 3.3. Policy experiments and scope of verification

In the base policy experiment, the central government increases its transfers to households in the first income quintile by a total of 10 trillion won. The transfer is set outside the model, and the central government pays this amount without additional financing. If other revenue and expenditure stayed the same, central government savings would fall by 10 trillion won, and investment funds would fall by the same amount. However, because income, consumption, and prices change together in the policy equilibrium, the other revenue and expenditure of the central government also change.

We examine how much the policy effect of the same 10 trillion won transfer changes with the assumptions of the model, the design of the policy, and the construction of the data. First, the saving response of households in all five quintiles and the adjustment of foreign savings are changed. Next, the results are compared according to who bears the cost and who receives the transfer. In one case, Q5 households bear the cost instead of the central government. In two other cases, the transfer is extended to households in the bottom two quintiles or to all households, and every eligible household receives the same amount. Finally, to examine how the method of dividing household income among the quintiles affects the policy effect, the model is calibrated to the benchmark SAM and to the comparison SAM in Section 3.1, and the same policy experiment is run with each.

The existence and uniqueness of the equilibrium are checked for the system of equations set in Section 3.2, which omits the “Other” goods market equation. In four models, which combine the two closures with and without the household saving response, the payments of households to governments change with income. For each transfer from 0 to 10 trillion won in these models, we check whether an economically admissible equilibrium exists and whether it is the only one. In the other four models, the amount households pay to governments is fixed at its pre-transfer level. In these models, we check the existence of the solution that continues from the benchmark equilibrium and its uniqueness in its neighborhood.

When we change who bears the cost, who receives the transfer, or how the data are constructed, we check whether the numerical solutions satisfy the equations of the model and the conditions of economic admissibility. Table 5 in Section 5.2 shows the policy effects for each setting. Table 6 in Section 5.3 shows the equilibrium certification results for the four models in which the payments of households to governments change with income.

# 4. Methods of explanation and verification

To open the black box of CGE models, we need to find out how a policy effect arises and under which conditions the explanation of the result holds. We first follow the computation chain to examine how the policy effect arises, and trace the coefficients used in the calculation back to the source data (Section 4.1). Next, we change the assumptions of the model and compare how the effect of the same policy differs (Section 4.2).

We then check whether an equilibrium exists under the same conditions and whether it is the only one (Section 4.3). Next, we examine whether the computation chain can also reproduce the solution of the full model in new cases, and compare the interpretation of the calculated results with the equations and data (Section 4.4). Finally, we check whether the contribution assigned to the same path changes with the method of calculation even when the total policy effect is the same (Section 4.5).

## 4.1. The conditional computation chain and data tracing

A CGE equilibrium is a state in which all equilibrium conditions hold at the same time. We use the model structure in Section 3.2 to arrange the calculation of this equilibrium in sequence. Fig. 2(a) shows the order of calculation for finding the equilibrium, and Fig. 2(b) shows how this calculation is used to divide the change in investment into two effects.

In the first step of Fig. 2(a), a candidate value of the rate of return on capital, $WK$, is set. Next, the 33 goods prices are obtained at this value. Because prices by industry are linked through intermediate inputs, they are calculated together by repeatedly narrowing the upper and lower bounds of the price solution. These prices are then used to obtain 33 outputs and eight institutional incomes from a system of linear simultaneous equations in 41 variables.

In the last step, we check whether the demand for and supply of capital match and whether the calculated state satisfies the conditions of economic admissibility. If the capital market does not clear, the rate of return on capital is changed and prices, output, and income are calculated again. If the market clears and the conditions of admissibility are satisfied, the policy equilibrium is obtained. In the fixed-foreign-savings closure, the rate of return on capital and the exchange rate are adjusted together to satisfy the capital market clearing condition and the fixed-foreign-savings condition. This sequence is the order of calculation for finding the equilibrium, and it is distinguished from the order in time in which economic responses occur.

Prices can be obtained separately from quantities in this model. This property is related to the independence of prices from demand in the nonsubstitution theorem (Samuelson, 1951). Once prices are given, the output and income equations can be solved as linear simultaneous equations because of the fixed-share expenditure rules. The inputs and results of each step can be checked in the records of the iterations, the solution of the linear system, and the interval search.

Fig. 2(b) uses the computation chain to divide the change in domestic real investment into two effects. Let the benchmark equilibrium be state 0 and the policy equilibrium be state 1 for the income transfer in the baseline closure. We place State A between the two states. In State A, the policy is applied but the rate of return on capital is fixed at its benchmark value. State A is a conditional state that maintains the labor market clearing condition and the goods market omission convention in Section 3.2 and does not impose the capital market clearing condition. Therefore, a difference between capital demand and supply can remain. The total change in an indicator $O$ is divided as follows.

$$\Delta O = [O(A) - O(0)] + [O(1) - O(A)] \tag{1}$$

The first term is the change from the benchmark equilibrium to State A. Because the income transfer in the baseline closure does not change the coefficients of the price equations, goods prices remain at their benchmark values when the rate of return on capital is fixed at its benchmark value. We call the change obtained by recalculating output and institutional income at these prices the fixed-price effect. It corresponds to the left box in Fig. 2(b), and the change in investment in the base case is −9.436 trillion won. The value obtained with the fixed-price multiplier for 33 outputs and eight institutional incomes is the same as the first term within numerical tolerance. This multiplier includes the labor market clearing condition and does not impose the capital market clearing condition or the “Other” goods market equation.

The second term is the change from State A to the policy equilibrium. Prices, output, and income also change when the rate of return on capital is adjusted to clear the capital market. We call this change the price-adjustment effect. It corresponds to the middle box in Fig. 2(b), and in the base case it is +0.681 trillion won, which partly offsets the fall in investment. The final change in investment, the sum of the two effects, is −8.755 trillion won in the right box.

Real investment $I$ is the investment budget $IB$ divided by the investment price index $P_I$. To divide the price-adjustment effect into the contributions of these two variables, we average the contributions obtained when the investment budget is changed first and when the investment price is changed first (Shapley, 1953; Shorrocks, 2013). This symmetric average allocates the interaction of the two variables to their contributions. In Fig. 2(b), the contribution of the change in the investment budget is +1.180 trillion won, and the contribution of the change in the investment price is −0.500 trillion won. The sum of the displayed values can differ from the price-adjustment effect in the last digit because each value is rounded separately.

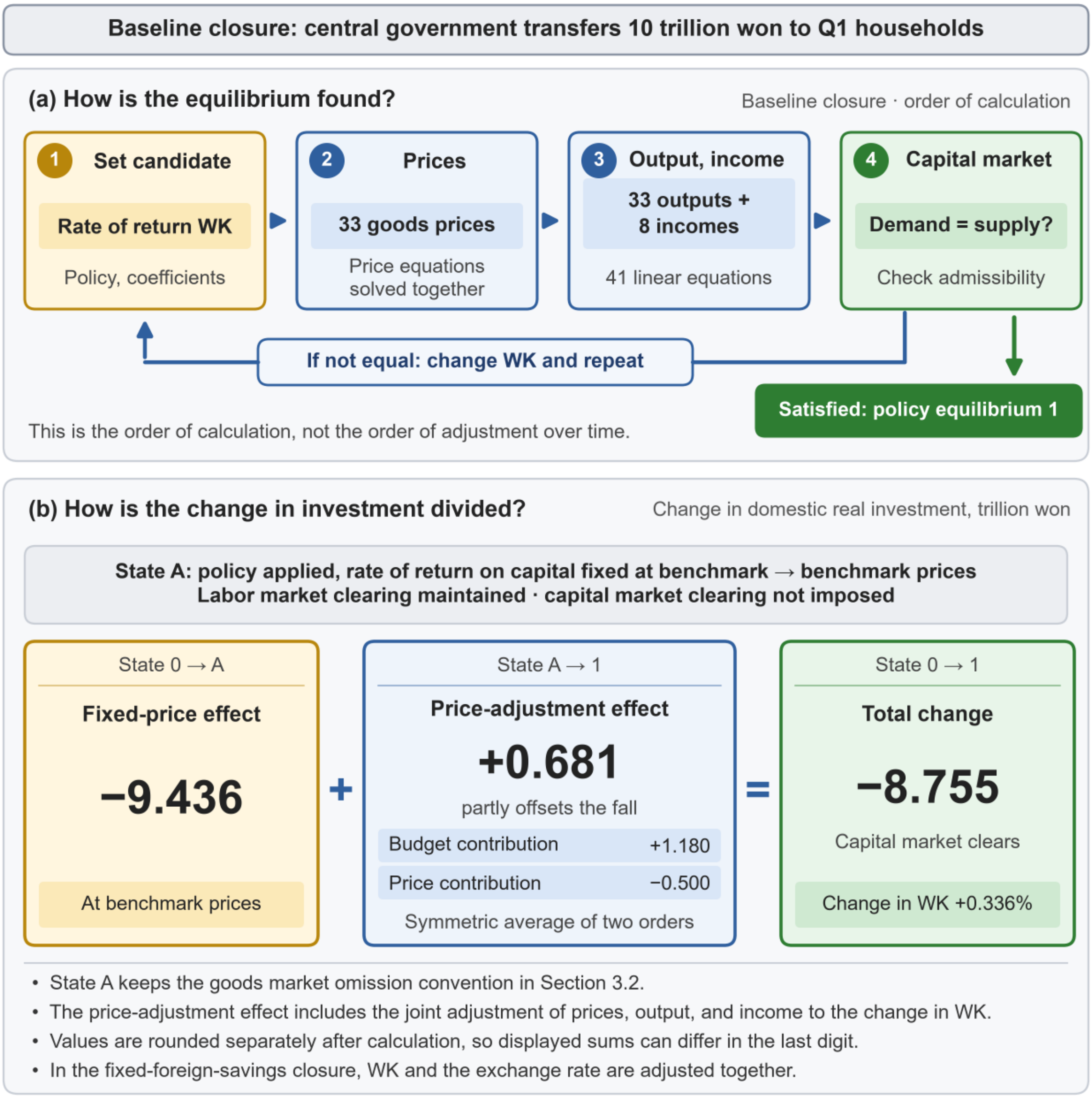

**Fig. 2. The conditional computation chain and the two effects on investment.** In the base case, the central government transfers an additional 10 trillion won to households in the first income quintile. (a) Starting from a candidate value of the rate of return on capital, goods prices and then output and institutional income are calculated, and the clearing of the capital market and the conditions of economic admissibility are checked. (b) The total change in investment is the sum of the fixed-price effect, from the benchmark equilibrium to State A, and the price-adjustment effect, from State A to the policy equilibrium. In State A, the rate of return on capital is fixed at its benchmark value, the labor market clearing condition is maintained, and the capital market clearing condition is not imposed. Amounts are changes in domestic real investment in trillion won. The contributions of the changes in the investment budget and the investment price are symmetric averages over the two orders of change. Each value is rounded independently.

The values of the two effects depend on how the intermediate state is defined. The two effects are −11.491 and +2.735 trillion won if the labor market clearing condition, instead of the capital market clearing condition, is not imposed. In this paper, we use State A, in which the capital market clearing condition is not imposed. The two effects do not depend on the block partition in Section 4.5 once this state is set. In the base case, State A was solved again under 74 conventions, each omitting one equation (33 goods market equations, 33 unit cost equations, and 8 institutional income equations). Each of the two effects was the same within numerical tolerance under all 74 conventions.

The fixed-price interpretation applies to income transfers in the baseline closure. For shocks that change the conditions of the price equations, such as productivity or world prices, the calculation has to start from the changed prices. In the fixed-foreign-savings closure, the capital market clearing condition and the fixed-foreign-savings condition have to be satisfied together. In these settings, the first term of Eq. (1) is interpreted as the change to the corresponding conditional state. Online Appendix SI3.1 gives the conditions under which the computation chain and the decomposition of effects hold.

The computation chain also links the results and the data in both directions. A coefficient calibrated as the ratio of a SAM cell to its column sum is traced to the cell, the transaction ledger rows, and the source data. A response obtained by solving several equations together is checked through the related group of equations. In the reverse direction, we can see in which equations and results a particular SAM cell is used. The policy effect on domestic real investment is the value after the transfer minus the value before the transfer. In the base case, we used a slope to show how much this difference changes when each item of the SAM is increased slightly. If the slope is positive, the fall in investment becomes smaller. Because the items differ in amount, the slopes were converted to the effect of a change equal to 1% of the absolute benchmark value for comparison (Online Appendix Table SI9).

## 4.2. Comparing policy effects under different assumptions

Suppose that investment funds fell because the households that received the transfer saved less. How much would the fall in investment change if household savings were fixed at their pre-transfer level? The influence of a particular assumption on a policy result can be examined by changing the assumption, solving the model again, and comparing the two results.

Take the household saving response as an example. We compare the case in which the benchmark-year saving share is applied to additional income with the case in which pre-transfer savings are maintained. Net savings by quintile are written as follows.

$$S_h = S_h^0 + \lambda_S s_h (Y_h - Y_h^0), \quad S_h^0 = s_h Y_h^0 \tag{2}$$

Here, $h$ is the household quintile, and $s_h$ is the saving share in the benchmark year. $\lambda_S$ determines whether the saving response to a change in income is included; it is set to 1 when the response is included and to 0 when it is blocked. $Y_h^0$ and $S_h^0$ are household income and net savings, respectively, in the equilibrium without the additional transfer. The two values are obtained separately in the baseline closure and in the fixed-foreign-savings closure, with the original saving rule and the original rule for payments to governments. Within each closure, the same reference values are used in all cases.

When $\lambda_S = 1$, Eq. (2) is the same as the original saving equation, $S_h = s_h Y_h$. When $\lambda_S = 0$, net savings stay at their pre-transfer amount, $S_h^0$, even if income changes. This is called blocking the saving response, and it is applied to households in all five quintiles.

Household budgets must balance even when the saving rule is changed. For example, if savings at the same income are 1 won higher than the amount given by the original saving equation, the domestic consumption budget is reduced by 1 won. If savings are lower, the consumption budget is increased by the difference.

The parameter $\lambda_T$ determines how much the payments to the central and local governments change with household income. When $\lambda_T = 1$, the original payment rule is maintained, and when $\lambda_T = 0$, payments are fixed at their pre-transfer level. In this case, the payments of households and the receipts of governments are adjusted together, and the difference is reflected in the household consumption budget. In the main comparisons, we set $\lambda_T = 1$. The income and expenditure of the related accounts are also kept in balance when we change the adjustment of foreign savings, who bears the cost of the transfer, or who receives it.

In each setting, the equilibria before and after the transfer are solved again, and the policy effect is calculated as the difference between them. Subtracting the policy effect in the original model from that in the model with a changed assumption shows how much the result differs with the assumption. This difference also reflects the responses of other markets and institutions. Therefore, it has to be distinguished from a share obtained by dividing the total policy effect among assumptions. The effect of changing two assumptions together can differ from the sum of the effects of changing each.

### 4.3. Certifying the existence and uniqueness of the equilibrium

Equilibrium certification checks whether an exact solution exists near the numerical solution and whether another economically admissible solution exists in a given range. We certify the square system of equations that omits the “Other” goods market equation. The stored coefficients and the exponents in the equations are treated as exact rational numbers. Global certification covers four models that combine the baseline and fixed-foreign-savings closures with and without the saving response, with the household payment response to governments maintained, and transfers from 0 to 10 trillion won (Section 3.3).

Interval arithmetic calculates with ranges that contain the exact values. In every operation, the lower bound is rounded down and the upper bound is rounded up so that the exact value stays inside the range after rounding (Moore, 1966). With this method, the equilibrium is certified in the following four steps.

First, we set the range in which solutions can lie. Necessary conditions that an economic solution must satisfy are derived from the original equations and are used to limit the search to a finite range. For example, the labor required to meet final demand cannot exceed the total labor endowment. This relationship gives bounds such as the upper bound of the rate of return on capital.

Second, we check that no original solution is missed when the calculation is reduced. In each region where the equations for output and income are solved in reduced form, the matrix needed for the calculation is checked for invertibility. Under this condition, output and income are determined uniquely once prices are given. We then show mathematically that the solutions of the reduced equations and of the system to be certified correspond to each other (Online Appendix SI3.3).

There can be several positive price solutions even when the rate of return on capital and the exchange rate are fixed. We verify that each price box satisfying the required conditions contains exactly one positive price solution. We then show by mathematical argument that this solution is the greatest positive price solution, in which the price of every good is greater than or equal to that in any other positive price solution. We also show that the prices of all economically admissible equilibria correspond to this solution. The coefficient conditions needed for the argument are checked by interval arithmetic.

Third, we divide the range of the rate of return on capital. In the models with fixed foreign savings, the range of the exchange rate is divided as well. Each check is applied to the whole transfer interval concerned. We exclude regions where the necessary economic conditions cannot be met or where the residual of an equation cannot be zero.

We set a narrow box around the numerical solution for each transfer interval and apply the Krawczyk operator (Krawczyk, 1969). If the result of the operator lies inside the initial box without touching its boundary, then for each transfer in the interval exactly one solution exists in that box (Rump, 2010, Theorem 13.3). Next, in the central region, we use the range of the derivative to examine whether there can be two or more solutions for the same transfer. Regions whose assessment is not completed are recorded as unresolved.

Fourth, we combine the results by region to assess global uniqueness. The existence and uniqueness confirmed for each transfer interval are results that hold within the corresponding box. To confirm global uniqueness, the range in which economic solutions can lie has to be divided into the central box and the remaining regions with no gaps. We first exclude all the remaining regions. We then show that the central box contains at most one solution for each transfer, and confirm that the solution found for each interval lies in the central box. If these conditions are met and no unresolved region remains, we conclude that there is exactly one economic equilibrium for each transfer in the range considered. This conclusion is based on the results of interval arithmetic and on mathematical arguments, including the theorem on the greatest positive price solution and the correspondence between the reduced and original systems.

The solution certified in this way is substituted into the “Other” goods market equation, which was omitted when the model was solved, and the sign of the residual is certified separately (Section 5.3). The process of setting the range of solutions, the assessment by region, and the mathematical arguments are summarized in Online Appendix SI3.3.

## 4.4. Reproducing the calculations and reviewing the interpretation of the results

In Section 4.3, we checked whether there is one economically admissible equilibrium under given conditions. Here we examine whether the calculated results are reproduced and interpreted correctly.

First, we used the computation chain to predict the results for cases in which the full model had not yet been solved. The cases, the indicators for comparison, and the tolerance for each indicator were set first, and the predicted values were stored with the time of their creation. The full model was then solved with a general-purpose solver. The benchmark equilibrium of each case was used as the initial value, and the values predicted by the computation chain were not used as initial values.

When the solution satisfied the residual criteria and the conditions of economic admissibility in Section 3.2, it was compared with the predicted values for investment, consumption, savings, foreign savings, the rate of return on capital, and other indicators. A case passed if the absolute difference between the predicted value and the full solution was within the tolerance for every indicator set in advance. In some cases, no predicted value was obtained in the first interval search. For these cases, a refined search rule was fixed, and the prediction was made again before the full model was solved. The results of the first attempt were kept, and the cases that passed after the refined search were marked separately (Online Appendix SI3.4). This test checked whether the computation chain reproduces the results of the model. Predictive power for the actual economy has to be evaluated separately.

Second, the roles of designing the experiments, calculating, and checking were divided, and AI was used to run the model and to recalculate the results. We independently recalculated the values using the original equations and input data and compared them with the existing results. This check covered the key results of the models solved again under different assumptions, the computation chain and advance predictions, the equilibrium certification, the influence of the coefficients, the omission conventions, and the scenario analysis. The scope checked independently in the equilibrium certification is given in Online

Appendix SI3.3. The main figures from the household distributional accounts were also recalculated with a separate program using the same source data. The results are given in the rows “Household distributional accounts, Bank of Korea” and “Regression by quintile” in Online Appendix Table SI10(a). The scope of the independent recalculation is stated below the table.

Third, AI was used to reduce the time and cost of interpreting the calculated results and repeatedly checking their basis. The left side of Fig. 3 shows this process for the base case. The income changes, the transmission paths of the policy effect, and the data sources were divided among several AI agents, which reviewed them in parallel. Each agent stated what can be learned from the calculated results for its assigned items and gave the basis. Code checked whether the numbers, units, and ranges were correct and whether any required item was missing. An AI agent that had not taken part in the initial interpretation then compared the calculated results, the definitions of the variables, and the data sources to review whether each interpretation was valid and how far it held. Each interpretation was accepted, revised, or rejected according to the review, and the revised interpretations were reviewed again by the same criteria.

Researchers can also review the explanation of the calculated results without using AI (right side of Fig. 3). They first find the rows and columns to compare in a table and check the conditions of the model and the meaning of the variables. The results are then recalculated from the values in the table, and the change of units through the equations is examined. When the data sources are checked, researchers distinguish values read from the source data from values obtained by allocating or calculating several items.

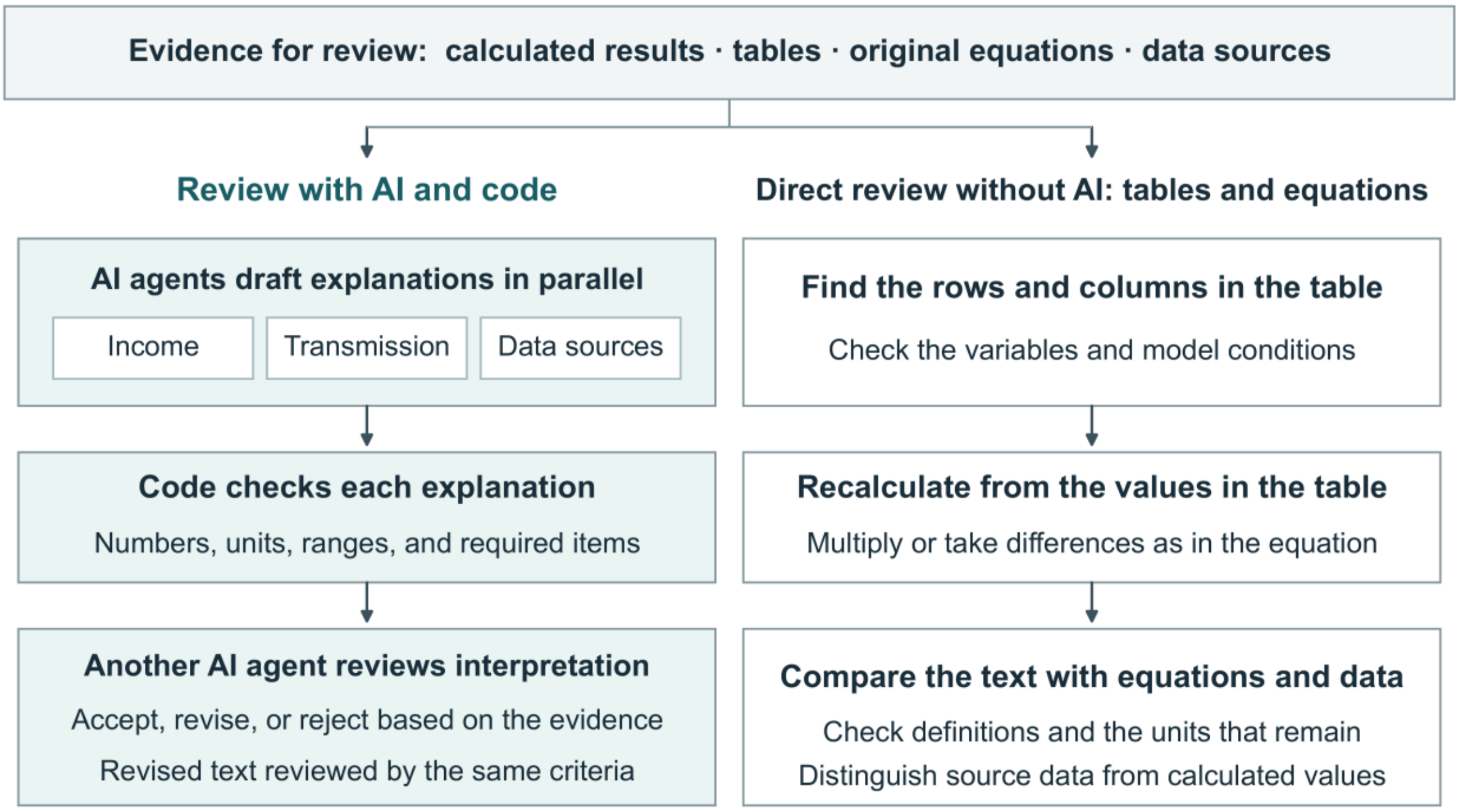

**Fig. 3. Two ways of checking the calculated results and their interpretation.** The left side shows the review process with AI and code. The income changes, the transmission paths of the policy effect, and the data sources were divided among several AI agents, which reviewed them in parallel and gave the interpretation of each item with its basis. Code checked the numbers, units, and other details, and an AI agent that had not taken part in the initial interpretation reviewed the interpretation against the calculated results, the definitions of the variables, and the data sources. The right side shows how researchers check the calculated values and their interpretation without AI, using the tables, equations, and data sources.

The right side of Fig. 3 shows how researchers check the calculated values and their interpretation without AI. For example, a change in the income of Q1 households affects enterprise income through the rate of return on capital. An AI agent explained how much enterprise income changed through this path. However, when its explanation was followed step by step, only the change in the rate of return on capital could be obtained. To express the contribution of this path as an amount of money, we also need to know how much enterprise income changes when the rate of return on capital changes. In this way, a factor missing from an interpretation can be found by comparing the equations and units. Specific review cases are given in Online Appendix SI3.6.

The initial interpretations and their basis, the review results, and the revisions were recorded so that other researchers can check the review process (Peng, 2011; Stodden et al., 2016; Christensen and Miguel, 2018). Researchers can use these records to repeat the numerical checks and follow the revisions without calling the AI or solving the model again.

Errors can be missed even when interpretation and review are given to different AI agents (Cemri et al., 2025). In particular, if the two agents used the same evidence, the accuracy of the evidence has to be checked against the original equations and data.

## 4.5. Calculating and comparing the contributions of paths

In Section 4.1, we divided the change in domestic real investment caused by the 10 trillion won transfer from the central government to Q1 households into a fixed-price effect and a price-adjustment effect. We now examine through which paths the transfer affected investment and how much each path contributed to the change in investment.

For example, an increase in the income of Q1 households changes their consumption and the demand for the capital needed to produce consumption goods. The resulting change in the rate of return on capital affects investment through the income and savings of enterprises. In this process, we can find the following path.

Income of Q1 households → Rate of return on capital → Enterprise income → Domestic real investment

How can the contribution of this path be obtained?

We divide the variables determined together in the model into several groups and calculate how much a change in one group is transmitted to another. A group of variables that are solved together is called a block.

In this paper, 67 market variables (33 goods prices, 33 outputs by industry, and the rate of return on capital) are grouped into one market block, and eight institutional incomes are grouped into an income block. Changes in the market change institutional income, and changes in income affect the market again through consumption and investment. We call the two-block grouping used to examine this relationship the “income-feedback partition.”

To examine whether the contributions by stage change with how variables are grouped, the market block is divided into 33 goods prices and 34 variables consisting of outputs by industry and the rate of return on capital. This three-block grouping, which consists of these two blocks and the income block, is called the “market partition.”

The contributions of paths are calculated by approximating the policy effect with the slopes at the benchmark equilibrium. Let $F(x, z) = 0$ denote the 75 equations of the baseline closure that omit the “Other” goods market equation. Here, $x$ contains the market variables and institutional incomes, and $z$ is the policy variable. The Jacobian obtained by differentiating each equation with respect to $x$ at the benchmark equilibrium is $J$. Let $D$ be the block diagonal matrix that keeps only the terms of $J$ within the same block, and let $N = D - J$. If $D$ is invertible, the transmission matrix between blocks is $B = D^{-1}N$. If $\rho(B)$, the spectral radius of $B$, is less than 1, the total linear response to a policy change $\Delta z$ can be written as follows (Varga, 1962).

$$\Delta x_{\text{lin}} = (\mathbf{I}_{75} - B)^{-1} g = \sum_{k=0}^{\infty} B^k g, \quad g = -D^{-1} F_z \Delta z \tag{3}$$

Here, $\mathbf{I}_{75}$ is the identity matrix, and $F_z$ is the derivative of each equation with respect to the policy variable at the benchmark equilibrium.

In Eq. (3), $g$ is the initial response obtained within each block while the variables of the other blocks are kept at their benchmark values. We call this stage 0. When this response is transmitted once to the other blocks, it becomes $Bg$, and when it is transmitted twice, it becomes $B^2 g$. In this way, the total linear response can be divided into stages according to the number of times the response is transmitted between blocks. These stages are used to divide equilibrium responses that are determined simultaneously. They do not describe how the economy adjusts over time.

Consider the path above in the income-feedback partition. A change in the income of Q1 households is transmitted to the market block and changes the rate of return on capital. The change in the rate of return on capital is transmitted back to the income block and changes enterprise income. This path belongs to stage 2 because the response is transmitted twice between the two blocks. The last arrow is the calculation that converts the change in enterprise income into a contribution to domestic real investment.

Let $G_I$ be the row vector of partial derivatives of domestic real investment $I$ with respect to $x$ at the benchmark equilibrium. The contribution of stage $k$ to investment is then $C_k = G_I B^k g$. This value is the sum of the contributions of all paths in which the response is transmitted $k$ times between blocks. The contribution of a particular path can be calculated separately, and we can also examine how much each term of the original equations, such as consumption demand and investment demand, contributes to the responses within a block.

In Eq. (3), if $\mathbf{I}_{75} - B$ is invertible, the total linear response can be obtained with the inverse matrix. If $\rho(B) < 1$, the series converges, and the total linear response can be written as the sum of the responses by stage. The actual change in domestic real investment can then be divided as follows.

$$\Delta I = I_{\text{direct}} + \sum_{k=0}^{K} C_k + I_{\text{tail}} + R_{\text{nonlin}} \tag{4}$$

$I_{\text{direct}}$ is the direct first-order effect of the policy change on the investment equation when all endogenous variables are fixed at their benchmark values. In this paper, we report the contributions of stages 0 to 3 separately ($K = 3$) and add up all contributions from stage 4 onward as $I_{\text{tail}}$. $R_{\text{nonlin}}$ is the difference between the actual change in investment obtained by solving the full model and its linear approximation.

Then, if the total change in investment is the same, is the contribution assigned to the same path always the same?

Suppose that the accounting relationships hold exactly and the budgets of all institutions balance. The last market then clears if demand and supply match in all the other markets. However, because the variables of the other blocks are taken as given when the contribution of an individual path is obtained, the clearing of all markets and the budget relationships of the institutions may not hold at the same time. In this case, the contribution of an individual path can change with the equation that is omitted from the calculation.

For example, suppose that the income of other institutions is fixed and we want to find the effect of a change in the income of Q1 households on the rate of return on capital. If the “Other” goods market equation is omitted, the real estate market is cleared. If the real estate goods market equation is omitted, the “Other” market is cleared. Because output by industry and the amount of capital needed differ with the market that is cleared, the response of the rate of return on capital can also differ.

When the accounting relationships hold exactly and each system of equations represents the same equilibrium relationships near the benchmark equilibrium, the total linear response is the same even if the omitted equation is changed. In this paper, considering the small differences that arise when the SAM and coefficients are stored, we check whether the total responses agree within numerical tolerance.

The contribution of an individual path can also change when the equations that represent the same equilibrium relationships are written in a different form. Therefore, the contributions by stage and by path are compared by changing how the variables are grouped, which equation is omitted when solving the model, and the form of the equations.

Here, the contribution of a path is the part of the total linear response assigned to that path. As in Section 4.2, the model has to be solved again to see how much the policy effect changes when the path is blocked. The method of calculating the contributions of paths and the mathematical conditions are given in Online Appendix SI3.5.

# 5. Results

This section begins with why the transfer to households led to a fall in investment. We first follow the changes in investment funds and prices to find the assumptions that determine the result, and then change those assumptions and compare the results. We check whether another equilibrium exists under the same conditions, whether the computation chain works in new cases, and whether the contributions assigned to paths are determined uniquely.

## 5.1. The computation chain in the base case

In the baseline closure with the benchmark SAM, the central government transferred 10 trillion won to households in the first income quintile without additional financing. The domestic real consumption of Q1 households increased by 11.396 trillion won, and domestic real investment fell by 8.755 trillion won (1.555%). The consumption of the households that received the transfer increased, so why did investment fall? We open the black box in Fig. 4 and examine how the transfer passes through the income and savings of households and is reflected in investment funds.

Fig. 4(a) shows that the total receipts of Q1 households increased by 10.200 trillion won. This is the sum of the transfer of 10 trillion won and an increase of 0.200 trillion won in other income. However, their net savings fell by 4.189 trillion won. In the benchmark SAM, the ratio of net savings to total receipts of Q1 households is −0.411. The model applies this average saving share to additional income as well. Therefore, net savings fall by about 0.411 won when total receipts increase by 1 won.

Other payments increased by 2.905 trillion won, less than the fall in net savings. As a result, the domestic consumption budget of Q1 households increased by more than their total receipts did. The budget increased by 11.485 trillion won, and their domestic real consumption, which also reflects the change in consumer prices, increased by 11.396 trillion won.

In this model, investment funds are raised from savings. The red arrow from “Q1 net savings” in Fig. 4(a) leads to “Savings that fell” in (b). These also include the savings of the central government, which paid the transfer. The central government increased its transfer spending by 10 trillion won, and changes in its other revenue and expenditure covered 0.553 trillion won of this amount. Central government savings fell by 9.447 trillion won, and Q1 net savings fell by 4.189 trillion won. The two decreases add up to 13.636 trillion won.

Foreign savings covered the largest part of this fall. Foreign savings increased by 4.304 trillion won in the baseline closure, in which the exchange rate is fixed. The savings of enterprises and local governments also increased. The net savings of Q2 fell by 0.022 trillion won, but the total for Q2–Q5 increased by 0.208 trillion won. The four items under “Savings that rose” in Fig. 4(b) add up to only 5.538 trillion won. The consumption of fixed capital and inventory adjustments reduced the funds by a further 0.157 trillion won, and the nominal investment budget fell by 8.255 trillion won.

Fig. 4(c) shows the nominal investment budget, the investment price index, and domestic real investment in each state. Domestic real investment is the nominal investment budget divided by the investment price index. From “Benchmark equilibrium” to “Policy equilibrium,” the budget fell, and the investment price rose by 0.090%. Domestic real investment fell by 8.755 trillion won, from 563.107819 to 554.352464 trillion won.

How much would investment fall if the same 10 trillion won were transferred but goods prices stayed at their pre-transfer levels? “State A” in Fig. 4(c) answers this question. It is an intermediate state in which the rate of return on capital is kept at its benchmark value. In this case, goods prices also remain at their benchmark values. Domestic real investment then fell by 9.436 trillion won. This fixed-price effect is the same as the value obtained with the fixed-price multiplier in Section 4.1 within numerical tolerance.

In State A, labor demand and supply are equal, but capital demand evaluated at benchmark prices exceeds supply by 1.125 trillion won. The rate of return on capital rises by 0.336% from its benchmark value when the model is solved again so that capital demand and supply also match. Output and income change, and so does the investment budget. The column “Nominal budget (1)” in Fig. 4(c) shows that the investment budget was 554.853 trillion won in the policy equilibrium. This is 8.255 trillion won lower than in the benchmark equilibrium and 1.181 trillion won higher than in State A.

The investment price rose from State A, but the fall in investment became smaller. This is because the larger budget more than offset the price increase. For each of the budget and the price, the contribution was calculated with the budget changed first and with the price changed first, and the two values were averaged. The increase in the budget raised real investment by 1.180466 trillion won, and the increase in the price reduced it by 0.499750 trillion won. The price-adjustment effect, the sum of the two contributions, is +0.681 trillion won. Therefore, the fall in investment, which was 9.436 trillion won when prices were fixed, was reduced to 8.755 trillion won.

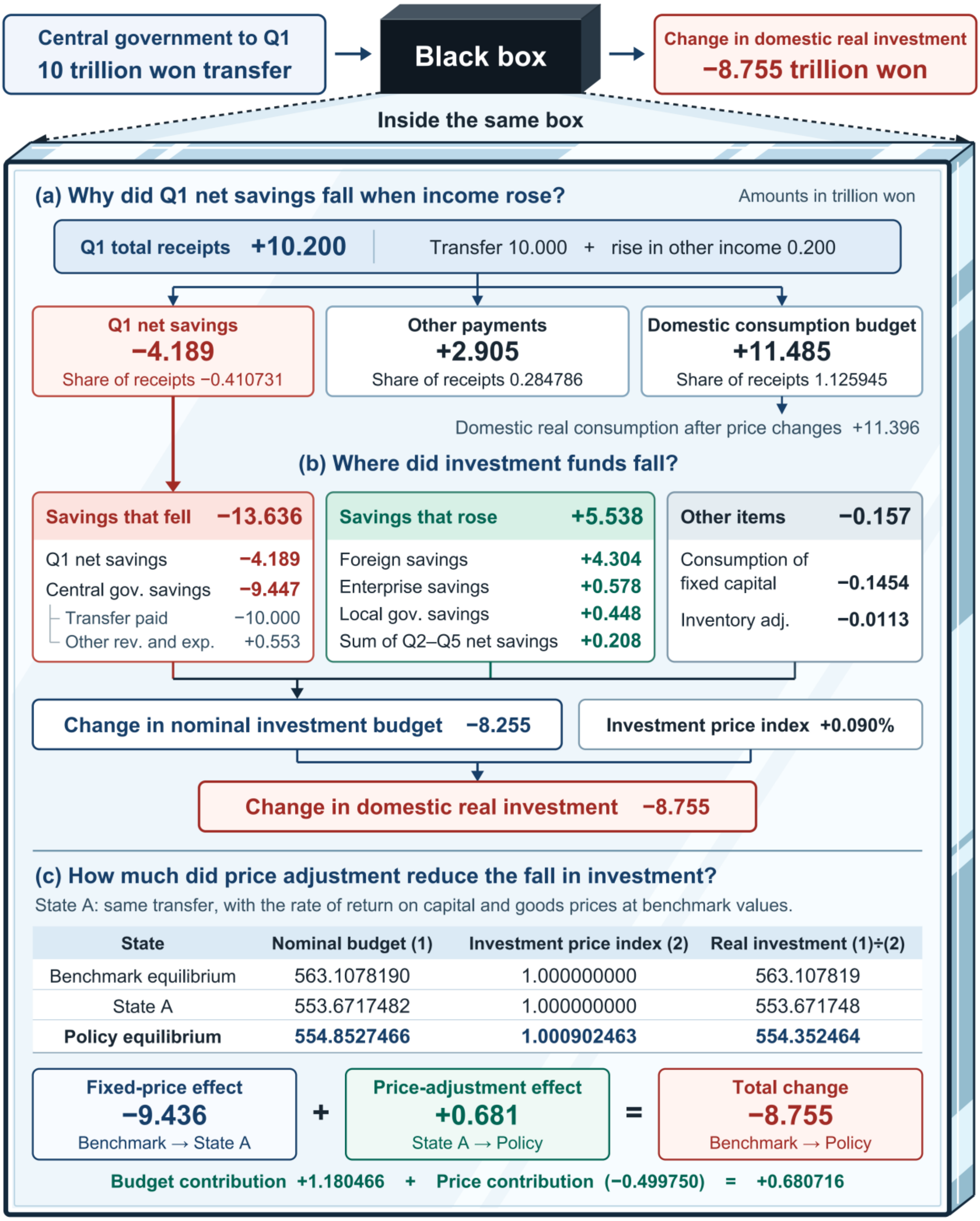

| State | Nominal budget (1) | Investment price index (2) | Real investment (1)÷(2) |
|---|---|---|---|
| Benchmark equilibrium | 563.1078190 | 1.000000000 | 563.107819 |
| State A | 553.6717482 | 1.000000000 | 553.671748 |
| **Policy equilibrium** | **554.8527466** | **1.000902463** | **554.352464** |

**Fig. 4. Why domestic real investment fell by 8.755 trillion won when 10 trillion won was transferred to Q1 households.** The black box at the top shows the result of a 10 trillion won transfer from the central government to Q1 households without additional financing. The lower part opens the same box to show the inside. The red arrow in (a) points to where the fall in Q1 net savings is reflected in the investment funds in (b). The changes in savings by institution in (b) are an accounting breakdown of the change from the benchmark equilibrium to the policy equilibrium. Panel (c) divides the same change in real investment into the fixed-price effect and the price-adjustment effect using the intermediate State A. Red shows amounts that fell, and green shows amounts that rose. Amounts are in trillion won, and changes and totals were calculated from unrounded values.

## 5.2. Results under different assumptions and policy designs

The previous section showed the effect of the 10 trillion won transfer from the central government to Q1 households. The savings of the central government and households fell, and an increase in foreign savings covered part of the fall in investment funds. Then, how much does the fall in investment change when the household saving response or the adjustment of foreign savings is changed? How does the policy effect of the same amount change with who receives it and who bears the cost?

This section examines how consumption and investment change with the assumptions of the model, the design of the policy, and the method used to divide household income among the quintiles when the SAM is built.

Table 5 shows the changes in domestic real investment and household real consumption in each setting, with the total transfer kept at 10 trillion won. Domestic real investment was obtained in the baseline closure and in the fixed-foreign-savings closure, and household real consumption is shown for the baseline closure.

**Table 5. Changes in domestic real investment and household real consumption from a 10 trillion won transfer**

| Setting | Change in domestic real investment (trillion won) | | Increase in real consumption (baseline closure) | |
| --- | --- | --- | --- | --- |
| | **Baseline closure** | **Fixed foreign savings** | **All households (trillion won)** | **Q1 (%)** |
| Q1 only (base case) | −8.755 | −12.237 | 11.679 | 14.6 |
| Saving response blocked | −5.796 | −8.467 | 7.718 | 9.3 |
| Bottom two quintiles, equal amounts | −7.505 | −10.485 | 9.971 | 7.4 |
| All households, equal amounts | −5.917 | −8.198 | 7.719 | 3.1 |
| Cost borne by Q5 | −4.552 | — | — | — |
| Comparison SAM | −6.263 | — | — | — |

Note: In each setting, the equilibria before and after the transfer are compared. When the saving response is blocked, the net savings of households in each of the five quintiles are fixed at their pre-transfer amounts. “Equal amounts” means that the same amount is paid to each eligible household. “—” marks values not reported in this table. For the four models in the first two rows, the existence and uniqueness of the equilibrium were certified in the system that omits the “Other” goods market equation (Section 5.3). For the other settings, the residuals and the conditions of economic admissibility of the numerical solutions were checked.

The first two rows of Table 5 compare the results with and without the household saving response. In the baseline closure, domestic real investment fell by 8.755 trillion won when the saving response was maintained and by 5.796 trillion won when it was blocked. The real consumption of Q1 households increased by 14.6% and 9.3%, respectively. In the fixed-foreign-savings closure, investment fell by 12.237 trillion won when the saving response was maintained and by 8.467 trillion won when it was blocked. In both closures, the household saving response made the fall in investment larger.

When the two closures are compared in the same row with the household saving response maintained, investment fell by 8.755 trillion won in the baseline closure and by 12.237 trillion won in the fixed-foreign-savings closure. When the household saving response was blocked, the fall in investment was also larger in the fixed-foreign-savings closure.

What happens when more households receive the transfer? The first, third, and fourth rows of Table 5 show that the fall in investment was smaller when each household in the bottom two quintiles received the same amount than when the transfer was paid only to Q1 households, and smaller still when every household received the same amount. The increase in the real consumption of all households became smaller in the same order. The increase in the real consumption of Q1 households was 14.6%, 7.4%, and 3.1%, respectively. The increase in consumption and the fall in investment were larger when the same amount was concentrated more on low-income households.

The results also depended on who bore the cost of the transfer. In the baseline closure, investment fell by 8.755 trillion won when the central government bore the cost of the 10 trillion won transfer to Q1 households. Investment fell by 4.552 trillion won when Q5 households bore the cost of the same transfer.

Finally, we repeated the base case using the comparison SAM. When we applied each SAM’s own saving shares to additional income, domestic real investment fell by 8.755 trillion won with the benchmark SAM and by 6.263 trillion won with the comparison SAM.

We then applied the same marginal saving coefficients to both SAMs while keeping each quintile’s initial net savings unchanged. We used the benchmark shares in the first case, the comparison shares in the second, and 0.15 for all five quintiles in the third. In all three cases, investment fell by about 0.5 trillion won more with the comparison SAM (Online Appendix Table SI8(b)).

To explain the original difference of 2.492 trillion won, we changed the marginal saving coefficients and the other data in both possible orders. On average, differences in the saving coefficients increased the fall in investment with the benchmark SAM by 2.996 trillion won. Differences in the other data offset 0.504 trillion won of this amount (Online Appendix Table SI8(c)).

Then, why did the fall in investment change with the household saving response and the adjustment of foreign savings? Fig. 5 shows how much each component of nominal investment funds changed in the four models that combine these two conditions.

Fig. 5(a) shows that central government savings fell by 9.447 trillion won and household savings fell by 3.981 trillion won in the baseline closure when the household saving response was maintained. Foreign savings increased by 4.304 trillion won and covered part of this fall. Nominal investment funds, the sum of all seven items, fell by 8.255 trillion won. The fall in domestic real investment is 8.755 trillion won when the change in the investment price is also reflected, as shown in Table 5.

Household savings were the same as before the transfer when the household saving response was blocked. However, the savings of the central government, which paid the transfer, still fell by 9.491 trillion won. The increase in foreign savings became smaller, from 4.304 to 3.290 trillion won. For this reason, nominal investment funds fell by 5.466 trillion won even though household savings did not fall.

When foreign savings are fixed, a fall in savings leads to a fall in investment funds without an increase in foreign savings. Central government savings fell in both cases, and household savings fell only when the household saving response was maintained. Nominal investment funds fell by 11.924 trillion won when the household saving response was maintained and by 8.279 trillion won when it was blocked. In both cases, the fall in investment funds was larger than in the baseline closure.

Fig. 5(b) shows the change in nominal investment funds as the transfer is increased from 0 to 10 trillion won in steps of 0.1 trillion won. In both closures, the dashed line is above the solid line at every point calculated with a transfer greater than 0. At all of these transfers, investment funds fell less when the household saving response was blocked.

**(a) Changes in funds for a 10 trillion won transfer**

Unit: trillion won

| | Baseline closure foreign savings adjust | | Fixed foreign savings exchange rate adjusts | |
| --- | --- | --- | --- | --- |
| **Source of funds** | **Saving response maintained** | **Saving response blocked** | **Saving response maintained** | **Saving response blocked** |
| **Central gov. savings** | −9.447 | −9.491 | −9.423 | −9.473 |
| **Household savings** | **−3.981** | **0** | **−3.969** | **0** |
| **Foreign savings** | **+4.304** | **+3.290** | **0** | **0** |
| Enterprise savings | +0.578 | +0.454 | +0.625 | +0.491 |
| Local gov. savings | +0.448 | +0.386 | +0.444 | +0.383 |
| Consumption of fixed capital | −0.145 | −0.097 | +0.398 | +0.318 |
| Inventory adjustment | −0.011 | −0.007 | +0.002 | +0.003 |
| **Total nominal funds** | **−8.255** | **−5.466** | **−11.924** | **−8.279** |

**(b) Net change in nominal investment funds by transfer amount**

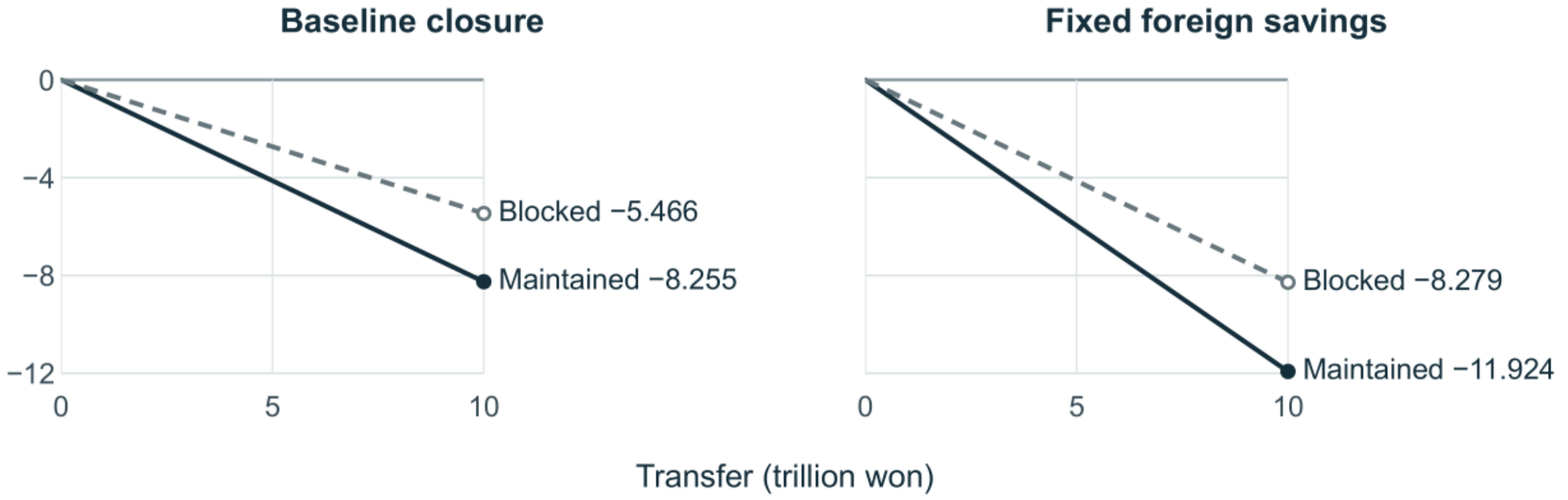

**Fig. 5. Changes in nominal investment funds by household saving response and adjustment of foreign savings.** Panel (a) shows the increase or decrease in each source of funds when the central government transferred 10 trillion won to Q1 households. Red bars show decreases, and navy bars show increases. Total nominal funds are the sum of the unrounded amounts of the seven items. Panel (b) shows the net change in nominal investment funds by transfer amount. Solid lines show the case in which the household saving response is maintained, and dashed lines show the case in which it is blocked. Each value is the change from the pre-transfer equilibrium of the same model, in trillion won. The change in the investment price was also reflected when domestic real investment was obtained.

The Online Appendix gives further results. Figs. SI1 and SI2 show the results by transfer allocation and by industry. Table SI7 shows the results when the household saving response and the payment response to governments are changed together. Table SI8 shows the investment response to a small further increase in the transfer and the results by income allocation and saving shares in the SAM.

### 5.3. Does another equilibrium exist under the same conditions?

The previous section showed that the fall in domestic real investment was reduced from 8.755 to 5.796 trillion won when the household saving response was blocked. However, if different equilibria exist for the same transfer in the same model, the interpretation of the fall in investment and of the role of the saving rule can change with the equilibrium chosen. Therefore, to explain how policy effects differ with the assumptions, it is necessary to check whether each model has an equilibrium other than the one already obtained.

In Fig. 5(b), the equilibria were obtained as the transfer was increased from 0 to 10 trillion won in steps of 0.1 trillion won. We now apply the method in Section 4.3 to the four models in the first two rows of Table 5 and check the existence and uniqueness of the equilibrium at each calculated point and at all transfers in between.

Table 6 shows that there was exactly one economically admissible equilibrium for each transfer from 0 to 10 trillion won in all four models that omit the “Other” goods market equation.

**Table 6. Number of economic equilibria by household saving response and adjustment of foreign savings**

| Household saving response | Closure | Change in domestic real investment from a 10 trillion won transfer (trillion won) | Number of equilibria with the “Other” equation omitted | Residual of the omitted “Other” equation (won) |
| --- | --- | --- | --- | --- |
| Maintained | Baseline closure | −8.755 | 1 | 4.20–4.49 |
| Maintained | Fixed foreign savings | −12.237 | 1 | 4.20–4.49 |
| Blocked | Baseline closure | −5.796 | 1 | 4.20–4.49 |
| Blocked | Fixed foreign savings | −8.467 | 1 | 4.20–4.49 |

Note: All four models maintain the household payment response to governments. The number of equilibria is the number of economic equilibria for each transfer over the whole continuous interval from 0 to 10 trillion won. The residual is the range, over the whole interval of transfers, of the value that remains when the equilibrium is substituted into the omitted “Other” goods market equation. The method of certification and detailed results are given in Online Appendix SI3.3.

When the equilibria of the four models were substituted into the omitted “Other” goods market equation, a residual of about 4.20–4.49 won remained (Table 6). The ratio of this residual to the average benchmark output of the 33 industries was within the numerical tolerance.

How much does the fall in investment in the base case change when household budgets are balanced? Only the consumption budget coefficients of the five quintiles were corrected so that each household budget balances exactly, and the equilibrium without the policy and the equilibrium with the 10 trillion won transfer were calculated again. The fall in domestic real investment, evaluated at benchmark prices, was 0.0692 won smaller than before the correction. It has to be certified separately whether the corrected system has only one equilibrium. A system in which all other accounting relationships are also balanced exactly needs a separate certification.

Next, we test whether the computation chain reproduces the solution of the full model under other policy and parameter conditions.

## 5.4. Reproducing the calculations in new cases

Can the computation chain that explained the fall in investment in the base case predict the results of the full model for other policies? We considered 56 new cases that differ in the recipients and amount of the transfer, government consumption, productivity, world prices, and other conditions. The changes in investment, consumption, and other indicators were first obtained with the computation chain. The full model was then solved separately, starting from the benchmark equilibrium of each case, and the two results were compared. The indicators and tolerances for comparison were set before the predictions (Section 4.4).

The 36 cases in Fig. 6(a) change the recipients, financing source, or amount of the transfer (1–80 trillion won) or the elasticities, or they change government consumption and production tax rates. Of these, 34 cases met the tolerances for all indicators with the first prediction.

The two open diamonds in Fig. 6(a) are cases in which foreign savings are fixed and 80 trillion won is transferred. In case 8, the transfer goes to Q1 households with the comparison SAM, and in case 12 it goes to Q2 households with the benchmark SAM. In both cases, we did not at first find an interval containing the rate of return on capital at which capital demand and supply match. The search steps were narrowed and the prediction was repeated before the full model was solved, and the results met the tolerances set at the beginning.

The 20 cases in Fig. 6(b) change productivity, world prices, or production tax rates, or apply several shocks together, and all of them passed with the first prediction. Among the 56 cases, the point with the largest error ratio is case 2 in Fig. 6(b), in which productivity is changed. The difference between the changes in exports obtained by the two methods was about 259 won, or about 0.026% of the tolerance of 1 million won.

The classification of active goods and exporting industries was maintained in the 56 cases. The solution of the full model was reproduced with the first prediction in 54 cases and after the interval search was refined in 2 cases (Online Appendix SI3.4).

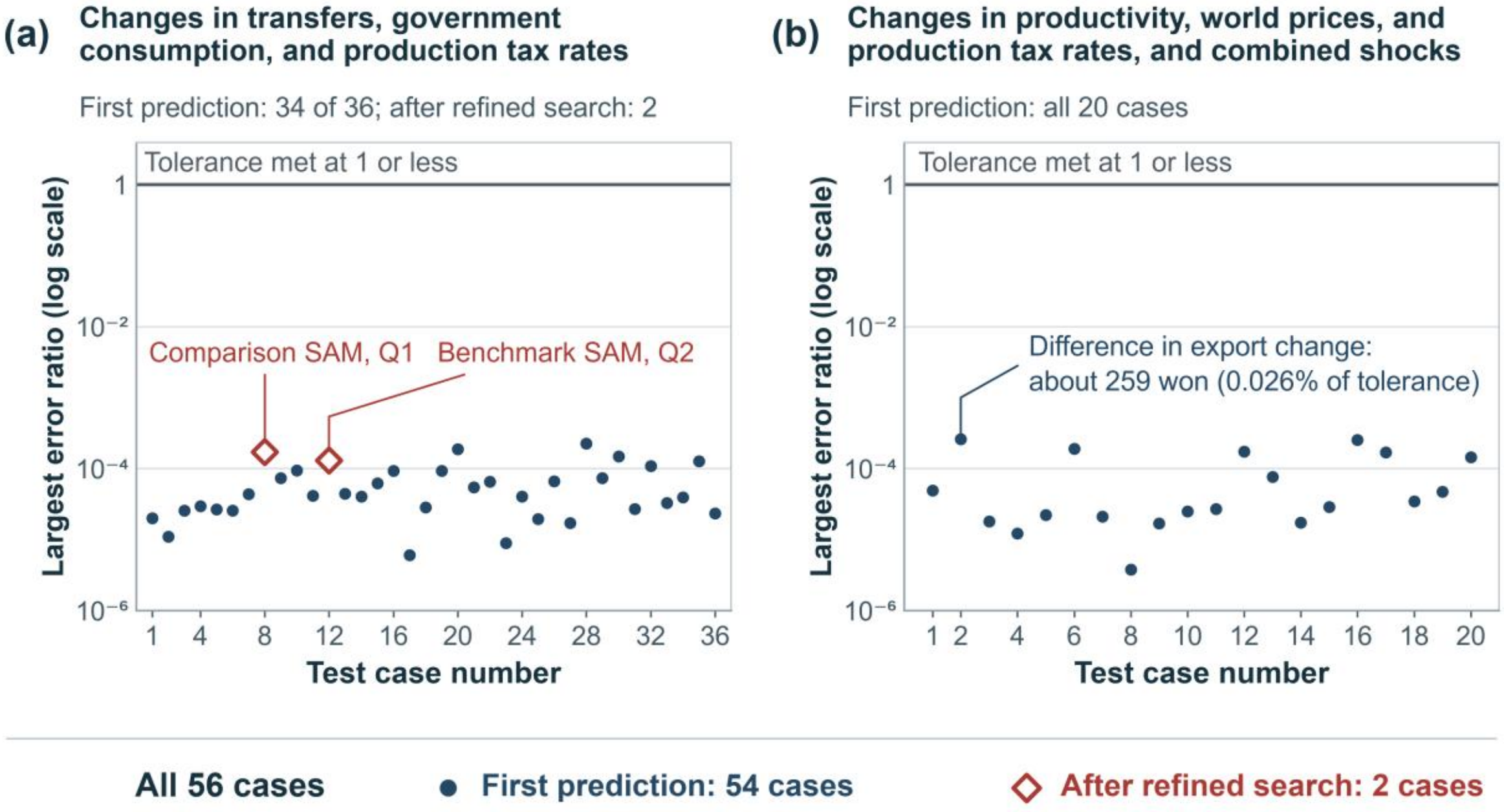

**Fig. 6. Comparison of the predictions of the computation chain with the solutions of the full model in 56 new cases.** Panel (a) compares 17 indicators in each of 36 cases, and panel (b) compares 18 indicators in each of 20 cases. Each point represents one case. The horizontal axis is the number of the test case in each group. The absolute difference between the two calculated values was divided by the tolerance for each indicator, and the largest of these values is shown on the vertical axis on a log scale. All indicators of the case meet the tolerances if this value is 1 or less. Filled circles are cases that passed with the first prediction, and open diamonds are cases that passed after the interval search was refined.

### 5.5. How the omitted equation affects path contributions

If two calculations give the same policy result, do they also assign the same contribution to each path? Consider the base case, in which the central government transferred 10 trillion won to Q1 households. Let P1 be the path through which the income of Q1 households affects domestic real investment by way of the rate of return on capital and enterprise income. The linear response near the benchmark equilibrium was divided with the income-feedback partition in Section 4.5, and only the equation omitted when solving the model was changed to compare the contribution of P1.

The column “Final change in investment” in Fig. 7(a) shows that domestic real investment fell by 8.755 trillion won whether the “Other” goods market equation or the real estate goods market equation was omitted. However, the column “P1 contribution” shows that the contribution of this path was +0.4089 trillion won when the “Other” equation was omitted and −0.7261 trillion won when the real estate equation was omitted. The same path appeared to reduce the fall in investment in one case and to increase it in the other.

Fig. 7(a) shows that the sign changes at the first arrow, which connects the income of Q1 households with the rate of return on capital. When only the income of Q1 is increased and the income of other institutions is fixed, output by industry and the amount of capital needed depend on which market is cleared. When the “Other” equation was omitted and the real estate market was cleared, the rate of return on capital rose. In contrast, when the real estate equation was omitted and the “Other” market was cleared, the rate of return on capital fell. In the final equilibrium, which reflects the income of all institutions and the responses of the markets, the rate of return on capital rose by about 0.336% in both cases (Online Appendix SI3.5).

The row “Real estate − Other” in Fig. 7(a) shows that the contribution of P1 fell by 1.1350 trillion won and the remaining endogenous contribution increased by the same amount. The total linear endogenous contribution was +1.2455 trillion won in both cases. The policy equilibrium was the same within numerical tolerance under the 74 conventions with different omitted equations, and so was the total linear response. In 71 of these 74 conventions, P1 is defined and the sum of the contributions by stage converges. Fig. 7(b) shows that, among these conventions, the contribution of P1 was lowest, at −0.726 trillion won, when the real estate goods market equation was omitted and highest, at +0.491 trillion won, when the education goods market equation was omitted.

In this way, the contribution of the same path changed sign when the policy and the grouping of variables were kept unchanged and only the equation omitted when solving the model was changed. The way variables are grouped also affects the contributions by stage. The contribution of stage 0 is −0.456 trillion won when the same linear response is divided with the income-feedback partition and +0.447 trillion won when it is divided with the market partition. Therefore, when the contributions of paths are reported, it is necessary to state how the variables were grouped and which equation was omitted and to show how much the contributions change with these choices.

**(a) Step at which the sign changes in path P1**

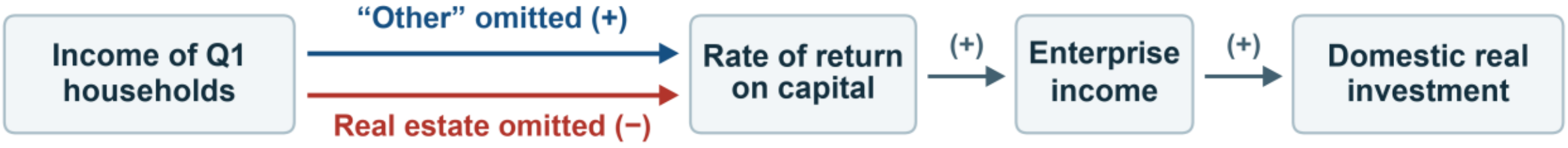

When only Q1 income was raised in the intermediate calculation, the rate of return on capital moved in opposite directions. In the final equilibrium, it rose by 0.336% in both cases.

(trillion won)

| Omitted goods market equation | P1 contribution | Remaining endog. contribution | Total linear endog. contribution | Final change in investment |
|---|---|---|---|---|
| Other | **+0.4089** | +0.8366 | +1.2455 | −8.755 |
| Real estate | **−0.7261** | +1.9716 | +1.2455 | −8.755 |
| Real estate − Other | −1.1350 | +1.1350 | 0 | 0 |

**(b) Contribution of P1 by omitted equation**

71 convergent cases · 1 nonconvergent (reference)

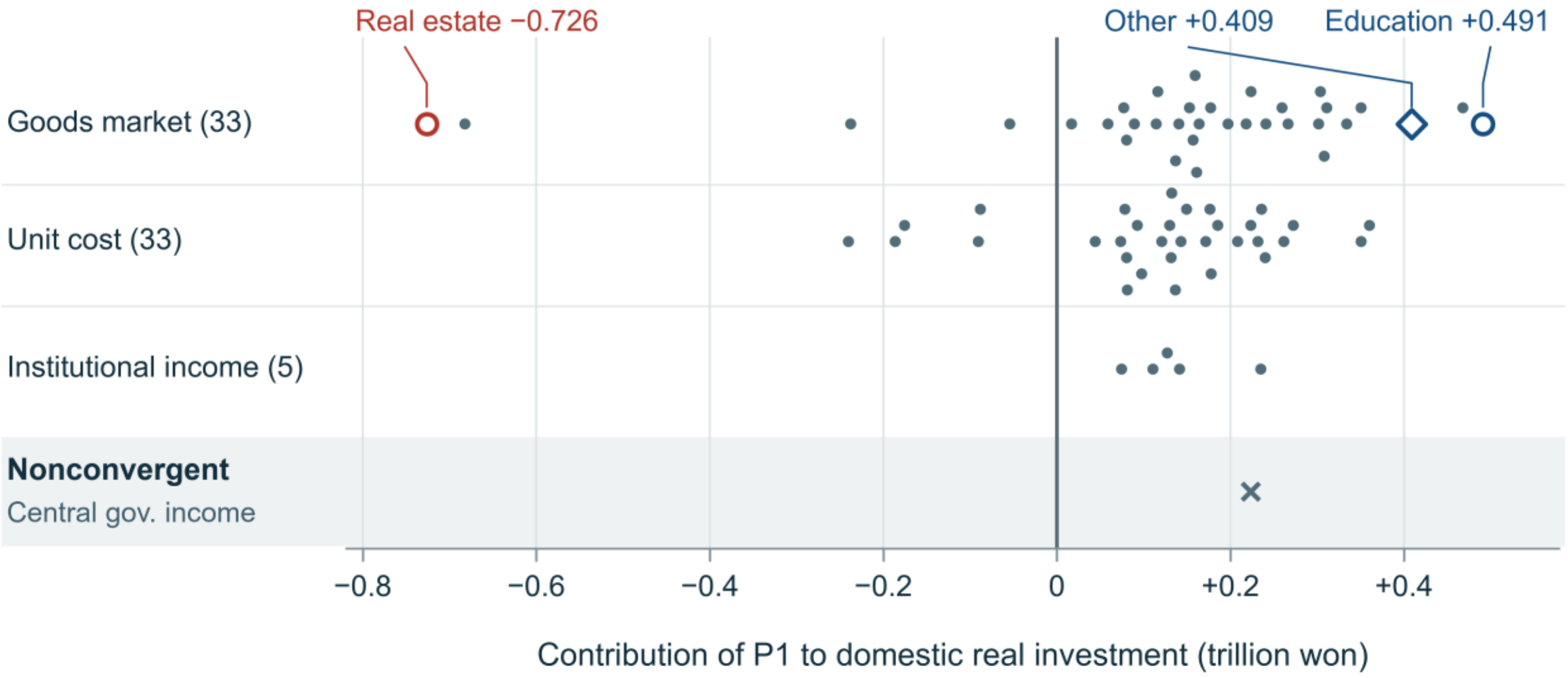

**Fig. 7. Contribution of path P1 by omitted equation.** The arrows in (a) show the response of the next variable to an increase in the previous variable near the benchmark equilibrium. The response of the rate of return on capital to Q1 income was obtained with the income of other institutions fixed. The total linear endogenous contribution in the table is the sum of P1 and the remaining endogenous contribution. The final change in investment was obtained by solving the full model. A 0 in the “Real estate − Other” row means that the two values are the same at the digits shown. Each point in (b) is the result of omitting one equation, and the open diamond is the case in which the “Other” goods market equation is omitted. P1 is not defined when the income equation of Q1 households or of enterprises is omitted. When the central government income equation is omitted, the sum of the contributions by stage does not converge, and the value is shown for reference (×) (Online Appendix Table SI17).

## 6. Discussion and conclusions

A CGE model can be used to calculate how much consumption and investment change when the government pays transfers to households. However, prices, production, and income are determined together. Therefore, it is difficult to know through which paths a policy effect arises and how it depends on data and assumptions. This is why CGE models are often called “black boxes.” In this paper, we proposed a method to open this black box. The method links the equations of a model in the order of calculation and traces policy results along this computation chain to coefficients and source data. For this purpose, we built a social accounting matrix (SAM) and a static national CGE model with Korean data for 2020 and analyzed an income transfer policy of the central government.

When the central government transferred 10 trillion won to households in the first income quintile without additional financing, domestic real investment fell by 8.755 trillion won. We followed the changes in investment funds along the computation chain and found that savings fell for the central government, which paid the transfer, and for the Q1 households, which received it. An increase in foreign savings covered part of the fall in investment funds, and price adjustment also made the fall in investment smaller.

Why did savings fall for the households that received the transfer? The average saving share of Q1 households was −0.411 in the benchmark SAM. The model applies this negative share to additional income. Net savings therefore fall when total receipts increase. The fall in investment was reduced to 5.796 trillion won when the net savings of households in each of the five quintiles were fixed at their pre-transfer amounts. In contrast, the fall increased to 12.237 trillion won when the household saving response was maintained and foreign savings were fixed.

Opening the black box also helped us identify which data and assumptions to examine first. After accounting for the size of each transaction in the benchmark SAM, we found that the fall in investment was most sensitive to the net savings of Q1 households. Of the assumptions we examined, the rule for adjusting savings and investment had the largest effect.

Total household receipts, consumption, and net savings were the same in both SAMs. When we used each SAM’s own saving shares, investment fell more with the benchmark SAM. When we applied the same marginal saving coefficients to both SAMs, investment fell more with the comparison SAM. We therefore need to examine how income is allocated across quintiles and whether average saving shares should also apply to additional income.

The computation chain that explained the base case could predict the results of the full model for other policies. In 54 of 56 new cases that differ in the recipients and amount of the transfer, productivity, world prices, and other conditions, the first predicted values agreed within the tolerances with the values obtained by solving the full model separately. For the other 2 cases, the search steps for the rate of return on capital were narrowed and the prediction was repeated before the full model was solved, and both cases met the same criteria.

In the four models that combine the two closures with and without the household saving response, there was exactly one economically admissible equilibrium for each transfer from 0 to 10 trillion won when the “Other” goods market equation was omitted. Then, is the contribution of each path to the change in investment also determined uniquely?

In the base case, we kept the transfer policy fixed and omitted a different equation in each of 74 cases. The policy equilibrium and the total linear response agreed across all 74 cases within numerical tolerance. One path runs from the income of Q1 households through the rate of return on capital and enterprise income to investment. However, its contribution was +0.409 trillion won when the “Other” goods market equation was omitted and −0.726 trillion won when the real estate goods market equation was omitted. This is because the rate of return on capital responded to the increase in the income of Q1 households in opposite directions, depending on which market was cleared in the intermediate calculation. Therefore, when the contributions of paths are presented, it is necessary to state how the variables were grouped and which equation was omitted and to show how much the contributions change with these choices.

In this paper, we examined how policy effects were calculated and under which conditions their explanation holds in a static national CGE model of Korea for 2020. A separate empirical analysis is needed to examine how closely the assumptions used in the model, especially those on household savings, match the behavior of actual households. The computation chain and the verification method proposed in this paper can be used to analyze the saving behavior of households, to compare the policy results of different CGE models, and to show how policy effects are transmitted between regions.

First, the computation chain can be used to find the coefficients that strongly affect a policy result, and their basis can then be checked with household-level data. In our case, it is necessary to examine how Q1 households adjust consumption and savings when they receive a transfer. If income and consumption are defined in the same way as in the model and the saving response to additional income is estimated, this estimate can be used in place of the average saving share in the benchmark year to show how much the fall in investment changes.

The computation chain can also explain why different CGE models of the same policy give different results. Suppose that the fall in investment from the same transfer differs between two models. A computation chain that fits the structure of each model can be constructed to compare how much investment funds and the investment price changed in each model, and the equations and coefficients that cause the difference can then be found. If the household saving rule or the method of government financing is made the same in both models, one assumption at a time, and the models are solved again, we can see how each assumption affected the difference between the two results.

The computation chain can also be applied to a multiregional CGE model to trace how the effect of a policy in one region is transmitted to other regions. For example, if households in one region use a transfer to buy more food and beverages, the demand for agricultural products and transport services in other regions may also change. Interregional transactions and income flows show which industries in which regions increase production and which region’s households receive the income. Furthermore, we can examine how much the contribution assigned to the same path changes with the way regions and industries are grouped.

In the base case, domestic real investment fell by 8.755 trillion won under all 74 omission conventions we examined. The way we calculated the contributions, however, affected which paths appeared to make the fall larger and which appeared to cover part of it. Turning the “black box” of CGE models into a “glass box” in this way allows us to trace which data and assumptions a policy effect comes from and to check under which conditions the explanation of the result holds. The academic contribution of this paper is that it traces the basis of policy results back to the source data and shows that the contribution assigned to the same path can change sign with the method of calculation even when the equilibrium is determined uniquely. We hope that this method will be used to present and review the policy results of CGE models together with their basis.

## CRediT authorship contribution statement

Ji-Won Park: Conceptualization, Methodology (design of the CGE model, development of the computation chain, and design of procedures for explaining and verifying CGE policy results), Software (implementation and calibration of the CGE model and development of the code for explanation and verification), Validation, Formal analysis (policy experiments and decomposition of results),

Visualization, Writing – original draft, Writing – review & editing. Woosung Kim: Methodology (design of the SAM based on the transaction ledger and design of the CGE model), Data curation (construction of the SAM and documentation of data sources), Software (development of the code for building the SAM and implementation and calibration of the CGE model), Formal analysis (comparison of the two SAMs and checks of the coefficients derived from the SAM), Writing – original draft, Writing – review & editing.

## Declaration of competing interest

The authors declare that they have no known competing financial interests or personal relationships related to this research.

## Acknowledgments

This work was supported by the Ministry of Education of the Republic of Korea and the National Research Foundation of Korea (NRF-2026S1A5B5A16005080).

## Data availability

The Python and GAMS codes and the 2020 benchmark SAM are available on GitHub at https://github.com/jwpark-regional-science/glassbox-cge. Both programs reproduce the main results of the 10 trillion won transfer experiment. Additional calculation files are available from the corresponding authors upon request. The household-level data of the Survey of Household Finances and Living Conditions must be obtained directly from the Microdata Integrated Service (MDIS) of the Ministry of Data and Statistics, Republic of Korea.

## Declaration of generative AI use

The authors used Claude (Anthropic) to write calculation code and to edit the English text. To save time and reduce costs, the authors used Claude (Opus 5.5, Fable 5.1, and Fable 5.2) to run the model and interpret and review the results (Section 4.4). The authors reviewed the manuscript and the calculated results, approved the submission, and take responsibility for all content of the research.

**Online Appendix (Supplementary Information)**

# From Black Box to Glass Box:
## Explaining and Verifying Policy Effects in a Computable General Equilibrium Model of Korea

**Ji-Won Park[a],† and Woosung Kim[b],†**

[a] School of Business Administration and Economics, University of Ulsan · [b] Gyeonggi Research Institute · † Co-corresponding authors: Ji-Won Park, jp429@cornell.edu; Woosung Kim, woosungkim@gri.re.kr

SI1 explains how a national social accounting matrix (SAM) was built with Korean data for 2020. It shows how the transactions in the source data were recorded in the accounts and how household income was divided among the five quintiles. In SI2, the coefficients of a static national computable general equilibrium (CGE) model are determined with the benchmark SAM, and the equilibria before and after the policy are obtained. In SI3, we follow the computation chain to find why domestic real investment fell by 8.755 trillion won when the central government transferred 10 trillion won to households in the first income quintile (Q1).

Unless otherwise stated, amounts are in trillion won. Unrounded values are used in the calculations, and rounded values are shown in the tables and figures.

## SI1. Building the 2020 social accounting matrix (SAM) for Korea

Kim and Ga (2024) built an interregional social accounting matrix (SAM) to examine how the fiscal spending of Gyeonggi Province affects industries and households in the province and in the rest of the country. They linked the 2015 regional input–output tables with the income and expenditure of institutions, divided households into five income quintiles, and distinguished the central government from local governments. Household income and consumption were allocated to the quintiles in proportion to their shares in the Household Income and Expenditure Survey. The differences between the input–output tables and the national accounts were placed in a balancing account so that the receipts and payments of each account match. They used the completed SAM to obtain multipliers and compared the effects of support payments by region and by quintile. They noted the use of 2015 data as a limitation and suggested a CGE model based on this SAM as future work. We adopted their account design because it links government transfers to the receipts and payments of each household quintile.

In this study, we examine why the demand for domestic investment goods falls when transfers are paid to Q1 households. In the model, savings are part of investment funds. Therefore, we need to know how much income Q1 households received from each source and how much remained as savings after consumption and other payments. For this purpose, we linked the 2020 input–output tables with the national accounts and built a new national SAM.

Transactions among industries and the total receipts and payments of each institution were matched to the published statistics. Transactions for which the amount by counterpart institution is not directly known were allocated to match the totals of the payers and the receivers. Household income was allocated using quintile shares by income source obtained from the household-level data of the Survey of Household Finances and Living Conditions. The net savings of each quintile are its total receipts minus consumption and other payments. Net savings by quintile therefore depend on how household income is divided. The sum of the net savings of the five quintiles was compared with the national accounts. The source data and allocation rule used for each transaction were recorded in the transaction ledger.

The benchmark SAM and the comparison SAM were made from these data. The benchmark SAM was used in the base analysis, which opens the black box of the national CGE model. In this analysis, the central government transferred 10 trillion won to Q1 households without additional financing. The changes in investment funds and prices were followed along the computation chain, and the basis of the saving share of Q1 was traced. The comparison SAM was constructed by changing the rule that allocates income across quintiles while keeping aggregate household income and consumption constant. The same policy was then calculated with the comparison SAM to see how the method of allocating income affects the fall in investment (Section 5.2 of the main text).

## SI1.1. Data, account system, and transaction ledger

Production and use by industry were obtained from the input–output tables of the Bank of Korea. The amounts exchanged among households, enterprises, governments, and the rest of the world were obtained from the national accounts. The income for 2020 in the 2021 Survey of Household Finances and Living Conditions was used to divide household income among the five quintiles, and the expenditure shares by consumption purpose in the 2020 Household Income and Expenditure Survey were used to divide consumption (Table SI1).

**Table SI1. Data used to build and check the 2020 national SAM**

| Data and statistical table | Year | Coverage | Items used and purpose | Role |
| --- | --- | --- | --- | --- |
| Bank of Korea, Regional Input–Output Tables, total transactions table (Table A, producer prices) | 2020 | 17 regions × 33 sectors, million won | Transactions of 17 regions aggregated into 33 national sectors. Intermediate transactions, value added, and final use; imports by purchaser; private consumption by commodity (including households and nonprofit institutions serving households) | Total |
| ECOS 2.1.4.2 Income Accounts by Institutional Sector | 2020 | Converted from billion won to million won | Total payments and receipts by institution of factor income, property income, taxes, social contributions, benefits, transfers, and pension adjustments, and net savings. Property income and other current transfers by counterpart institution were estimated from these totals | Total, constructed estimate, check |
| ECOS 2.1.7.1.3 Final Consumption Expenditure of Households by Purpose | 2020 | Sum of four quarters, 13 domestic consumption purposes | Total consumption by purpose. The allocation by purpose of the net adjustment for consumption abroad, used to convert to a resident basis, is an assumption of the authors | Total, assumption |
| ECOS 2.1.7.3.1 Final Consumption Expenditure of Nonprofit Institutions Serving Households by Purpose | 2020 | 5 consumption purposes | The sum of the 5 consumption purposes is 41.669 trillion won. The equal division among the five quintiles is an assumption of the authors | Total, assumption |
| ECOS 2.1.8.3 Total Revenue, Total Expenditure, and Net Lending of General Government by Subsector | 2020 | Central and local governments and social security funds | Transactions of the central and local governments divided by item, and local government net savings matched to the published value of 11.4229 trillion won | Total, allocation share, check |
| KOSIS DT_1L9U103 Household Income and Expenditure Survey, household balance per household by income quintile (nationwide, households with one or more members) | 2020 | Annual and quarterly | 12 consumption categories in the annual data matched to the 13 consumption purposes to obtain expenditure shares by quintile and the amounts captured by the survey (estimated by the authors). Quarterly data used to check the surplus ratio by quintile | Allocation share, check |

| **Data and statistical table** | **Year** | **Coverage** | **Items used and purpose** | **Role** |
|---|---|---|---|---|
| MDIS Survey of Household Finances and Living Conditions, household master file (public use) | 2021 survey | 18,187 households | Household-level source data used to calculate the quintile shares of income, payments, assets, and debts. Income and payments are for 2020; assets and debts are balances as of March 31, 2021 | Allocation share |
| Income and payment shares calculated from the Survey of Household Finances and Living Conditions | 2020 | Income for the year, calculated by the authors | Household weights applied to total current income, 5 income sources, and 4 payment items to obtain the quintile shares of each item | Allocation share, assumption |
| Asset and debt shares calculated from the same survey | 2021 | Balances as of March 31, calculated by the authors | Insurance and financial consumption allocated by the insurance expenditure shares in the Household Income and Expenditure Survey and the shares of financial assets and debts. The housing cost difference treated as imputed rent, and the operating surplus other than mixed income in the comparison SAM, allocated by the value shares of owner-occupied dwellings | Allocation share, assumption |
| KOSIS DT_1HDAAB04 household income by income source and income quintile | 2021 survey | Income for 2020 | Quintile shares of current income and five income sources obtained from the household-level data compared with the published values | Check |
| ECOS 2.1.11.1 Household Distributional Accounts | 2018–2024 | Experimental statistics | Comparison of the household coverage, the definitions of income and savings, and the 2020 income shares. Changes by quintile and regression analysis | Check, comparison of alternatives |
| ECOS 2.1.4.4 Capital Accounts by Institutional Sector | 2020 | — | Net savings and gross fixed capital formation by institution compared | Check |
| ECOS 2.3.1.1 Key Indicators of the Flow of Funds | 2020 | Sum of four quarters | Difference between the uses and sources of funds by institution (financial surplus or deficit) summed and compared | Check |

Note: In the column “Role,” “total” is a total to be matched, “check” is a comparison with external data, and “comparison of alternatives” is a comparison with an alternative rule. The national accounts were obtained from the Economic Statistics System of the Bank of Korea (ECOS), the published household survey tables from KOSIS, and the household-level data from the Microdata Integrated Service (MDIS). The Household Income and Expenditure Survey was produced by Statistics Korea, and the Survey of Household Finances and Living Conditions was produced by Statistics Korea, the Financial Supervisory Service, and the Bank of Korea. Financial assets include rental deposits paid, and debts include rental deposits received. The conditions for using the household-level data are given in SI1.3.

The value of the same 2020 statistic differs by the data version retrieved. In the ECOS data of the Bank of Korea retrieved on July 3, 2026, household net savings are 158,578.3 billion won, while in an earlier version they are 151,944.5 billion won. The sum of the net savings of the five quintiles obtained with Eq. (S9) was about 71.12 million won smaller than the value retrieved on July 3, 2026, in both SAMs. This difference was within 1 billion won, the tolerance for comparison with published values. It is difficult to find from the data provided why the two versions differ.

The official income quintiles of the Survey of Household Finances and Living Conditions are based on household current income, not divided by household size. The Household Income and Expenditure Survey is based on monthly household income, including non-current income. Because the two surveys differ in their samples and income criteria, we linked income and consumption between quintiles of the same rank. The consumption of nonprofit institutions serving households was divided equally because its use by quintile is not known. The household distributional accounts of the Bank of Korea exclude these institutions, include quasi-corporations, and define the quintiles by equivalized gross disposable income (Park, 2025, Table 2; see also OECD, 2024).

The benchmark SAM and the comparison SAM were each made in the same two steps. First, the transactions in the published statistics and survey data were recorded in 45 accounts. Next, the use of domestic goods was distinguished from payments for imports, and the government was divided into central and local governments. This gives the model input data with 46 accounts (Table SI2).

**Table SI2. Accounts of the SAM for data construction and the SAM for model input**

| Category | Data construction | Model input | Composition |
| --- | --- | --- | --- |
| Commodities and activities | 33 | 33 | 33 national sectors in which activities and commodities are combined |
| Factors of production | 2 | 2 | Compensation of labor and operating surplus. The consumption of fixed capital by industry is recorded in the capital account row and the column of the industry |
| Enterprises | 1 | 1 | Financial and nonfinancial corporations combined |
| Households | 5 | 5 | Five income quintiles. Consumption of nonprofit institutions included |
| Government | 1 | 2 | Divided into the central government (including social security funds) and local governments in the model input |
| Accumulation, inventories, and rest of the world | 3 | 3 | Capital account, inventories, and rest of the world |
| Total | 45 | 46 | One account added by dividing the government |

In a SAM, the receipts of each account are recorded in its row and the payments in its column (Pyatt and Round, 1985; Round, 2003). Let $T_{ij}$ be the amount that account $j$ pays to account $i$. The balance condition is that the row sum and the column sum of the same account are equal.

$$\sum_j T_{ij} = \sum_j T_{ji} \quad (\text{for all } i) \tag{S1}$$

One cell can contain several transactions. For example, the amount the government pays to households includes several kinds of benefits and transfers. In the transaction ledger, each of them is written in one row, with the receiving and paying accounts, the transaction type, the amount and unit, the source item, the allocation share, and the basis of adjustment. Let $L(i, j)$ be the set of transaction rows of cell $(i, j)$, $v_\ell$ the amount of each row, and $H_\tau$ the specified total of transaction type $\tau$. The following two sums can then be checked.

$$T_{ij} = \sum_{\ell \in L(i,j)} v_\ell, \quad \sum_{\ell:\, type(\ell)=\tau} v_\ell = H_\tau \tag{S2}$$

The first sum checks whether adding up the ledger gives the cell values of the SAM. The second checks whether the total set from the source data is kept when one transaction type is divided among several cells.

## SI1.2. Linking production, imports, and institutional transactions, and allocating household income and consumption

The input–output tables show what and how much each industry produces and where the goods produced and the imports are used. To build a national SAM, we also need to know who receives the income generated in production and how they spend it. In this section, production and the uses of imports were first obtained from the input–output tables. Next, the amounts exchanged among households, enterprises, governments, and the rest of the world were linked with the national accounts. Finally, the income and consumption of all households were divided among the five quintiles with the Survey of Household Finances and Living Conditions and the Household Income and Expenditure Survey.

**Production and imports.** We aggregated the transactions of the 17 regions in the regional input–output tables to obtain the production and use of 33 national industries. Imports were classified by use for each of the 33 commodities. There are 40 uses: the intermediate inputs of 33 industries, private consumption, government consumption, private investment, government investment, inventories, valuables, and exports.

Commodity imports in the input–output tables are 663.936 trillion won. We moved 22.226 trillion won (3.35% of imports) from the import row to the government row to match net taxes on production and imports in the national accounts. The adjustment was divided in proportion to the import value of each commodity $c$ before the adjustment, $M_c^0$, so that total payments by industry are kept. Imports after the adjustment are given by Eq. (S3), in trillion won.

$$M_c = M_c^0 - \Delta \frac{M_c^0}{\sum_{c'} M_{c'}^0}, \quad \Delta = 22.226 \tag{S3}$$

Commodity imports recorded in the SAM for data construction are 641.710 trillion won. Table SI3 starts from commodity imports in the input–output tables and shows the amounts and uses recorded in the SAM. The last row is the model input value, which adds the external payments of the factor, institution, and capital accounts to commodity imports.

**Table SI3. Coverage of imports and external payments (trillion won)**

| Item | Amount | Coverage |
| --- | --- | --- |
| Commodity imports in the input–output tables | 663.936 | All commodity imports before the adjustment to the tax total |
| Commodity imports in the SAM for data construction | 641.710 | Commodity imports recorded in all uses after 22.226 trillion won was moved to the government row |
| Imports for intermediate use, household consumption, fixed investment, valuables, and inventories | 640.472 | Imports used for inventories were fixed at −0.281 trillion won. Imports used for exports, 1.239 trillion won, are excluded from this amount. |
| External payments in the SAM for model input | 687.227 | Sum of commodity imports and the external payments of the factor, institution, and capital accounts |

**Transactions among institutions.** The national accounts show the total amounts each institution received and paid as property income and other current transfers. These two totals were matched to estimate how much each institution paid to each other institution. An initial matrix was first made by multiplying total payments by total receipts, and its rows and columns were then adjusted alternately to match the published totals. This is called the biproportional adjustment method (RAS). The adjusted matrix $RAS$ is obtained by multiplying the initial matrix $A$ by the matrix of row adjustment coefficients $R$ on the left and the matrix of column adjustment coefficients $S$ on the right (Bacharach, 1970). Transactions within the household sector were restricted, and those within some institutions were estimated and then offset when the accounts were consolidated. Related methods of matrix adjustment are given in Junius and Oosterhaven (2003) and Robinson et al. (2001).

Employers’ social contributions of 140.8 trillion won were recorded both as an amount that households received as compensation of employees and as an amount that households paid to the social insurance system. The adjustment for pension entitlements is an item that adds changes in the pension rights of households to their savings. In the original table of the Bank of Korea, it is shown as the adjustment for the change in the net equity of households in pension funds, and it was recorded separately from cash transfers. Compensation of employees from and to the rest of the world was used to link the compensation of labor generated in the domestic economy with that received by residents.

**Household income.** The total amounts that households received from labor, capital, enterprises, governments, and the rest of the world were divided among the five quintiles by source. Let $w_h$ be the weight of household $h$ in the Survey of Household Finances and Living Conditions, $y_{\tau,h}$ the amount of income item $\tau$, and $Q_q$ the set of households in quintile $q$. Eq. (S4) is the share of each quintile in the survey-weighted total of the income item. Where the definitions of the national accounts and the survey items differ, the variable and share used instead were recorded in the ledger.

$$\kappa_{\tau,q} = \frac{\sum_{h \in Q_q} w_h y_{\tau,h}}{\sum_h w_h y_{\tau,h}} \tag{S4}$$

In the benchmark SAM, the total of each income source was kept, while each quintile’s share of total receipts was matched to its share of current income in the survey. The initial allocation shares of capital income are the averages of the quintile shares of business income and property income. Let $Y_{s,q}$ be the income that quintile $q$ received from source $s$, $R_s$ the total by source, and $\pi_q$ the share of quintile $q$ in current income. The two conditions in Eq. (S5) were met at the same time.

$$\sum_q Y_{s,q} = R_s, \quad \sum_s Y_{s,q} = \pi_q \sum_s R_s \tag{S5}$$

Total receipts in the SAM cover more than current income in the survey. In the benchmark SAM, we assume that each quintile’s share of total receipts equals its share of current income in the survey.

In the comparison SAM, we allocated income by source and added up the amounts for each quintile. For all sources except capital income, we used the same initial allocation shares as in the benchmark SAM.

For capital income, we used two shares from the survey. We allocated mixed income of 53.329 trillion won according to each quintile’s share of business income. We allocated the remaining operating surplus of 51.318 trillion won according to its share of owner-occupied housing assets. When the constraint that matches total receipts by quintile to the current income shares in the survey is removed, the total receipts of Q1 increase by 25.67 trillion won compared with the benchmark SAM. When capital income is then allocated in proportion to the shares of the comparison SAM, they increase by a further 1.54 trillion won. These two differences were obtained by changing the rules for dividing benchmark-year income one after the other.

The amount that one institution paid to households contains several types of transactions. Examples are property income, the adjustment for pension entitlements, social benefits (excluding social transfers in kind), and other current transfers that enterprises paid to households. The detailed payments $v_{p,\tau,q}$ were allocated so that the total by transaction type of each paying institution $p$, $H_{p,\tau}$, and the total that the institution paid to quintile $q$, $T_{p \to q}$, are both kept. The values estimated above were used for the totals of property income and other current transfers between institutions.

$$\sum_q v_{p,\tau,q} = H_{p,\tau}, \quad \sum_\tau v_{p,\tau,q} = T_{p \to q} \tag{S6}$$

The values of the two 45-account SAMs differ in the 25 cells that allocate five income sources to five quintiles and in the 5 cells for net savings by quintile. Consumption by quintile and the savings of all households are the same. The share of Q1 in the total receipts of all households is 4.253% in the benchmark SAM and 5.927% in the comparison SAM. In the household distributional accounts of the Bank of Korea, the share of Q1 is 4.273% in gross primary income and 6.846% in gross disposable income. The definition of income used for comparison determines which SAM is closer to these values. The ratio of the survey-weighted total to the national accounts total differs by source: 80.3% for labor income, 123.3% for business income, 85.7% for property income, and 78.6% for public transfer income.

**Household consumption.** The national accounts show consumption by purpose, the input–output tables show it by commodity, and the Household Income and Expenditure Survey shows it by consumption purpose and income quintile. We first linked consumption by purpose in the national accounts with the 33 commodities in the input–output tables and then allocated each amount in proportion to the expenditure shares in the survey. The same rule was applied to the two SAMs.

Of the 13 household consumption purposes, housing was divided into the amount captured by the survey and the remaining difference. The five consumption purposes of nonprofit institutions were added to the 14 items obtained in this way. Consumption by residents abroad and by nonresidents in Korea was adjusted to match the sum of the 19 items to private consumption in the input–output tables, 984.088 trillion won. The housing difference of 102.363 trillion won was treated as imputed rent and allocated in proportion to the shares of owner-occupied housing assets. For insurance and finance, the quintile shares of financial assets and of debt were first averaged, and the result was then averaged with the quintile shares of insurance premiums in the survey. The survey expenditure shares of the purpose were applied to items only partly captured by the survey.

Private consumption by commodity is positive for 30 commodities, 0 for construction, and negative for basic metals and “Other.” The negative amounts were allocated separately with their signs kept. Let $A$ be the set of combinations allowed between commodity $i$ and consumption item $g$, and let $X_{i,g}$ be the amount allocated to a combination. Eq. (S7) is the condition that matches the remaining totals by commodity, $C_i^+$, and the totals by item, $C_g$. We used a maximum flow test to check whether the allowed combinations can match the two sums at the same time, and then applied RAS.

$$\sum_{g:(i,g)\in A} X_{i,g} = C_i^+,\ \sum_{i:(i,g)\in A} X_{i,g} = C_g,\ X_{i,g} \geq 0 \tag{S7}$$

Assigning the negative amounts of basic metals and “Other” to “personal care and other” is a provisional assumption. In Eq. (S7), the column total was set to the original total of “personal care and other” minus the sum of the two commodities, about −0.806 trillion won. In Eq. (S8), the amounts set aside were added back with their original signs. Let $\sigma_{g,q}$ be the quintile shares by consumption item and $Z_{i,q}$ the amount allocated with its original sign kept. Consumption by commodity and quintile is then given by Eq. (S8). The difference between the sum of these values and total private consumption in the input–output tables was less than 1 million won.

$$C_{i,q} = \sum_{g} X_{i,g}\, \sigma_{g,q} + Z_{i,q} \tag{S8}$$

### SI1.3. Net savings by quintile, account balances, and model input

SI1.2 divided household income and consumption among the five quintiles. In this section, net savings by quintile were first obtained. The net savings of all households are the same in the two SAMs, but the net savings of Q1 depend on how income is divided. Next, the two 45-account SAMs were converted into model input data with 46 accounts, and we checked whether the receipts and payments of each account match within the tolerance. Finally, the two SAMs were each grouped into 8 accounts, and the receipts and payments of households were divided among the five quintiles (Table SI4).

**Balancing the accounts with net savings.** The amounts in the input–output tables were used for transactions by industry and inventories. For households, the net savings of each quintile, $S_q$, were obtained by subtracting consumption $C_q$ and other payments $P_q$ from total receipts $Y_q$. For enterprises, governments, and the rest of the world, we first calculated the difference between receipts and payments before recording savings. This difference was entered in the capital account as the savings of the institution. When household income was reallocated, the net savings of each quintile were recalculated.

$$S_q = Y_q - C_q - P_q \tag{S9}$$

The net savings of all households are 158.578 trillion won in both SAMs. However, the net savings of Q1 are −28.405 trillion won in the benchmark SAM and −1.189 trillion won in the comparison SAM (Table 3 of the main text). In the benchmark SAM, the net savings of Q1 divided by its total receipts of 69.158 trillion won give an average saving share of −0.411. The baseline model applies this share to additional income. Therefore, net savings fall by about 0.411 won when the total receipts of Q1 households increase by 1 won. This saving rule is given after Eq. (S15) in SI2.1. The average saving share is a value obtained from the data, and applying it to additional income is a behavioral assumption.

**Adjustments for model input.** First, each purchaser’s spending on imports was moved to payments to the rest of the world, and the government account was split into central and local government accounts. The SAM then has 46 accounts (V). Next, a lower bound was applied to the compensation of capital, and the negative amounts in specified cells were corrected (A). Eq. (S10) shows this sequence, which was applied to the two SAMs.

$$SAM_{46,CGE} = A\left(V\left(SAM_{45,data}\right)\right) \tag{S10}$$

The value of imports was subtracted from each purchaser’s commodity purchases and moved to the external payments of that purchaser. Imported consumer goods were allocated in proportion to the consumption shares of the quintiles for the same commodity. At this stage, cells in which imports exceed purchases were kept at their calculated values.

The shares of the central and local governments were set with the accounts of general government by subsector (2.1.8.3) and the income accounts by institutional sector (2.1.4.2) in ECOS. Social security funds were included in the central government. The local government ratio of each item was applied to production taxes, government consumption, and the operating surplus of the government. Current taxes, social contributions, social benefits, and property income exchanged with households; current taxes and property income exchanged with enterprises; and property income exchanged with the rest of the world were also divided by item. We calculated the central and local government shares separately for total payments from households and total payments to households. We applied the same shares to all five quintiles. Other current transfers, for which the local government share is not published, were kept in the central government. Government purchases of imports were allocated according to the local government ratio of government consumption, and the reattributed import taxes were kept in the central government. In the 46-account SAM, we allocated the 22.226 trillion won in Eq. (S3) across industries in proportion to the value of imported intermediate inputs used by each industry. A balancing adjustment of 110.330999 trillion won from the central government to local governments was recorded to match local government net savings to the published total of 11.4229 trillion won. This benchmark transfer is a residual inferred from the local government accounts. In the policy experiments, the central government pays an additional 10 trillion won to Q1 households after the benchmark data are completed.

We set the lower bound for capital compensation at 0.1% of each industry’s total input in the 45-account SAM. In the 45-account SAM, total input includes imports of the corresponding commodity. When capital compensation was below this level, we added the shortfall. We reduced capital compensation in other industries in proportion to the amount by which it exceeded 0.2% of their total input. We applied these adjustments to the 46-account SAM. The offsetting amount was adjusted in the central government tax row to keep total payments by industry and national factor income. The shortfall is 3.660 trillion won, of which coal and petroleum products account for 95.3% and public administration for 4.6%. The negative operating surplus and the original zeros were left in the SAM for data construction. In the SAM for model input, the negative cells of specified blocks within intermediate inputs, household consumption, and investment were set to 0, and only the allowed cells were adjusted to match the original row and column sums of the block. We retained negative entries for inventories, net taxes, and savings, including Q1 net savings.

**Checking the balance errors.** The sum of payments was subtracted from the sum of receipts for each account, and the largest absolute value of these differences was checked. The construction tolerance of the 46-account model input data is 10,000 won, and both SAMs meet this criterion. The largest difference is 5 won in the benchmark SAM and 7 won in the comparison SAM when the cells stored to six decimal places in million won are summed again. The SAM was also compared with the published statistics. For example, the difference between general government savings in the SAM and in the national accounts is 116.54 million won, which is within the tolerance of 1 billion won applied to this comparison.

To check the results from the allocation shares onward, the public-use household master file of the Survey of Household Finances and Living Conditions (series DOI 10.23333/PN.50150141.V3.1) must be obtained from MDIS, Ministry of Data and Statistics. In this study, the 2021 survey (18,187 households) of Statistics Korea, the Financial Supervisory Service, and the Bank of Korea was extracted on July 4, 2026. The reference year of income is 2020, and the reference date of assets and debts is March 31, 2021. The household-level data are not redistributed, in accordance with the conditions of use. The authors compared the aggregated keys obtained again from the same source data, and the SAM for model input to which they were applied, with the values used in the analysis.

**The completed national SAM.** Table SI4(a) shows the benchmark SAM and the comparison SAM, each grouped into 8 accounts. The transaction amounts of the two SAMs are the same to the digits shown in the table when households are combined into one account. However, total receipts, net savings, and saving shares differ when households are divided into five income quintiles (Table SI4(b)).

**Table SI4. Macro SAM of Korea and household accounts by income quintile, 2020**

(a) Transactions among 8 accounts in the benchmark SAM and the comparison SAM (trillion won)

| Receipts ↓ / Payments → | Industries | Factors | Households | Enterprises | Central government | Local governments | Capital and inventories | Rest of the world | Total receipts |
|---|---|---|---|---|---|---|---|---|---|
| **Industries** | 2,031.4 | — | 889.7 | — | 184.9 | 164.7 | 570.2 | 716.3 | 4,557.2 |
| **Factors of production** | 1,444.0 | — | — | — | — | — | — | 0.9 | 1,444.9 |
| **Households** | — | 1,089.5 | — | 270.0 | 193.8 | 40.2 | — | 32.5 | 1,626.0 |
| **Enterprises** | — | 352.7 | 141.3 | — | 27.3 | 0.3 | — | 21.0 | 542.7 |
| **Central government** | 112.4 | 1.0 | 310.7 | 90.7 | — | — | — | 4.6 | 519.4 |
| **Local governments** | 78.7 | 0.1 | 16.6 | 10.6 | 110.3 | — | — | 0.3 | 216.6 |
| **Capital and inventories** | 423.3 | — | 158.6 | 147.3 | −2.1 | 11.4 | 6.8 | −89.7 | 655.8 |
| **Rest of the world** | 467.4 | 1.7 | 109.1 | 24.1 | 5.0 | 0.1 | 78.7 | 1.2 | 687.2 |
| **Total payments** | 4,557.2 | 1,444.9 | 1,626.0 | 542.7 | 519.4 | 216.6 | 655.8 | 687.2 | 10,249.8 |

(b) Uses of total receipts by income quintile (trillion won) and saving shares

| Category | Total receipts | Domestic consumption | Other payments | Net savings | Saving share |
|---|---|---|---|---|---|
| Q1 | **69.158 (96.375)** | 77.869 | 19.695 | **−28.405 (−1.189)** | **−0.411 (−0.012)** |
| Q2 | **158.010 (173.135)** | 119.860 | 49.233 | **−11.083 (4.042)** | **−0.070 (0.023)** |
| Q3 | **258.586 (253.362)** | 160.663 | 83.549 | **14.373 (9.149)** | **0.056 (0.036)** |
| Q4 | **389.246 (372.627)** | 213.288 | 133.690 | **42.268 (25.649)** | **0.109 (0.069)** |
| Q5 | **750.964 (730.465)** | 318.042 | 291.497 | **141.425 (120.927)** | **0.188 (0.166)** |
| All households | 1,625.963 | 889.722 | 577.664 | 158.578 | 0.098 |

Note: (a) Rows show receipts, and columns show payments. Industries are the sum of 33 commodities and activities, factors are the sum of labor and capital, and capital and inventories are the sum of the capital account and the inventory account. The central government includes social security funds. The 1.2 trillion won in the cell where the rest-of-the-world row and column meet is imports for re-export. The total at the bottom right is the sum of all transactions. “—” is 0. (b) Cells with different values are shown in bold in the order benchmark SAM (comparison SAM). Equal values are written only once, and negative values are marked with −. Other payments are the amounts paid to enterprises, governments, and the rest of the world and include purchases of imported consumer goods. Net savings are total receipts minus domestic consumption and other payments. The saving share is net savings divided by total receipts. The saving share of all households was obtained by dividing the sum of the net savings of the five quintiles by the sum of their total receipts. Amounts are transactions before the additional transfer of 10 trillion won by the central government. Totals and shares were calculated from unrounded amounts.

## SI2. Building and solving the static national CGE model

The 158.6 trillion won in the cell where the household column and the capital and inventories row meet in Table SI4(a) is the sum of the net savings of the five quintiles in Table SI4(b). In the model, the savings of each quintile are calculated separately. When a transfer changes the total receipts of households, their consumption and savings change, and the change in savings is reflected in investment funds. Below, we start from the equations for production costs and prices and link the savings of households, governments, and the rest of the world to the demand for domestic investment goods. These relationships hold together in the same equilibrium.

### SI2.1. Production, income, expenditure, and market clearing

The model consists of 33 industries and 8 institutions (enterprises, five household quintiles, the central government, and local governments). The total quantities of labor and capital are fixed, and the two factors move between industries. Therefore, changes in employment appear in the allocation of labor among industries, and employment in the whole economy is constant. The equations below describe a static national CGE model with the benchmark technology and capital stock (Dervis et al., 1982; Hosoe et al., 2010).

## Production costs, domestic sales, and exports

Industry $i$ combines labor and capital to produce value added. Given the wage $W$ and the rate of return on capital $WK$, the cost of one unit of value added, $c_{VA,i}$, is obtained from a constant elasticity of substitution (CES) function. $A_i^{VA}$ is the scale parameter calibrated from benchmark transactions, and $d_{L,i}$ and $d_{K,i}$ are the distribution parameters. The elasticity of substitution between labor and capital, $\sigma$, is 0.8.

$$c_{VA,i} = \frac{1}{A_i^{VA}} \left[ d_{L,i}^{\sigma} W^{1-\sigma} + d_{K,i}^{\sigma} WK^{1-\sigma} \right]^{\frac{1}{1-\sigma}}, \quad \sigma = 0.8 \tag{S11}$$

Multiplying output $Q_i$ by the value-added coefficient per unit of output, $a_{VA,i}$, gives the quantity of value added needed. Eq. (S11a) shows the labor $L_i$ and capital $K_i$ used to produce this quantity.

$$Q_{VA,i} = a_{VA,i} Q_i,$$

$$L_i = Q_{VA,i} \left( A_i^{VA} \right)^{\sigma-1} \left( \frac{d_{L,i} c_{VA,i}}{W} \right)^{\sigma},$$

$$K_i = Q_{VA,i} \left( A_i^{VA} \right)^{\sigma-1} \left( \frac{d_{K,i} c_{VA,i}}{WK} \right)^{\sigma} \tag{S11a}$$

Adding the cost of domestic and imported intermediate goods, production taxes, and the consumption of fixed capital to the cost of value added gives the cost of one unit of output, $c_i$. Here, $a_{ji}$ is the input coefficient of commodity $j$ in industry $i$, $PD_j$ is the domestic price, and $m_i$ is the import coefficient. The world import price $PWM$ is converted into domestic currency by multiplying it by the exchange rate $e$. Even if the relative price of domestic and imported intermediate goods changes, the quantity of each used for one unit of output is constant. Production taxes $t_i$ and the consumption of fixed capital $d_i$ are also fixed as amounts per unit of output.

$$c_i = \sum_j a_{ji} \, PD_j + m_i e \cdot PWM + t_i + d_i + a_{VA,i} c_{VA,i} \tag{S12}$$

Output is divided into domestic sales $D_i$ and exports $E_i$. In exporting industries, when the export price converted into domestic currency ($e \cdot PWE$) rises relative to the domestic price, the ratio of exports to domestic sales increases. The elasticity of transformation $\psi$ of the constant elasticity of transformation (CET) function is 2. $\xi_{D,i}$ and $\xi_{E,i}$ are the distribution parameters calibrated from benchmark domestic sales and exports.

$$\frac{E_i}{D_i} = \left( \frac{\xi_{D,i} e \cdot PWE}{\xi_{E,i} PD_i} \right)^{\psi}, \quad \psi = 2 \tag{S13}$$

Eq. (S13a) shows the output price $PO_i$ and the quantities of domestic sales and exports that correspond to this ratio. $\Theta_i$ is the CET scale parameter. Industries with no benchmark exports sell all their output in the domestic market. Thus, $E_i = 0$, $D_i = Q_i$, and $PO_i = PD_i$.

$$PO_i = \frac{1}{\Theta_i} \left[ \xi_{E,i}^{-\psi} (e \cdot PWE)^{1+\psi} + \xi_{D,i}^{-\psi} PD_i^{1+\psi} \right]^{\frac{1}{1+\psi}},$$

$$E_i = Q_i \left( \frac{\Theta_i^{\eta} \xi_{E,i} PO_i}{e \cdot PWE} \right)^{\frac{1}{1-\eta}},$$

$$D_i = Q_i \left( \frac{\Theta_i^{\eta} \xi_{D,i} PO_i}{PD_i} \right)^{\frac{1}{1-\eta}}, \quad \eta = \frac{\psi+1}{\psi} \tag{S13a}$$

In industries that produce, the output price equals the unit cost ($PO_i = c_i$). In Eq. (S8), $C_{i,q}$ denotes household expenditure on commodity $i$ in quintile $q$, including expenditure on imports. In the model, purchases of imports were moved to external payments. In Eqs. (S13b) and (S15), $C_{i,q}$ denotes the quantity of domestically produced commodity $i$ consumed by households in quintile $q$. Domestic sales correspond to the sum of intermediate demand, household consumption $C_{i,q}$, government consumption $G_{i,g}$, investment demand $I_i$, and inventory demand $INV_i^0$. Government consumption and inventories are fixed in real terms. Total labor demand across industries must equal the supply of labor. The same condition holds for capital. The market equations used in the direct solution are given in SI2.3.

$$D_i = \sum_j a_{ij} Q_j + \sum_q C_{i,q} + \sum_g G_{i,g} + I_i + INV_i^0,$$

$$\sum_i L_i = \overline{L}, \quad \sum_i K_i = \overline{K} \tag{S13b}$$

## Institutional income, household consumption, and savings

The payments of one institution are the receipts of another. If the total receipts of the eight institutions are written as the vector $Y$ and the payment shares between institutions as the matrix $\Phi$, this relationship becomes Eq. (S14). The order of $Y$ is enterprises, household quintiles 1–5, the central government, and local governments. The payment shares are calculated in the benchmark SAM with the total receipts of the paying institution as the denominator.

$$Y = \Phi Y + b \;\Leftrightarrow\; (I - \Phi)Y = b \tag{S14}$$

$b$ contains receipts other than the proportional payments between institutions. Labor income is the sum of the compensation of labor by industry plus labor income received from abroad, and capital income is obtained in the same way. The two incomes are divided among the institutions by the benchmark allocation shares, and the fixed external receipts of each institution are added. Production taxes by industry are added to the receipts of the governments, and the additional lump-sum transfer $d_q$ is added to the receipts of the recipient households. Total receipts here are the sum of the transactions recorded in the SAM and cover more than cash income.

Households in quintile $q$ allocate their total receipts $Y_q$ to the domestic consumption budget, other payments, and net savings. The three shares are $c_q$, $p_q$, and $s_q$, respectively. Other payments include the amounts paid to other institutions and to the rest of the world. The quantity of commodity $i$ consumed is obtained by multiplying the domestic consumption budget $CB_q$ by the expenditure share of the commodity, $\beta_{i,q}$, and dividing by the domestic price.

$$c_q + p_q + s_q = 1, \quad CB_q = c_q Y_q, \quad C_{i,q} = \frac{\beta_{i,q} CB_q}{PD_i} \tag{S15}$$

Household net savings are $S_q = s_q Y_q$. The average saving share of Q1 in the benchmark SAM is −0.411. The baseline model applies this share to additional income. Net savings thus fall by about 0.411 won when the total receipts of Q1 increase by 1 won. Negative net savings alone cannot distinguish the part due to borrowing from the part due to the sale of assets. The sum of the three budget shares and the sum of the expenditure shares by commodity are each defined to be 1. Small differences remain in the stored coefficients, and the results of correcting the household consumption budget coefficients are given in SI3.3.

For enterprises, the ratio of their own net savings to total receipts in the benchmark SAM is applied to their total receipts after the policy. The savings of government $g$ are total receipts minus the cost of domestic government consumption, existing payments, and the additional transfer. Existing payments to institutions and to the rest of the world are set as a constant share $p_g$ of total receipts. The lump-sum transfer added by the policy is added to the receipts of the recipient households (Eq. (S14)) and recorded in the expenditure of the central government (Eq. (S16)). The real quantity of government consumption is fixed, but its cost changes when prices change.

$$S_g = Y_g - \sum_i P D_i G_{i,g} - p_g Y_g - 1_{\{g=central\}} \sum_q d_q \tag{S16}$$

The indicator function in Eq. (S16) is 1 for the central government and 0 for local governments.

### Foreign savings and the demand for domestic investment goods

Foreign savings $S_F$ are external payments minus external receipts. The payments in Eq. (S16a) include purchases of imported intermediate goods $M$, the external payments of each institution $e_hY_h$, the shares of labor and capital income paid abroad, and the fixed external payments of the capital and inventory accounts. The receipts include export revenue and the fixed external receipts of institutions and factors.

$$S_F = M + \sum_h e_h Y_h + \phi_{L,EXT} Y_L + \phi_{K,EXT} Y_K$$

$$+Pay_{K \to EXT} + Pay_{INV \to EXT}$$

$$- \sum_i e \cdot PWE \, E_i - \sum_h Pay_{EXT \to h} - Pay_{EXT \to L} - Pay_{EXT \to K} \tag{S16a}$$

$M$ is the sum of the import quantities by industry, $m_iQ_i$, valued at the price in domestic currency, $e \cdot PWM$. $\varphi_{L,EXT}$ and $\varphi_{K,EXT}$ are the shares of labor and capital income allocated to the rest of the world, respectively. $Y_L$ and $Y_K$ are total labor and capital income, respectively, including external receipts. The arrow in $Pay$ points from the payer to the receiver. In Eqs. (S16a) and (S17), $h$ refers to enterprises, the five household quintiles, the central government, and local governments. In the subscripts of $Pay$, $K \to EXT$ means the external payments of the accumulation account, and $EXT \to K$ means the external receipts of capital as a factor of production.

The domestic investment budget $IB$ is obtained by adding the savings of households, enterprises, and governments and foreign savings to the consumption of fixed capital $CFC$, and then subtracting the external payments of the capital account and the cost of inventories. The consumption of fixed capital is the sum of $d_iQ_i$ over industries. The cost of inventories includes the value of the fixed domestic inventories at the prices in that equilibrium and the external payments of the inventory account.

$$IB = CFC + \sum_h S_h + S_F - Pay_{K \to EXT} - InvCost_{INV},$$

$$P_I = \sum_i \theta_i \, PD_i, \quad I = \frac{IB}{P_I} \tag{S17}$$

The investment price index $P_I$ is the average of domestic prices weighted by the benchmark shares of domestic investment expenditure, $\theta_i$. Domestic real investment $I$, that is, real investment in domestically produced goods, is the investment budget divided by this index, and the demand for investment goods by commodity is $I_i = \theta_iI$. The policy effect is the difference between the values of $IB/P_I$ obtained in the two equilibria. Benchmark domestic investment is 563.108 trillion won. The 642.086 trillion won recorded in the accumulation account of the SAM for data construction includes purchases of imports.

## SI2.2. Calibration, closures, and policy experiments

We set benchmark prices to 1 and obtained the input coefficients, the expenditure and payment shares, and the distribution and scale parameters of the CES and CET functions from the transaction amounts in the SAM. This is called calibration. For example, the input coefficient in Eq. (S12) is the amount of intermediate goods that one industry purchased from another divided by the benchmark output of the purchasing industry. The elasticities of substitution and transformation were specified separately. Table SI5 shows which account values are used in which equation.

**Table SI5. Obtaining the benchmark values and coefficients of the model from the benchmark SAM**

| Concept | How it is obtained from the benchmark SAM | Related equations |
| --- | --- | --- |
| Benchmark output and intermediate inputs | Benchmark output is the row sum of the commodity. The amount of intermediate goods that commodity $j$ supplies to industry $i$ is divided by the benchmark output of industry $i$. | (S12), (S13b) |
| Coefficients of imports, production taxes, and the consumption of fixed capital | In each industry column, the import payment in the rest-of-the-world row, the production taxes recorded in the central and local government rows, and the consumption of fixed capital in the accumulation account row are each divided by benchmark output. | (S12), (S16a), (S17) |
| Value added and factor demand | The sum of the compensation of labor and capital is divided by benchmark output. The CES distribution and scale parameters are obtained from the benchmark inputs of the two factors and the specified elasticity of substitution. | (S11), (S11a), (S12) |
| Domestic sales and exports | The cell where the commodity row and the rest-of-the-world column meet is benchmark exports. Benchmark output minus benchmark exports gives benchmark domestic sales. The CET distribution and scale parameters are obtained from benchmark domestic sales and exports and the specified elasticity of transformation. Industries with no benchmark exports sell all their output in the domestic market. | (S13), (S13a) |
| Institutional income and payment shares | The row sum of an institution is its benchmark total receipts. The payment shares are obtained by dividing transactions between institutions by the benchmark total receipts of the paying institution. | (S14) |
| Household consumption and net savings | The domestic consumption budget and net savings of each quintile are each divided by total receipts. The expenditure share of a commodity in each quintile is the consumption of the domestic commodity divided by the domestic consumption budget of the quintile. | (S9), (S15) |
| Government consumption and existing payments | Purchases of domestic commodities and payments to institutions and to the rest of the world are read from the government column. The payment share is the sum of existing payments divided by the total receipts of the government. | (S13b), (S16) |
| External transactions of factors and institutions | The amounts that labor, capital, and institutions received from abroad are read from the rest-of-the-world column. The amounts paid abroad are read from the rest-of-the-world row. The external payments of labor and capital are divided by the column sum of the factor, and the external payments of an institution are divided by its total receipts (row sum). | (S14), (S16a) |
| Investment goods, inventories, and external payments | Purchases of domestic commodities and payments abroad are read from the accumulation and inventory columns. The investment shares are obtained by dividing each purchase of a domestic commodity in the accumulation account column by the sum of the purchases of the 33 domestic commodities. | (S13b), (S16a), (S17) |

Note: Transaction shares were calculated with the amounts in the same benchmark SAM for model input. Capital as a factor of production records factor income, and the accumulation account links savings with investment. The elasticities are values specified in the model, and the reproduction of the benchmark equilibrium checks whether the given parameters and the transaction data are consistent. In the benchmark SAM, the net savings of Q1 (−28.405 trillion won) divided by its total receipts (69.158 trillion won) give an average saving share of about −0.411. The baseline model applies this share to an increase in total receipts.

The two closures differ in how the external balance is met. In the baseline closure, the exchange rate is fixed at 1. The difference between external payments and receipts becomes foreign savings and is reflected in the domestic investment budget (Eqs. (S16a) and (S17)). In the fixed-foreign-savings closure, foreign savings are fixed at their benchmark value, and the exchange rate is obtained together with the other variables so that this condition is met. The wage is 1 in both cases.

In the base policy experiment, the central government increases its transfers to all households in the first income quintile by a total of 10 trillion won above the benchmark. The size of the transfer is set outside the model. The additional transfers in the order of the quintiles are (10, 0, 0, 0, 0) trillion won. The equilibrium without the policy and the policy equilibrium are obtained separately in each setting, and the differences in domestic real investment and household real consumption are compared. SI3.2 gives the accounting treatment and the results of comparison when the assumptions are changed.

## SI2.3. Solving the model and assessing the numerical solution

### Which equations are solved?

In the baseline closure, the unknowns obtained directly are 33 domestic prices, 33 outputs, and one rate of return on capital. The corresponding 67 equations are 33 equations that match prices with unit costs, 32 domestic goods market equations, and 2 labor and capital market equations. The 8 institutional incomes are obtained within the system with Eq. (S14). In the fixed-foreign-savings closure, the exchange rate is added to the unknowns and the fixed-foreign-savings condition is added to the equations, so the model is solved for 68 unknowns. In contrast, prices are determined first in the computation chain. The 41 outputs and institutional incomes are then obtained together with 32 goods market equations, 1 labor market equation, and 8 institutional income equations (SI3.1).

In the model input and the numerical assessment, amounts are in million won (1 trillion won = $10^6$ million won). A commodity is classified as active when its benchmark output exceeds $10^{-6}$ million won. All 33 commodities are active in these data. The price of an inactive commodity is set to 1 and its output to 0. An industry is treated as exporting when its benchmark exports exceed $10^{-9}$ million won.

Among the 33 commodities, “Other” is an intermediate sector with benchmark output of 4.80 trillion won and no labor input or final demand. One goods market equation follows from the remaining equilibrium conditions when the accounting identities hold exactly. The market equation of this sector is therefore left out of the direct solution and checked separately after the solution is obtained. The choice of which equation to leave out is called the omission convention. The policy equilibria obtained with the stored coefficients under different conventions agree within numerical tolerance. SI3.5 examines whether the contributions of paths change with this choice.

### How is the solution checked?

The variables and residuals were scaled by their benchmark sizes, and the system was then solved with the nonlinear equation solver in SciPy (the hybr method of root) (Virtanen et al., 2020). The xtol of the solver is $10^{-11}$, and the maximum number of function evaluations is 400,000. The values returned by the solver were substituted into the original equations to check whether the solution and the residuals are finite and whether the largest absolute scaled residual of the equations solved directly is $10^{-8}$ or less.

In an economically admissible solution, domestic prices, the rate of return on capital, and the exchange rate are positive, and output, household income, consumption, and investment are 0 or greater. No sign condition is imposed on net savings or on the income of enterprises and governments. The numerical check uses small tolerances for the signs of quantities and covers the domestic consumption budgets of households and investment by commodity. We check separately whether the absolute value of the residual of the omitted “Other” goods market equation, divided by average benchmark output, is $10^{-6}$ or less. This procedure is called the feasibility check. It checks whether the solution and residuals are finite, whether the variables are in their admissible ranges, and whether each residual is within its tolerance.

The transfer was set to 0 and 10 trillion won in the two models that maintain both the household saving response and the payment response to governments. In these four cases, the absolute value of the residual of the “Other” goods market equation divided by average benchmark output was within the tolerance of $10^{-6}$. In SI3.3, we check the number of equilibria for each transfer from 0 to 10 trillion won in the four models that maintain the household-to-government payment response. In doing so, we distinguish the system that omits the “Other” goods market equation from the system in which this equation must also be satisfied exactly.

The static national CGE model was solved in Python. Following the computation chain, we checked the basis of the Q1 saving share in the benchmark SAM and the transaction ledger and traced how the changes in the savings of households and the central government are reflected in the investment budget. Domestic real investment in each equilibrium was obtained by dividing the nominal investment budget by the investment price index, and its change is the difference between the two equilibria. The equilibrium without the policy and the equilibrium with the 10 trillion won transfer in the baseline closure were then solved again with GAMS/CONOPT and the same stored coefficients. A solution was obtained in both cases. The change in domestic real investment between the two equilibria was −8.755355 trillion won, which agrees with the Python result to six decimal places. The next section examines the reasons for this fall in investment in terms of the changes in funds and prices.

# SI3. Tracing and verifying policy results with the computation chain

Domestic real investment falls by 8.755 trillion won in the baseline closure when the central government transfers 10 trillion won to households in the first income quintile without additional financing. The income and consumption of Q1 households increased, so why did investment fall? In this section, we start from this question to find the reasons for the fall in investment and examine how the result and its interpretation can be checked.

## SI3.1. Calculating the fall in investment and its sources of funds

In this model, investment funds are raised from savings. We first examine whose savings changed and by how much. Then the effect of price adjustment on the fall in investment is obtained, and the result of the computation chain is compared with the solution of the original equations.

### Where did investment funds fall?

The column “Change” in Table SI6(a) shows that the total receipts of Q1 households increased by 10.200 trillion won. This is the sum of the transfer and other changes in income. However, their net savings fell by 4.189 trillion won. The saving share of Q1 obtained in Table SI5 is −0.411. The model applies this share to additional income as well. Net savings thus fall by about 0.411 won for each increase of 1 won in total receipts. The domestic real consumption of these households increased by 11.396 trillion won.

The central government paid 10 trillion won to Q1 households without additional financing. Including the changes in its other revenue and expenditure, central government savings fell by 9.447 trillion won. The sum of the savings of Q1 households and the central government fell by 13.636 trillion won.

**Table SI6. The base case: a 10 trillion won transfer to households in the first income quintile**

(a) Composition of investment funds and change in domestic real investment

| Item | Benchmark equilibrium | Policy equilibrium | Change |
| --- | --- | --- | --- |
| Q1 total receipts | 69.158 | 79.358 | **+10.200** |
| Q1 domestic real consumption | 77.869 | 89.265 | **+11.396** |
| Q1 net savings | −28.405490 | −32.594966 | **−4.189** |
| Central government savings | −2.061 | −11.508 | **−9.447** |
| **① Sum of Q1 and central government savings** | **−30.466274** | **−44.102626** | **−13.636** |
| Foreign savings | −89.651 | −85.347 | **+4.304** |
| Enterprise savings | 147.304 | 147.882 | +0.578 |
| Local government savings | 11.423 | 11.871 | +0.448 |
| Sum of Q2–Q5 net savings | 186.984 | 187.192 | +0.208 |
| **② Sum of other savings** | **256.060037** | **261.597978** | **+5.538** |
| ③ Consumption of fixed capital less external payments from the capital account and inventory costs | 337.514056 | 337.357395 | −0.157 |
| **Nominal investment budget (①+②+③)** | **563.107819** | **554.852747** | **−8.255** |
| Investment price index | 1.000000000 | 1.000902463 | +0.000902463 |
| **Domestic real investment** | **563.107819** | **554.352464** | **−8.755** |

Note: Amounts are in trillion won. The additional transfer is 0 in the benchmark equilibrium and 10 trillion won in the policy equilibrium. ③ is the consumption of fixed capital minus the external payments of the capital account and the cost of inventories. The Q1 net savings and domestic real investment in the benchmark equilibrium agree to six decimal places with the Q1 net savings in the benchmark SAM and with the sum of purchases of the 33 domestic commodities for investment, respectively. Changes and totals were calculated from unrounded values.

Foreign savings covered the largest part of the fall in funds. In the baseline closure, the exchange rate is fixed and foreign savings adjust. Foreign savings increased by 4.304 trillion won, from −89.651 to −85.347 trillion won. The savings of enterprises and local governments and the sum of the net savings of Q2–Q5 households also increased. The sum of these four items increased by 5.538 trillion won.

The consumption of fixed capital less the cost of inventories and other items fell by 0.157 trillion won. Adding the changes in ① to ③ in Table SI6(a) gives the change in the nominal investment budget (Fig. 4 of the main text).

$$-13.636 + 5.538 - 0.157 = -8.255 \text{ trillion won}$$

The nominal investment budget fell by 8.255 trillion won, and the investment price index rose from 1 to 1.000902463. Dividing the nominal investment budget in the policy equilibrium by the investment price index, as in Eq. (S17), gives domestic real investment of 554.352464 trillion won, which is 8.755355 trillion won less than the 563.107819 trillion won in the benchmark equilibrium.

## How much did price adjustment change the fall in investment?

How much would investment fall if the same 10 trillion won were transferred but goods prices stayed at their pre-transfer levels? To answer this question, we kept the rate of return on capital at its benchmark value and recalculated output, income, consumption, and investment. The intermediate state obtained in this way is called State A. In the base case, the wage and the exchange rate are fixed, and the transfer does not change the coefficients of the price equations. Therefore, goods prices in State A are the same as before the transfer.

In State A, labor demand and supply are equal. However, capital demand evaluated at benchmark prices exceeds supply by 1.125 trillion won. The rate of return on capital becomes 0.336087% higher than its benchmark value when the model is solved again so that capital demand and supply also match.

## Table SI6(b). Domestic real investment in the benchmark equilibrium, State A, and the policy equilibrium

| State | Nominal investment budget | Investment price index | Domestic real investment | Compared with | Change in real investment |
|---|---|---|---|---|---|
| Benchmark equilibrium | 563.1078190 | 1.000000000 | 563.107819 | — | — |
| State A | 553.6717482 | 1.000000000 | 553.671748 | Benchmark equilibrium | **−9.436071** |
| Policy equilibrium | 554.8527466 | 1.000902463 | 554.352464 | State A | **+0.680716** |
| **Total policy effect (policy equilibrium minus benchmark equilibrium)** | | | | | **−8.755355** |

Note: Amounts are in trillion won. The nominal investment budget is shown to seven decimal places so that the contributions of the budget and the price can each be calculated. “Change in real investment” is the real investment in each row minus that of the state in the column “Compared with.” State A is a computational intermediate state used to separate the two effects. In State A, the domestic real consumption of Q1 is 89.337 trillion won, and its net savings are −32.589092 trillion won. Central government savings are −11.432 trillion won, and foreign savings are −87.125 trillion won.

Table SI6(b) shows that domestic real investment fell by 9.436 trillion won when goods prices were kept at their benchmark values. The fall in investment became smaller by 0.681 trillion won when the model was solved again so that the capital market also clears. Why did the fall become smaller even though the investment price rose?

A higher investment price reduces the quantity of investment goods that can be bought with the same budget. However, the column “Nominal investment budget” in Table SI6(b) shows that the budget also increased from State A to the policy equilibrium. The increase in the budget was divided by each of the two price indices, and the average of the two values, +1.180466 trillion won, is the contribution of the budget increase. For each budget, we then calculated how the price increase affected the quantity of investment goods that could be bought. The average of the two changes, −0.499750 trillion won, is the contribution of the price increase (Section 4.1 of the main text). Because the effect of the budget increase was larger, real investment was 0.680716 trillion won higher than in State A.

Fixed-price effect (−9.436071) + price-adjustment effect (+0.680716) = total effect (−8.755355 trillion won)

The changes in savings by institution in Table SI6(a) are an accounting breakdown of the change between the two equilibria. The change in the savings of an institution is not the investment effect of that institution alone. Table SI6(b) divides the same change in investment into two effects with State A as the reference. These steps show the order of our calculation, which should be distinguished from the order in which the economy actually adjusts over time.

## Do the values obtained with the computation chain agree with the solution of the original equations?

In the computation chain, a candidate value of the rate of return on capital is set, and 33 domestic prices are obtained first. At these prices, 32 goods market equations, 1 labor market equation, and 8 institutional income equations are solved to obtain 33 outputs by industry and 8 institutional incomes. If the sum of capital demand across industries differs from total supply, the candidate value of the rate of return on capital is changed and the calculation is repeated.

Domestic real investment obtained with the computation chain was 554.352464 trillion won, which agreed to six decimal places with the value obtained by solving the original equations directly (Table SI6(c)). It was 8.755355 trillion won less than in the benchmark equilibrium. Among 17 indicators, the largest difference in amount between the two solutions was about 11 won, in exports. Table SI6(c) shows only the main results.

**Table SI6(c). The same policy equilibrium obtained by two methods**

| Item | Computation chain | Direct solution of the original equations |
| --- | ---: | ---: |
| **Domestic real investment** | **554.352464** | **554.352464** |
| Q1 net savings | −32.594966 | −32.594966 |
| Central government savings | −11.508 | −11.508 |
| Foreign savings | −85.347 | −85.347 |
| Q1 domestic real consumption | 89.265 | 89.265 |
| Change in the rate of return on capital (%) | 0.336087 | 0.336087 |
| Investment price index | 1.000902463 | 1.000902463 |
| Nominal investment budget | 554.852747 | 554.852747 |
| Capital market mismatch | 0 | 0 |
| Largest normalized residual | $4.5 \times 10^{-13}$ | $1.1 \times 10^{-12}$ |

Note: Amounts are in trillion won. The capital market mismatch is shown as 0 when its absolute value is less than $10^{-11}$ trillion won. The largest normalized residual is the largest absolute value of the residuals of the equations divided by their benchmark sizes and has no unit. It is $9.3 \times 10^{-13}$ in the benchmark equilibrium and $2.5 \times 10^{-3}$ in State A, in which the capital market clearing condition is not imposed.

In the base case, goods prices stay the same when the rate of return on capital is kept at its pre-transfer level. Domestic real investment falls by 9.436 trillion won when output and income are obtained at these prices. The value obtained with the fixed-price multiplier was the same (Table SI6(b)).

When State A was kept the same, the two effects did not change with the way the variables were grouped. Under the 74 conventions that change the equation omitted from the solution, each of the two effects also agreed within the tolerance of $10^{-9}$ trillion won set in advance.

Both solutions omitted the “Other” goods market equation. In the baseline closure, prices can be obtained first once the rate of return on capital is set. For the calculation with the fixed-price multiplier, the Jacobian of the price equations and the coefficient matrix of the 41 linear equations for output and income must be invertible. Factor income is obtained from factor demand, and the classification of active commodities and exporting industries is maintained. In the accounting relationship given by Walras’ law, the coefficient of the omitted equation must not be 0.

When the rate of return on capital and the exchange rate were each 0.99–1.01, prices stayed within the set range, and the upper bound of the contraction coefficient was 0.9288. This result is limited to the calculation of prices near the benchmark equilibrium. In 13 industries, the condition that the value of the CET inverse price map at the origin is positive did not hold. SI3.3 gives the range over which the uniqueness of equilibrium was certified in the four models and the basis for it.

The exchange rate and goods prices can change when foreign savings are fixed, even if the rate of return on capital is kept at its pre-transfer level. SI3.2 compares the fall in investment from the same 10 trillion won transfer under different household saving rules and adjustments of foreign savings.

## SI3.2. Results that change with the assumptions

Household savings fell and foreign savings increased when the central government transferred 10 trillion won to Q1 households. When the net savings of each of the five quintiles were kept at their pre-transfer levels, the fall in domestic real investment was 2.959 trillion won smaller than in the base case. When the household saving rule was maintained and foreign savings were fixed, the fall was 3.482 trillion won larger than in the base case (Table SI7(a) and (b)).

Why did investment fall even when household savings were fixed? The two columns under “Baseline closure” in Table SI7(c) show that the savings of the central government, which paid the transfer, fell in both cases. Foreign savings covered part of that fall, but they increased less when household savings were fixed.

**Table SI7. Changes in domestic real investment by household saving and payment rules and by adjustment of the external balance**

Unit: trillion won; rate of change of the price index in %

(a) Change in investment from a 10 trillion won transfer and the additional fall when foreign savings are fixed

| Household-to-government payment response | Household saving response | Baseline closure<br>Exchange rate fixed | Fixed-foreign-savings closure<br>Exchange rate adjusts | Additional fall when foreign savings are fixed |
| --- | --- | --- | --- | --- |
| Maintained | Maintained | −8.755355 | −12.237484 | 3.482 |
| Maintained | Blocked | −5.796266 | −8.466772 | 2.671 |
| Blocked | Maintained | −9.407280 | −13.028940 | 3.622 |
| Blocked | Blocked | −6.400518 | −9.201616 | 2.801 |

(b) How much is the fall in investment reduced when the household saving response is blocked?

| Household-to-government payment response | Baseline closure | Fixed-foreign-savings closure |
| --- | --- | --- |
| Maintained | 2.959 | 3.771 |
| Blocked | 3.007 | 3.827 |
| Interaction of the two rules | +0.047672 | +0.056612 |

(c) Changes in investment funds and prices in the four models that maintain the household-to-government payment response

| Item | Baseline closure | | Fixed-foreign-savings closure | |
| --- | --- | --- | --- | --- |
| | Saving response maintained | Saving response blocked | Saving response maintained | Saving response blocked |
| Total household net savings | −3.981 | 0.000 | −3.969 | 0.000 |
| Central government savings | −9.447 | −9.491 | −9.423 | −9.473 |
| Foreign savings | +4.304 | +3.290 | 0.000 | 0.000 |
| Other funds | +0.869 | +0.736 | +1.469 | +1.194 |
| Nominal investment budget | −8.255 | −5.466 | −11.924 | −8.279 |
| Rate of change of the investment price index (%) | +0.090 | +0.059 | +0.057 | +0.034 |
| Domestic real investment | −8.755 | −5.796 | −12.237 | −8.467 |

Note: In each setting, the value before the transfer was subtracted from the value after the transfer. “Maintained” is the case in which the benchmark share is applied to additional income in all five quintiles. “Blocked” is the case in which savings, or the amounts paid to governments, are kept at their pre-transfer levels and the difference is reflected in the consumption budget of the household concerned. The interaction in (b) is the row in which the payment response is blocked minus the row in which it is maintained. Other funds in (c) are the sum of the savings of enterprises and local governments, the consumption of fixed capital, and the adjustments for inventories and external payments. Totals and differences were calculated from unrounded values.

When foreign savings are fixed, a fall in domestic savings cannot be covered by an increase in foreign savings. In this case, the effect of blocking the household saving response was larger. The same was true when the amounts households pay to governments were fixed (Table SI7(b)).

Table SI8(a) compares the marginal response of investment by transfer amount in the four models in the first two rows of Table SI7(a). In each model, the fall in investment per additional 1 trillion won was almost the same at transfers of 0 and 10 trillion won.

**Table SI8(a). Response of domestic real investment to an additional 1 trillion won at transfers of 0 and 10 trillion won (trillion won at benchmark prices per trillion won)**

| Model | $T = 0$ | $T = 10$ | Change in size |
| --- | --- | --- | --- |
| Baseline · saving response maintained | −0.875452 | −0.875616 | +0.019% |
| Baseline · saving response blocked | −0.579590 | −0.579662 | +0.012% |
| Fixed foreign savings · saving response maintained | −1.224549 | −1.222949 | −0.131% |
| Fixed foreign savings · saving response blocked | −0.847030 | −0.846325 | −0.083% |

Note: $T$ is the transfer. The slopes obtained by differentiating the original equations were converted to amounts per 1 trillion won. “Change in size” shows how much the absolute value of the slope at $T = 10$ differs from that at $T = 0$.

For each of the eight settings in Table SI7(a), the range of transfers from 0 to 10 trillion won was divided into 100 intervals of 0.1 trillion won each. The existence and local uniqueness of the solution that continues from the benchmark equilibrium were verified in all 800 intervals. Global uniqueness in the system that omits the “Other” goods market equation was certified for the four models in Table SI8(a) (SI3.3).

### Why does the order of the fall in investment between the two SAMs change?

Total household net savings are the same in the two SAMs, but the average saving share of Q1 is −0.411 in the benchmark SAM and −0.012 in the comparison SAM (Table SI4(b)). Investment fell more in the benchmark SAM when the saving shares of each SAM were applied to additional income as well (the benchmark SAM in the first row and the comparison SAM in the second row of Table SI8(b)).

The order is reversed when the two values in the same row of Table SI8(b) are compared. When the same marginal saving coefficients were applied to the two SAMs, investment fell more in the comparison SAM in all three cases.

**Table SI8(b). Changes in domestic real investment by SAM and marginal saving coefficient when 10 trillion won is transferred to Q1 (trillion won)**

| Marginal saving coefficients applied to the five quintiles | Benchmark SAM | Comparison SAM | Benchmark − comparison |
| --- | --- | --- | --- |
| Saving shares by quintile in the benchmark SAM | −8.755355 | −9.269625 | +0.514270 |
| Saving shares by quintile in the comparison SAM | −5.769855 | −6.263194 | +0.493339 |
| 0.15 in all five quintiles | −4.495001 | −4.991505 | +0.496504 |

Note: In the baseline closure, the benchmark net savings of each SAM were kept, and the marginal saving coefficient $m_q$ was applied only to the increase in total receipts. The net savings of quintile $q$ are $S_q = S_q^0 + m_q(Y_q - Y_q^0)$. The superscript 0 denotes the benchmark value of each SAM. The shares of other payments were maintained, and the domestic consumption budget was set to total receipts minus other payments and net savings.

When we applied each SAM’s own saving shares to additional income, domestic real investment fell by about 2.5 trillion won more with the benchmark SAM than with the comparison SAM (Table SI8(c)). Differences in the marginal saving coefficients increased the fall by about 3 trillion won. Differences in the other data offset about 0.5 trillion won of this amount.

**Table SI8(c). Contributions to the difference in domestic real investment responses (benchmark SAM − comparison SAM, trillion won)**

| Order of changes | Marginal saving coefficients | Other data | Total |
| --- | --- | --- | --- |
| Marginal saving coefficients first | −3.006431 | +0.514270 | −2.492161 |
| Other data first | −2.985500 | +0.493339 | −2.492161 |
| Average | −2.995965 | +0.503804 | −2.492161 |

Note: Starting with the comparison SAM, we introduced the values of the benchmark SAM in both possible orders. We calculated the contributions using the unrounded values underlying the first two rows of Table SI8(b). We gave equal weight to the two orders (Shapley, 1953).

## How do the results change when the same 10 trillion won is divided among more households?

We now keep the benchmark SAM and change the range of households that receive the 10 trillion won paid by the central government.

Fig. SI1(a) shows that the total real consumption of households increased the most, and domestic real investment fell the most, when the transfer was paid only to Q1. This was the same in both closures. The increase in consumption and the fall in investment became smaller when the recipients were extended to the bottom two quintiles and then to all households.

Fixing foreign savings made a larger difference in investment than in consumption for the same range of recipients. Fig. SI1(b) shows that the order of the three distributions was the same at every calculated point with a transfer greater than 0.

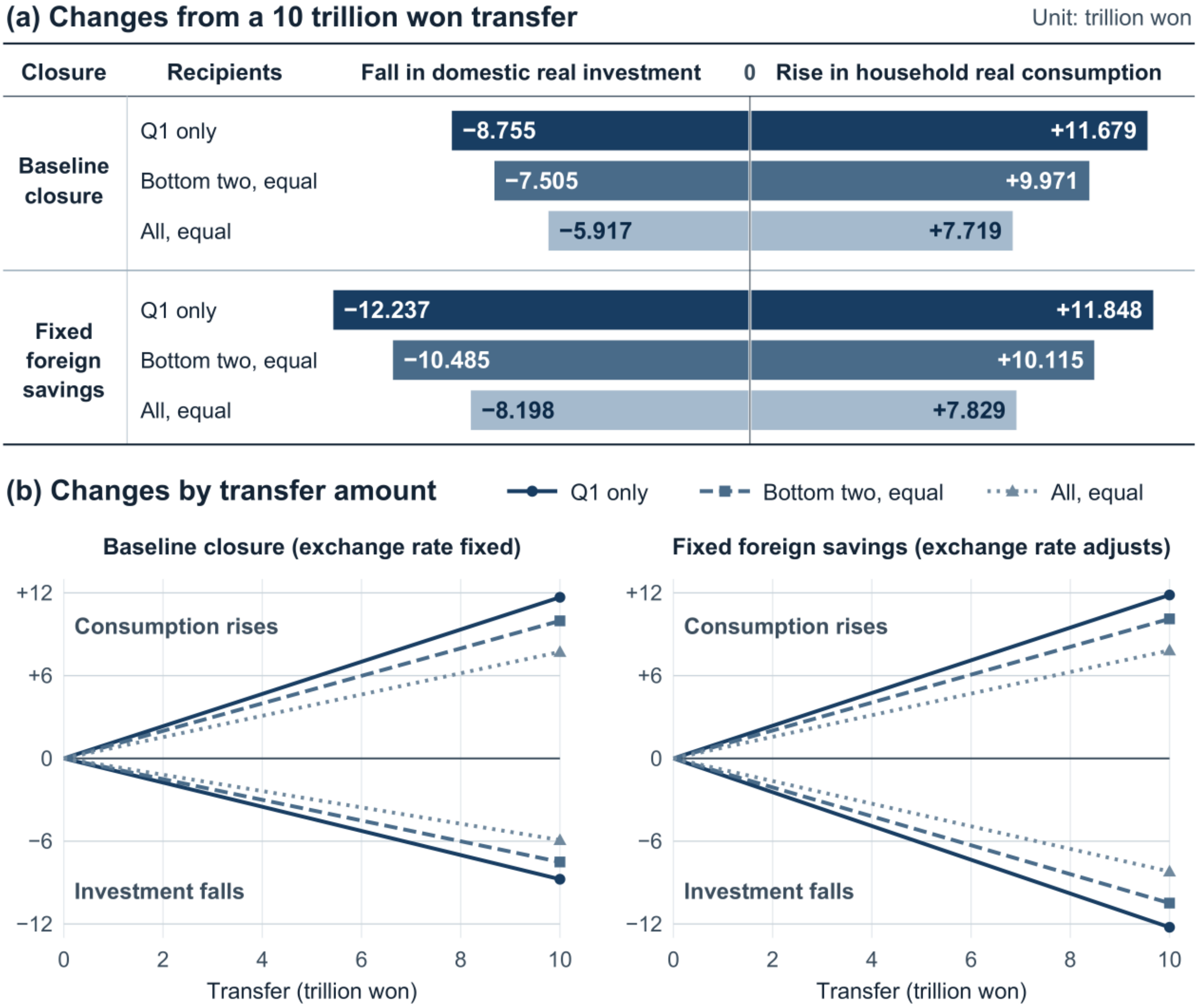

**Fig. SI1. Changes in domestic real investment and household real consumption by range of recipients.** Panel (a) shows a transfer of 10 trillion won, and panel (b) shows the transfer increased from 0 to 10 trillion won in steps of 0.1 trillion won. “Equal amounts” means that the same amount is paid to each eligible household. In each setting, the numerical solutions before and after the transfer were compared.

Fig. SI2(a) shows that the output of food and beverages increased and the output of construction fell in all four models when 10 trillion won was transferred to Q1. The direction of change differed with the closure in four industries, including computers and electronics. For example, the output of computers and electronics fell in the baseline closure and increased in the fixed-foreign-savings closure.

Fig. SI2(b) shows that the rate of increase in real consumption was highest in Q1 and became lower when the saving response was blocked.

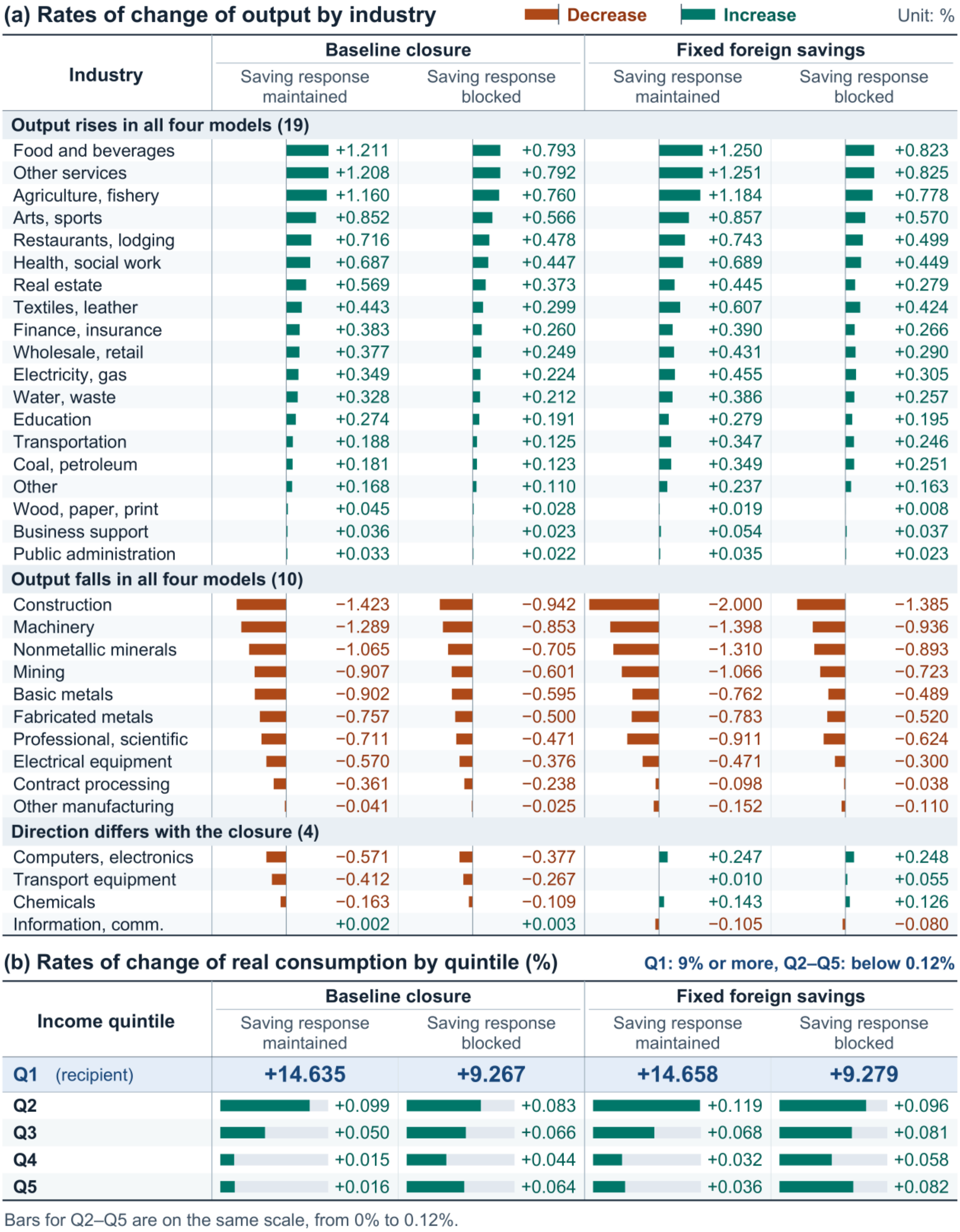

**(a) Rates of change of output by industry**

Decrease | Increase

Unit: %

| Industry | Baseline closure | | Fixed foreign savings | |
| --- | --- | --- | --- | --- |
| | Saving response maintained | Saving response blocked | Saving response maintained | Saving response blocked |
| **Output rises in all four models (19)** | | | | |
| Food and beverages | +1.211 | +0.793 | +1.250 | +0.823 |
| Other services | +1.208 | +0.792 | +1.251 | +0.825 |
| Agriculture, fishery | +1.160 | +0.760 | +1.184 | +0.778 |
| Arts, sports | +0.852 | +0.566 | +0.857 | +0.570 |
| Restaurants, lodging | +0.716 | +0.478 | +0.743 | +0.499 |
| Health, social work | +0.687 | +0.447 | +0.689 | +0.449 |
| Real estate | +0.569 | +0.373 | +0.445 | +0.279 |
| Textiles, leather | +0.443 | +0.299 | +0.607 | +0.424 |
| Finance, insurance | +0.383 | +0.260 | +0.390 | +0.266 |
| Wholesale, retail | +0.377 | +0.249 | +0.431 | +0.290 |
| Electricity, gas | +0.349 | +0.224 | +0.455 | +0.305 |
| Water, waste | +0.328 | +0.212 | +0.386 | +0.257 |
| Education | +0.274 | +0.191 | +0.279 | +0.195 |
| Transportation | +0.188 | +0.125 | +0.347 | +0.246 |
| Coal, petroleum | +0.181 | +0.123 | +0.349 | +0.251 |
| Other | +0.168 | +0.110 | +0.237 | +0.163 |
| Wood, paper, print | +0.045 | +0.028 | +0.019 | +0.008 |
| Business support | +0.036 | +0.023 | +0.054 | +0.037 |
| Public administration | +0.033 | +0.022 | +0.035 | +0.023 |
| **Output falls in all four models (10)** | | | | |
| Construction | −1.423 | −0.942 | −2.000 | −1.385 |
| Machinery | −1.289 | −0.853 | −1.398 | −0.936 |
| Nonmetallic minerals | −1.065 | −0.705 | −1.310 | −0.893 |
| Mining | −0.907 | −0.601 | −1.066 | −0.723 |
| Basic metals | −0.902 | −0.595 | −0.762 | −0.489 |
| Fabricated metals | −0.757 | −0.500 | −0.783 | −0.520 |
| Professional, scientific | −0.711 | −0.471 | −0.911 | −0.624 |
| Electrical equipment | −0.570 | −0.376 | −0.471 | −0.300 |
| Contract processing | −0.361 | −0.238 | −0.098 | −0.038 |
| Other manufacturing | −0.041 | −0.025 | −0.152 | −0.110 |
| **Direction differs with the closure (4)** | | | | |
| Computers, electronics | −0.571 | −0.377 | +0.247 | +0.248 |
| Transport equipment | −0.412 | −0.267 | +0.010 | +0.055 |
| Chemicals | −0.163 | −0.109 | +0.143 | +0.126 |
| Information, comm. | +0.002 | +0.003 | −0.105 | −0.080 |

**(b) Rates of change of real consumption by quintile (%)**

**Q1: 9% or more, Q2–Q5: below 0.12%**

| Income quintile | Baseline closure | | Fixed foreign savings | |
| --- | --- | --- | --- | --- |
| | Saving response maintained | Saving response blocked | Saving response maintained | Saving response blocked |
| **Q1** (recipient) | **+14.635** | **+9.267** | **+14.658** | **+9.279** |
| **Q2** | +0.099 | +0.083 | +0.119 | +0.096 |
| **Q3** | +0.050 | +0.066 | +0.068 | +0.081 |
| **Q4** | +0.015 | +0.044 | +0.032 | +0.058 |
| **Q5** | +0.016 | +0.064 | +0.036 | +0.082 |

Bars for Q2–Q5 are on the same scale, from 0% to 0.12%.

**Fig. SI2. Rates of change of output by industry and real consumption by quintile when 10 trillion won is transferred to Q1.** Changes are compared with the pre-transfer equilibrium of each model. In (a), the industries in each group are in descending order of the absolute rate of change in the first column. In (b), Q1 is shown only as numbers, and Q2–Q5 are shown on the same scale of 0–0.12%.

## To which data is the fall in investment most sensitive?

We examined which entries in the benchmark SAM had the greatest influence on the fall in domestic real investment. For each of the 1,540 nonzero entries, we multiplied the slope at the benchmark by 1% of the entry’s absolute value. This gave a first-order estimate of how much an increase of that size would change the policy effect.

Table SI9 shows the five items with the largest absolute values of the standardized sensitivity. The fall in investment was most sensitive to the net savings of Q1 households, followed by exports of computers and electronics and capital income allocated to enterprises. The net savings of Q1 households are smaller in size than exports of computers and electronics, but a change of the same amount had a larger effect on the fall in investment.

**Table SI9. Five items with the largest standardized sensitivity of the policy effect on domestic real investment**

| Rank | Benchmark SAM item | Benchmark value | ① 1% of absolute benchmark value | ② Slope | Standardized sensitivity ① × ② | Cumulative share |
| --- | --- | --- | --- | --- | --- | --- |
| 1 | Net savings of Q1 households | −28.405 | 0.284055 | 0.119012 | +0.03381 | 8.1% |
| 2 | Exports of computers and electronics | 182.561 | 1.825614 | 0.012079 | +0.02205 | 13.4% |
| 3 | Capital income allocated to enterprises | 352.707 | 3.527072 | −0.004631 | −0.01633 | 17.3% |
| 4 | Compensation of labor in construction | 88.060 | 0.880598 | 0.014861 | +0.01309 | 20.4% |
| 5 | Labor income of Q5 households | 500.159 | 5.001592 | −0.002613 | −0.01307 | 23.5% |

Note: 1% of the absolute benchmark value (①) was multiplied by the slope at the benchmark point (②). If the value is positive, the fall in investment becomes smaller when the amount increases. The ranks and cumulative shares are based on the absolute value of the standardized sensitivity. Amounts are in trillion won. When the accounts were balanced, items equal to 0 were kept, and the sum of squares of the adjustments to the other items was minimized. For all 1,540 items, the derivatives agreed within the tolerance with the differences obtained by solving the model again.

## Do Q1 households save less when their income rises?

As shown in Table SI9, the fall in domestic real investment was most sensitive to the net savings of Q1 households. In the benchmark SAM, we divided their net savings by their total receipts and obtained an average saving share of −0.411. The baseline model applies this share to additional income. Thus, net savings fall when income rises.

How well does this assumption reflect actual household behavior? In Table SI10(a), we compare the model assumption with the household distributional accounts of the Bank of Korea, our regression results using these accounts, and the findings of previous studies.

**Table SI10(a). The assumed saving response of Q1 households and the available evidence**

| Data and studies | What we examined | Main results | Interpretation |
| --- | --- | --- | --- |
| Baseline model | A 1 won increase in total receipts of Q1 households | Net savings −0.411 won, domestic consumption budget +1.126 won | The model applies the average shares in the benchmark year to additional income. |
| Household distributional accounts, Bank of Korea | Changes in income, consumption, and savings of Q1 households from 2019 to 2020 | Disposable income +9.24 trillion won, final consumption +2.81 trillion won, gross savings +6.39 trillion won | The changes reflect several factors that affected income and consumption during this period. |
| Regression by quintile | Relationship between changes in disposable income and consumption for Q1 and Q2, 2018–2024 | 0.84 (0.24), or 0.91 (0.40) excluding the change from 2019 to 2020 | A common slope was estimated for Q1 and Q2. Because the standard errors are large, it is difficult to determine the direction of the saving response. |
| Noh (2021) | Marginal propensity to consume by income decile, estimated using the 2019 Survey of Household Finances and Living Conditions | 0.08–0.37 for deciles 2–10 | The estimate for the lowest decile was statistically insignificant. This decile was excluded from the analysis of consumption effects. |
| Kim and Oh (2020) | Estimated increase in card sales in the sectors where the first emergency relief payments could be used, divided by the relief funds, including local government payments, that could lead to credit and debit card sales | 26.2–36.1% | This ratio does not show changes in the consumption and savings of Q1 households separately. |

Note: Disposable income and total receipts in the model differ in coverage. The change in gross savings includes a change of −0.03 trillion won in the adjustment for pension entitlements. Amounts are rounded separately. The regression used 30 annual changes across the five quintiles. The changes in consumption and disposable income were each divided by consumption in the previous year. Separate slopes for Q1–Q2 and Q3–Q5 were estimated in a single regression with year fixed effects and no separate intercept. Ordinary least squares standard errors are in parentheses. The same source data were used to recalculate independently the changes in disposable income, final consumption, gross savings, and the adjustment for pension entitlements for Q1, the consumption slope for Q1 and Q2, and the slope for all five quintiles using transfers received. This independent recalculation excluded the saving shares based on the consumption assumptions in Table SI10(b).

The household distributional accounts of the Bank of Korea show that both the disposable income and gross savings of Q1 households increased from 2019 to 2020. However, COVID-19 also affected household consumption during this period. The regression estimated a common slope for Q1 and Q2, and its standard errors were too large to determine the direction of the saving response. The two previous studies in the table also do not directly show how much Q1 households save out of additional income.

The evidence in Table SI10(a) therefore does not confirm that the average saving share of −0.411 also applies to additional income. In the model, when the marginal saving coefficient of Q1 households is raised from −0.411 toward zero, net savings and investment funds fall less for the same transfer.

## To which assumption is the fall in investment most sensitive?

We now maintain the saving rules of Q2–Q5 and assume that Q1 households save part of their additional income.

The transfer was set to 10 trillion won, and foreign savings were fixed. When investment was determined by savings, domestic real investment fell by 7.433 trillion won if Q1 households saved 0.09 won per 1 won of additional income. Investment fell by 1.766 trillion won if they saved 0.69 won, because household savings covered more of the fall in central government savings.

The fall in investment is 0 in both cases when real investment is fixed at its pre-transfer level. Household savings are then adjusted to the funds needed for investment.

We set $\kappa = 1$ when investment is determined by savings and $\kappa = 0$ when real investment is fixed and household savings are adjusted. Similarly, $\varphi = 1$ when the exchange rate is fixed and foreign savings adjust and $\varphi = 0$ when foreign savings are fixed and the exchange rate adjusts.

We changed the marginal saving coefficient of Q1, the elasticity of factor substitution, the elasticity of export transformation, $\kappa$, and $\varphi$ together and compared the fall in investment. Two ways of setting the marginal saving coefficient were paired with two bases for adjusting household savings, and 675 cases were calculated for each row of Table SI10(b), 2,700 cases in total.

The marginal saving coefficient of Q1 was set to the two values obtained by subtracting the consumption slopes in Table SI10(a) from 1 and their midpoint (0.09, 0.125, 0.16), or to three values based on assumptions about consumption in 2020 (0.09, 0.39, 0.69). We assumed that, without the support payments, consumption would have been the same as in the previous year or would have fallen by 2.68% or 5.36%. The value 5.36% is the simple average of the rates of decrease in consumption of Q3–Q5. The savings share for 2.68% is $(6.39 - 104.16 \times 0.0268) \div 9.24 \approx 0.39$. The 104.16 trillion won is the final consumption of Q1 in 2019.

The sum of household savings before adjustment, obtained from current-period income, and the sum in the benchmark year were each used as the basis for adjustment. The elasticity of factor substitution was set to 0.3, 0.6, and their midpoint, 0.45. The values 0.3 and 0.6 are close to the cross-section estimate of 0.302 and the panel estimate of 0.593, respectively, that Jeong (2015, Table 4-1) obtained after adjusting for self-employment income. The default value of 0.8 is close to the panel estimate of 0.848 before the adjustment. The elasticity of export transformation is 1, 2.5, or 4, and $\kappa$ and $\varphi$ are each 0, 0.25, 0.5, 0.75, or 1 ($3 \times 3 \times 3 \times 5 \times 5 = 675$). Between 0 and 1, household savings and investment, and the exchange rate and foreign savings, adjust together. In the comparison of 0.09 won and 0.69 won, the two elasticities are 0.6 and 4, respectively, $\kappa = 1$, and $\varphi = 0$. Here, $\kappa$ is different from the income allocation shares in Eq. (S4).

**Table SI10(b). Contributions of the assumptions to the range of the fall in domestic real investment (%)**

| Basis of the marginal saving coefficient | Basis for adjusting household savings | Marginal saving coefficient of Q1 | Savings–investment adjustment ($\kappa$) | Other three factors | Total |
| --- | --- | --- | --- | --- | --- |
| Regression by quintile | Current-period income | 4.2 | 77.0 | 18.8 | 100.0 |
| Regression by quintile | Benchmark year | 4.2 | 77.1 | 18.7 | 100.0 |
| Assumptions on consumption in 2020 | Current-period income | 35.9 | 50.3 | 13.8 | 100.0 |
| Assumptions on consumption in 2020 | Benchmark year | 35.9 | 50.4 | 13.7 | 100.0 |

Note: In each row, the difference between the largest and smallest falls in investment among the 675 cases was set to 100%. Starting with each factor at its middle value, we widened the range of one factor at a time and averaged the increase in this difference over all orders (Shapley, 1953). The other three factors are the elasticity of factor substitution, the elasticity of export transformation, and $\varphi$.

The fall in investment was 0–7.433 trillion won in all four cases. The fall in the base case, 8.755 trillion won, lies outside this range because the marginal saving coefficient of −0.411 and the elasticity of factor substitution of 0.8 were not included in this comparison.

When the range of the marginal saving coefficient of Q1 was widened, its contribution increased from 4.2% to 35.9%. However, the savings–investment adjustment made the largest contribution among the five factors in all four cases (50.3–77.1%).

In this case, the data to examine first are the net savings of Q1 households, and the assumption to review first is the adjustment of savings and investment.

### SI3.3. Is there another equilibrium under the same conditions?

Table SI7(a) shows that the fall in investment from the 10 trillion won transfer to Q1 households changed with the household saving rule and the adjustment of foreign savings. Then, can different equilibria appear under the same assumptions and the same transfer?

Table SI11 shows that all four models had exactly one economically admissible equilibrium for each transfer from 0 to 10 trillion won when the “Other” goods market equation was omitted. With the same coefficients, there was no equilibrium that also satisfied this equation exactly.

**Table SI11. Equilibrium certification results for the four models that maintain the household-to-government payment response (transfers of 0–10 trillion won)**

| Model | Number of equilibria with “Other” equation omitted | Number of equilibria with “Other” equation included | Outer regions excluded | Of which excluded by the price equations | Intervals with existence confirmed | Unresolved regions |
|---|---|---|---|---|---|---|
| Baseline closure · saving response maintained | 1 | 0 | 210 | 57 | 100 | 0 |
| Fixed foreign savings · saving response maintained | 1 | 0 | 1,355 | 338 | 100 | 0 |
| Baseline closure · saving response blocked | 1 | 0 | 209 | 57 | 100 | 0 |
| Fixed foreign savings · saving response blocked | 1 | 0 | 1,500 | 421 | 100 | 0 |

Note: The household saving response, maintained or blocked, was combined with the two closures as in the first two rows of Table SI7(a). In all four models, the payments of households to governments change with income. The two columns on the number of equilibria show, for a given transfer, how many economic equilibria satisfy the equations of the model exactly. Even when the “Other” goods market equation is omitted, the price and output of this commodity are obtained. When the household payment response to governments is blocked, as in the third and fourth rows of Table SI7(a), only the existence of the solution that continues from the benchmark equilibrium and its uniqueness in the neighborhood were confirmed.

The row “Baseline closure · saving response maintained” of Table SI11 shows 100 intervals with existence confirmed. The transfer from 0 to 10 trillion won was divided into steps of 0.1 trillion won, and interval arithmetic was used to confirm the existence of a solution over the whole of each interval. For example, a solution exists not only at 3.2 and 3.3 trillion won but also at any transfer between them.

To check whether there is another solution, we divided the range that the rate of return on capital can take into a central region near the benchmark equilibrium and the outer regions beyond it. There was no solution in the 210 outer regions excluded in the same row. In the central region, we examined how the excess demand for capital changes with the rate of return on capital. There was only one rate of return on capital at which capital demand and supply match for a given transfer.

When foreign savings are fixed, the exchange rate was also examined. There was exactly one equilibrium in the central region for each transfer in all four models, and there was no unresolved region.

Why is there no equilibrium when the “Other” goods market equation is included? A solution that satisfies all equations must also satisfy the equations that remain when this one is removed. Therefore, it is enough to check whether the demand for and supply of the “Other” commodity match in the unique solution obtained above.

When this solution was substituted into the “Other” goods market equation, a difference of 4.2001–4.4943 won at benchmark prices remained over the whole range of transfers from 0 to 10 trillion won in all four models. This difference divided by average benchmark output was smaller than the numerical tolerance. However, there was no transfer at which demand and supply matched exactly.

We corrected only the consumption budget coefficients of the five quintiles in the base case so that each household budget balances exactly, and then obtained the fall in investment again. The fall in domestic real investment from the 10 trillion won transfer was 0.0692 won smaller than before the correction. It has to be certified separately whether the corrected model has only one equilibrium.

### Basis of the assessment in Table SI11 and scope of checking

We applied the benchmark SAM and the conditions of economic admissibility in SI2.3 and maintained the 33 active commodities and the classification of exporting industries. The stored coefficients and the exponents in the equations were kept as exact rational numbers because rounding again can change the equations.

**Existence of the solution.** In the baseline closure, we used 75 equations: 33 price equations, 32 goods market equations, 2 labor and capital market equations, and 8 institutional income equations. The foreign savings condition is added in the fixed-foreign-savings closure, which gives 76. We set a narrow range around the numerical solution for each transfer interval and confirmed that the result of the Krawczyk operator lies completely inside it. This showed the existence of a solution for all transfers in the interval. Each solution was confirmed to belong to the central region.

**Range in which solutions can lie.** The labor used to produce the goods needed for government consumption and inventories cannot exceed the total labor endowment. We used this condition and the conditions on factor demand by industry, prices, the external balance, and the investment budget to obtain a range that contains all economic solutions. The rate of return on capital lies in [0.0167, 576.35], and the exchange rate in the fixed-foreign-savings closure lies in [0.00069, 28.61]. The benchmark value of both variables is 1.

The central region of the baseline closure is the interval in which the rate of return on capital is about 0.984–1.016. In the fixed-foreign-savings closure, it is the range in which the rate of return on capital and the exchange rate are each about 0.992–1.008. In the model “Baseline closure · saving response maintained” in Table SI11, 57 of the 210 outer regions were excluded by the price equations alone, and the rest were excluded for other reasons (for example, the output needed cannot be produced, or a residual cannot be 0).

**Choice of the price solution.** The price equations can have several positive solutions even when the rate of return on capital and the exchange rate are fixed. In some of them, output is negative in certain industries. Using the goods market conditions and the convexity of the function given by the output price in Eq. (S13a) minus the unit cost in Eq. (S12), we showed that the price of each good in an economic equilibrium is greater than or equal to the corresponding price in any other positive price solution. This is called the greatest positive price solution, and output and income were obtained with it.

**Uniqueness in the central region.** The 41 equations for 33 outputs and 8 institutional incomes can be reduced to equations in four variables once prices are given. The four variables are capital demand, the production tax revenue of the central government, the production tax revenue of local governments, and domestic real investment. We confirmed that the matrices needed are invertible in the central region and in the outer regions where this method was used. Therefore, output and income can be recovered from the four variables, and the solutions before and after the reduction correspond to each other.

In the baseline closure, the rate of return on capital is obtained so that capital demand and supply match. In the fixed-foreign-savings closure, the exchange rate is also obtained so that foreign savings equal the amount set. We used the range of the derivatives of the equations that represent these conditions to show that there is at most one solution for the same transfer in the central region.

**Residuals and numerical tolerance.** The residual of the “Other” goods market equation, 4.20 won, divided by the average benchmark output of the 33 industries, about 138.1 trillion won, is about $3.04 \times 10^{-14}$. This ratio is smaller than the tolerance of $10^{-6}$ in SI2.3. In the four cases in which the transfer is set to 0 and 10 trillion won in the two models that maintain the saving response, most of the residual was explained by the differences between the receipts and payments of the accounts in the stored SAM (Section 3.2 of the main text).

**Scope of checking.** We used the stored coefficients and interval data, without the original certification functions, to check again the existence of solutions, the exclusion of the outer regions, the uniqueness in the central region, and the sign of the residual of the omitted equation. Some functions were shared between the checking procedures. In addition, 30 items that check the invertibility of the matrices in the two models that maintain the saving response were reimplemented with reference to the original code. The independence of the check is thus limited.

## SI3.4. Can the computation chain reproduce the solution of the full model in new cases?

We applied the computation chain in SI3.1 to 56 new cases. It reproduced the solution of the full model even when the recipients and amount of the transfer differed or when changes in productivity and world prices changed the coefficients of the price equations.

The changes in investment, consumption, and other indicators were first obtained with the computation chain. We then fixed these predicted values and solved the full model separately, starting from the benchmark equilibrium of each case. A case passed if both solutions met the criteria in SI2.3 and the difference between the two values was within the tolerance set in advance for every indicator.

**Table SI12. Composition of the 56 new cases and prediction results of the computation chain (number of cases)**

| Group and change | Cases | Baseline closure | Fixed foreign savings | Passed with first prediction | Passed after refined search |
| --- | --- | --- | --- | --- | --- |
| First · recipients, financing source, or amount of the transfer | 24 | 18 | 6 | 22 | 2 |
| First · increase in government consumption | 6 | 4 | 2 | 6 | 0 |
| First · production tax rates of all industries | 6 | 4 | 2 | 6 | 0 |
| Subtotal of the first group | 36 | 26 | 10 | 34 | 2 |
| Second · productivity | 6 | 5 | 1 | 6 | 0 |
| Second · world prices | 6 | 5 | 1 | 6 | 0 |
| Second · production tax rates of all or some industries | 4 | 3 | 1 | 4 | 0 |
| Second · several conditions changed together | 4 | 3 | 1 | 4 | 0 |
| Subtotal of the second group | 20 | 16 | 4 | 20 | 0 |
| Total | 56 | 42 | 14 | 54 | 2 |

Note: The benchmark SAM and the comparison SAM were each used in 18 cases in the first group and in 10 cases in the second group. In the first group, the elasticity of factor substitution and the elasticity of export transformation were combined in four ways. The recipients of the transfer are enterprises and the five household quintiles, and the transfer is 1–80 trillion won.

The row “Total” in Table SI12 shows that 54 cases passed with the first prediction. The 2 cases that “passed after refined search” are both in the row “recipients, financing source, or amount of the transfer.” In both cases, foreign savings were fixed, and the central government transferred 80 trillion won.

When foreign savings are fixed, we first need to find the rate of return on capital at which capital demand and supply match at a given exchange rate. In the two cases, this value was not found in the initial search, and thus no prediction was obtained. Before solving the full model, we narrowed the search steps for the rate of return on capital, found a point where demand is larger than supply and a point where it is smaller, and obtained the value between them at which the market clears. The equations and tolerances were kept the same.

Fig. 6(a) of the main text shows the two cases as open diamonds. In case 8, the transfer goes to Q1 households in the comparison SAM, and in case 12 it goes to Q2 households in the benchmark SAM. The height of each point is the largest of the ratios obtained by dividing the absolute difference between the two calculated values by the tolerance for each indicator. In case 8, the two calculated values of the change in exports differed by about 171 won. Dividing this difference by the tolerance of 1 million won gives 0.000171, the largest error ratio among the 17 indicators.

Case 2 in Fig. 6(b), in which productivity is changed, had the largest error ratio among the 56 cases. The difference between the changes in exports obtained by the two methods was about 259 won, or about 0.026% of the tolerance of 1 million won. When the differences in all variables, including prices and output, were divided by their benchmark sizes and compared, the largest difference was 0.12% of the tolerance or less.

The indicators compared in Fig. 6 are domestic real investment, foreign savings, exports, the real consumption of the five quintiles, the savings of the eight institutions, and the rate of change of the rate of return on capital. The exchange rate is added in the second group, and 972 comparisons were made in total ($36 \times 17 + 20 \times 18$). The exchange rate in the first group was checked separately. The tolerance is 1 million won for amounts, $10^{-6}$ percentage points for the rate of change of the rate of return on capital, and $10^{-8}$ each for the exchange rate and for the difference in each variable divided by its benchmark size.

The reproduction of the calculations was confirmed in the 56 cases in which the classification of active commodities and exporting industries was maintained. The global uniqueness of the equilibrium was certified for the four models in Table SI11, with the “Other” goods market equation omitted and the transfer limited to 0–10 trillion won.

### SI3.5. Why do the contributions of paths differ for the same change in investment?

Domestic real investment fell by 8.755 trillion won when the central government transferred 10 trillion won to Q1 households. Let P1 be the path from the income of Q1 households through the rate of return on capital and enterprise income to investment. The contribution assigned to P1 was +0.409 trillion won when the “Other” goods market equation was omitted from the solution and −0.726 trillion won when the real estate goods market equation was omitted (Fig. 7 of the main text).

The fall in investment is the same, so why did the contribution of the same path change sign? We first examine how the contributions by stage change with the way variables are grouped. Then, with the grouping of variables unchanged, the omitted equation or the form of the equations is changed to compare the contribution of P1.

## How do the contributions by stage change with the way variables are grouped?

We approximated the change in investment with the slopes at the benchmark equilibrium. A group of variables that are solved together is called a block. The “Other” goods market equation was omitted, and the variables were grouped in two ways, as in Table SI13.

**Table SI13. Variables solved together and the meaning of one stage in the two partitions**

| Partition | Variables solved together | Meaning of one stage |
| --- | --- | --- |
| Income-feedback partition | ① 67 variables: prices, rate of return on capital, and outputs ② 8 institutional incomes | Transmission between the market and institutional income |
| Market partition | ① 33 prices ② 34 variables: outputs and rate of return on capital ③ 8 institutional incomes | Transmission between prices and quantities is also one stage |

Stage 0 is the response obtained within each block while the variables of the other blocks are kept at their benchmark values. The stage increases by one each time the response of one block is transmitted to another. Prices and outputs are obtained together in the income-feedback partition. In the market partition, transmission between prices and outputs is also counted as one stage.

**Table SI14. Contributions by stage and total change in domestic real investment in the two partitions (trillion won)**

| Item | Income-feedback partition | Market partition |
| --- | --- | --- |
| Direct effect (other variables fixed at benchmark values) | −10.000 | −10.000 |
| Stage 0 | −0.456 | +0.447 |
| Stage 1 | −0.361 | −2.904 |
| Stage 2 | +2.077 | +3.354 |
| Stage 3 | −0.497 | +0.541 |
| Sum of stages 0–3 | +0.762 | +1.439 |
| Sum from stage 4 onward | +0.483 | −0.193 |
| Total linear endogenous contribution | +1.245476 | +1.245476 |
| Linear prediction (direct effect + total linear endogenous contribution) | −8.754524 | −8.754524 |
| Nonlinear residual (full solution − linear prediction) | −0.000831 | −0.000831 |
| Change in domestic real investment in the full model | −8.755355 | −8.755355 |

Note: Tables SI13–SI15 are results for the benchmark SAM and the baseline closure with the “Other” goods market equation omitted. The sum from stage 4 onward is the total linear endogenous contribution minus the sum of stages 0–3. Unrounded values were used in the calculation.

Table SI14 shows that the contribution of stage 0 is −0.456 trillion won in the income-feedback partition and +0.447 trillion won in the market partition. This is because the responses between prices and outputs are reflected in later stages when the two are grouped separately. However, the contributions of all stages add up to +1.245476 trillion won in both cases.

Adding the direct effect of −10 trillion won gives a linear prediction of −8.754524 trillion won. Subtracting this prediction from the actual change in investment gives a nonlinear residual of −0.000831 trillion won.

**Table SI15. Sum of the contributions by stage and accuracy of the linear approximation**

| Item checked | Criterion | Result in the base case |
| --- | --- | --- |
| Residual of the expanded equations | Within $10^{-3}$ million won after the institutional income equations are written out | Benchmark $3.3×10^{-6}$, policy $1.8×10^{-7}$ million won |
| Comparison after eliminating the income equations | Relative difference between Eq. (S18) and the derivatives of the original model $\leq 10^{-8}$ | $1.7×10^{-11}$ |
| Convergence of the sum over stages | Spectral radius of the transmission matrix $\rho(B) < 1$ | Income feedback 0.483, market 0.338 |
| Reconstruction of the linear response | Relative difference from the linear solution obtained directly $\leq 10^{-8}$ | Income feedback $2.5×10^{-14}$, market $2.3×10^{-14}$ |
| Check of the overall total | Error including the nonlinear residual $\leq 10^{-9}$ trillion won | $10^{-9}$ trillion won or less in both partitions |
| Change of units | Relative difference in contributions after rescaling by $10^{-4}$–$10^{4} \leq 10^{-6}$ | Within tolerance |
| Accuracy of the linear approximation | Relative error based on the change in the full model | Investment 0.0095%, Q1 consumption 0.098%, exports 0.375% |

Note: The classification of active commodities and exporting industries is the same as in the benchmark year. The tolerance is 0.01 trillion won for amounts and 0.01 percentage points for the rate of change of the rate of return on capital, each plus 1% of the absolute value of the actual change. In the base case, it was set after the results were obtained. In the test in which the transfer was changed to 0, 1, 5, 10, 20, and 40 trillion won, it was set in advance.

Table SI15 shows that the sum of the responses by stage agreed within numerical tolerance with the linear solution obtained directly in both partitions. The approximation error of domestic real investment for the 10 trillion won transfer was 0.0095% of the actual change. In the test with different transfers, only the error of exports for the 40 trillion won transfer, 0.218 trillion won, exceeded its tolerance of 0.155 trillion won.

## Where does the sign of the contribution of P1 change?

The contribution of stage 2 is +2.077 trillion won in the income-feedback partition in Table SI14. This is the sum of the contributions of several paths that pass between blocks twice. One of them is P1.

Income of Q1 households → Rate of return on capital → Enterprise income → Domestic real investment

The change in the income of Q1 households is transmitted to the market, and the change in the rate of return on capital is transmitted back to enterprise income, which makes two stages. The last arrow is the calculation that converts the change in enterprise income into a contribution to investment.

In Table SI16(a), ① is the initial response of the income of Q1 households, and ②, ③, and ④ correspond to the three arrows in order.

**Table SI16. Calculation of path P1 and the difference in its contribution by omitted goods market equation**

(a) The four factors when the “Other” goods market equation is omitted

| Order of calculation | Factor value | How it is obtained | Cumulative result |
|---|---|---|---|
| ① Initial response of Q1 income | +10.1020 trillion won | The transfer is reflected in the 8 income equations, and the payments and receipts between institutions are calculated together (S14). | Q1 income +10.102 trillion won |
| ② Response of the rate of return on capital per 1 trillion won of Q1 income | +0.000526219 index/trillion won | The 67 equations on the market side are solved with other institutional incomes fixed (S21a, S21b). | Index of the rate of return on capital +0.00532 |
| ③ Response of enterprise income per unit of the index of the rate of return on capital | +243.595 trillion won/index | The 8 income equations are solved, reflecting the allocation of capital income to enterprises and the payments between institutions (S14). | Enterprise income +1.295 trillion won |
| ④ Response of domestic real investment per 1 trillion won of enterprise income | +0.315774 trillion won/trillion won | The ratio at which the savings and external payments of enterprises are reflected in investment funds is obtained (S21). | Domestic real investment +0.409 trillion won |

Note: The rate of return on capital is an index with a benchmark value of 1. In ③, the share of capital income allocated to enterprises is 352.707/458.413. ④ is the sum of the savings and external payments of enterprises divided by their total receipts when the benchmark investment price index is 1: $(147.304 + 24.055) \div 542.664 \approx 0.315774$.

The total receipts of Q1 households increased by 10.200 trillion won in the final equilibrium (Table SI6(a)). The increase before the market responses are reflected is 10.102 trillion won. To obtain the contribution of P1, this value is multiplied by ②, ③, and ④ in turn.

$$10.1020 \times 0.000526219 \times 243.595 \times 0.315774 \approx +0.409 \text{ trillion won}$$

(b) Cases in which only the omitted goods market equation is changed in the income-feedback partition

| Omitted goods market equation | ② Response of the rate of return on capital (index/trillion won) | P1 contribution (trillion won) | Remaining endogenous contribution (trillion won) | Total linear endogenous contribution (trillion won) | Final change in investment (trillion won) |
|---|---|---|---|---|---|
| Other | +0.000526219 | +0.4089 | +0.8366 | +1.2455 | −8.755 |
| Real estate | −0.000934487 | −0.7261 | +1.9716 | +1.2455 | −8.755 |
| Education | +0.000632071 | +0.4912 | +0.7543 | +1.2455 | −8.755 |

Note: ② is the slope obtained with the income of other institutions fixed. In all three cases, the sum of the contributions by stage converges. The remaining endogenous contribution is the total linear endogenous contribution minus the contribution of P1. The final change in investment was obtained by solving the full model.

The rows “Other” and “Real estate” of Table SI16(b) show that the sign changes in ②, the response of the rate of return on capital. Factors ①, ③, and ④ are all positive, and each has the same value in both cases. Thus, the sign of ② determines the sign of P1’s contribution (the first arrow in Fig. 7(a) of the main text).

Why did the rate of return on capital move in opposite directions? When ② is obtained, only the income of Q1 households is increased, and the income of other institutions is fixed. Because the changes in the market are not reflected in the income of these institutions, the omitted market may not clear even when the remaining markets clear (Eq. (S22)).

An increase in Q1 income changes consumption demand and, through savings and external payments, the demand for investment goods. The real estate market is cleared when the “Other” equation is omitted, and the “Other” market is cleared when the real estate equation is omitted. Thus, output by industry and the amount of capital needed differ, and the rate of return on capital rose when the “Other” equation was omitted and fell when the real estate equation was omitted.

In the final equilibrium, which reflects the income of all institutions and the responses of the markets, the rate of return on capital rose by about 0.336% in both cases. When the omitted equation was changed from “Other” to real estate, the contribution of P1 fell by 1.1350 trillion won, and the remaining endogenous contribution increased by the same amount. Thus, the total linear endogenous contribution was the same.

“Other” omitted  $+0.4089 + 0.8366 = +1.2455$ trillion won

Real estate omitted  $-0.7261 + 1.9716 = +1.2455$ trillion won

### Which results are maintained when the omitted equation is changed?

In the baseline closure, there are 75 variables, and there are 76 equations when the “Other” goods market equation is included. One equation is omitted so that the numbers of equations and variables match. The choice of this equation is called the omission convention.

Of the 76 equations in Table SI17, the labor market equation and the capital market equation are not in the accounting relationship in Eq. (S22). When either equation was omitted, the ratio of the smallest to the largest singular value of the scaled Jacobian was below $10^{-9}$. We therefore treated the matrix as numerically singular and excluded these two cases from the decomposition. The policy equilibrium was the same within numerical tolerance under the remaining 74 conventions, and so was the total linear response.

**Table SI17. Convergence of the series and contribution of path P1 by omitted equation (income-feedback partition)**

| Omitted equation (one at a time) | Cases | Can be decomposed | Series converges | P1 defined | P1 defined and series converges | Range of $\rho(B)$ | Range of P1 contribution (trillion won) | Sign of P1 + / − / 0 |
|---|---|---|---|---|---|---|---|---|
| Goods market equations | 33 | 33 | 33 | 33 | 33 | 0.130–0.967 | −0.726 ~ +0.491 | 29 / 4 / 0 |
| Unit cost equations | 33 | 33 | 33 | 33 | 33 | 0.109–0.769 | −0.240 ~ +0.360 | 28 / 5 / 0 |
| Institutional income equations | 8 | 8 | 6 | 6 | 5 | 0.297–1.331 | +0.075 ~ +0.235 | 6 / 0 / 0 |
| Labor or capital market equation | 2 | 0 | — | — | — | — | — | — |
| Total | 76 | 74 | 72 | 72 | 71 | 0.109–1.331 | −0.726 ~ +0.491 | 63 / 9 / 0 |

Note: $\rho(B)$ is the spectral radius of the transmission matrix $B$. If $\rho(B) < 1$, the sum obtained by continuing to add the contributions by stage converges. The last two columns are results for the 72 cases in which P1 can be obtained, whether or not the series converges. Contributions with an absolute value of $10^{-12}$ trillion won or less were treated as 0.

Table SI17 shows that the series converges in 72 cases and P1 is defined in 72 cases. Why are there 71 cases that meet both conditions?

When the income equation of Q1 households or enterprises is omitted, that income is obtained together with the market variables, and thus P1 cannot be formed. When the income equation of enterprises or the central government is omitted, the sum over stages does not converge. The case in which the enterprise income equation is omitted belongs to both groups, and therefore three of the 74 cases are excluded. In the two cases in which the sum did not converge, the total response was obtained by solving the linear simultaneous equations directly.

Of the 71 cases that meet both conditions, the contribution of P1 was positive in 62 and negative in 9 (Fig. 7(b) of the main text). It was smallest, at −0.726 trillion won, when the real estate goods market equation was omitted and largest, at +0.491 trillion won, when the education goods market equation was omitted.

The × at the bottom of Fig. 7(b) of the main text is the case in which the central government income equation is omitted. P1 can be obtained in stage 2, but the sum over stages does not converge, and thus it is shown as a reference value. Table SI17 shows 63 positive cases because it includes this case.

When State A, in which the labor market clears as in SI3.1, was obtained under each of the 74 conventions, the fixed-price effect of −9.436 trillion won and the price-adjustment effect of +0.681 trillion won each agreed within $10^{-9}$ trillion won. Global uniqueness was certified for each transfer from 0 to 10 trillion won in the four models in Table SI11 that omit the “Other” goods market equation.

**How were the contributions by stage and of P1 obtained?**

Let $J$ be the matrix obtained by differentiating the 75 equations that remain when the “Other” goods market equation is omitted with respect to the endogenous variables at the benchmark equilibrium. The following matrix remains when the income responses obtained from the 8 institutional income equations are substituted into the 67 equations on the market side (“Comparison after eliminating the income equations” in Table SI15).

$$J_{market} - J_{market,income}\, J_{income}^{-1}\, J_{income,market} \tag{S18}$$

The terms of $J$ inside each block are collected to form the block diagonal matrix $D$, and we set $N = D - J$. $\Delta z$ is the policy change, and $F_z$ is the derivative of the residual equations with respect to the policy variable. If $D$ is invertible and the spectral radius $\rho(B)$ of the transmission matrix $B$ is less than 1, the total linear response can be obtained by adding up all the responses by stage, as in Eq. (S19).

$$\Delta x_{lin} = -J^{-1} F_z \Delta z = (I - B)^{-1} g = \sum_{k=0}^{\infty} B^k g,$$

$$B = D^{-1} N, \quad g = -D^{-1} F_z \Delta z \tag{S19}$$

When the initial response $g$ is transmitted between blocks once, it becomes $Bg$, and when it is transmitted twice, it becomes $B^2 g$. Eq. (S20) follows a path $w$ of stage $k$ from the right, keeping only the response of the variable concerned with $E_n$ and transmitting it to the next block with $B$. At the end, it is multiplied by the slope of the indicator of interest, $G_O$.

$$C_k(w) = G_O E_{n_k} B E_{n_{k-1}} \cdots B E_{n_0} g \tag{S20}$$

For P1, only the change in the income of Q1 households is kept from the initial response. After multiplying by $B$ once, only the response of the rate of return on capital is kept. After multiplying once more, only the response of enterprise income is kept. Multiplying this response by ④ in Table SI16(a) gives the contribution to investment.

① and ③ in Table SI16(a) are obtained by solving the 8 institutional income equations in Eq. (S14) together. ④ is obtained by putting the values for enterprises into the left equation in Eq. (S21). $s_h$ is the slope of own savings with respect to the income of institution $h$, $e_h$ is the share of external payments, and $P_I$ is the investment price index. The right equation is the stage 0 contribution of institution $h$.

$$\frac{\partial I}{\partial Y_h} = \frac{s_h + e_h}{P_I}, \quad C_0(h) = \frac{s_h + e_h}{P_I}\, g[Y_h] \tag{S21}$$

② is the sum of the effects of a change in the income of Q1 households $h$ on the rate of return on capital $r$ through consumption demand and investment demand. The two demands are shown separately in Eq. (S21a), and the equations on the market side are solved for each to obtain Eq. (S21b). $J_{\text{market}}$ is the matrix of derivatives of the market block, and $e_r$ is the unit vector that selects the rate of return on capital.

$$b_h = -\frac{\partial F_{market}}{\partial Y_h} = \sum_{\ell} b_h^{(\ell)} \tag{S21a}$$

$$B[r,h] = e_r^T J_{market}^{-1} b_h = \sum_{\ell} e_r^T J_{market}^{-1} b_h^{(\ell)} \tag{S21b}$$

Multiplying the two responses by ①, ③, and ④ divides the contribution of P1 by type of demand.

“Other” omitted  Consumption +0.48266  Investment −0.07376  Total about +0.409 trillion won

Real estate omitted  Consumption −1.13658  Investment +0.41043  Total about −0.726 trillion won

The contributions through consumption demand and through investment demand had opposite signs in both cases. The contribution through consumption demand, which has the larger absolute value, determined the sign of P1.

Eq. (S22) links the residuals of the unit cost equations, the goods market equations, and the institutional income equations. $Q_a$ is the output of industry $a$, $P_g$ is the domestic price of commodity $g$, and $j$ denotes institutions. This relationship holds within numerical tolerance with the stored coefficients.

$$\sum_a Q_a F_{cost,a} - \sum_g P_g F_{market,g} - \sum_j F_{income,j} = 0 \tag{S22}$$

Residuals can remain in the institutional income equations when the income of other institutions is fixed to obtain ②. According to Eq. (S22), even if the residuals of the unit cost equations and of the remaining goods market equations are all 0, a residual remains in the omitted goods market equation unless the sum of the residuals of the institutional income equations is 0.

The rate of increase in the output of the “Other” sector is about 172% in stage 0 when its goods market equation is omitted. However, it is about 0.17% both in the sum over all stages and in the solution of the full model. The number of stages does not mean the passage of time.

## How were the contributions of paths checked?

Each time the omitted equation was changed, the values obtained by repeating the decomposition from the beginning were compared with the values obtained by updating only the parts that differ from the calculation that omits the “Other” equation.

Here, $r_0$ and $r$ are the numbers of the originally omitted equation and the newly omitted equation, respectively. In the matrix of derivatives and the shock term of the 76 equations, the parts for equation $r$ are written $J[r,:]$ and $b[r]$. In the matrix of derivatives $J_0$ and the shock term $b_0$ of the benchmark convention, equation $r_0$ is put in the place of equation $r$. $e_r$ is the unit vector that selects the row to be replaced.

$$J_r = J_0 + e_r(J[r_0,:] - J[r,:]), \quad b_r = b_0 + e_r(b[r_0] - b[r])$$

The difference between the block diagonal matrices is written $D_r - D_0 = UV^{\mathrm{T}}$. The rank of the difference matrix is 1 when only equations on the market side are exchanged and 2 or less when an income variable is also moved to the market block. If $D_0$ is invertible, let $H_0 = D_0^{-1}$. If $I + V^{\mathrm{T}}H_0U$ is also invertible, $H_r = D_r^{-1}$ is obtained with the Sherman–Morrison–Woodbury formula.

$$H_r = H_0 - H_0U(I + V^{\mathrm{T}}H_0U)^{-1}V^{\mathrm{T}}H_0$$

Under the new convention, $B_r = I - H_rJ_r$ and $g_r = -H_rb_r$. The difference between the stage $k$ contributions under the two conventions is divided into the difference in the initial response and the difference in the transmission matrix. The contribution of each stage can be obtained even if the series does not converge.

$$G_O B_r^k (g_r - g_0) + G_O \sum_{j=0}^{k-1} B_r^{k-1-j} (B_r - B_0) B_0^j g_0$$

Let the four factors in Table SI16(a) be $q_1$, $q_2$, $q_3$, and $q_4$ in order. Only the second factor changes across the 66 cases in which a goods market equation or a unit cost equation is omitted. For example, the contribution of P1 changes as follows when the real estate equation is omitted instead of the “Other” equation.

Difference in P1 = $q_1$ × ($q_2$ under the new convention − $q_2$ under the benchmark convention) × $q_3$ × $q_4$

$10.1020 \times (-0.000934487 - 0.000526219) \times 243.595 \times 0.315774 \approx -1.135$ trillion won

In Table SI16(b) as well, $-0.7261 - 0.4089 = -1.1350$ trillion won. The method of obtaining income also changes when an institutional income equation is omitted. In the 72 cases in which P1 can be obtained, including these cases, the largest difference between the matrix update formula and the direct decomposition was $9.4 \times 10^{-16}$ trillion won. The largest difference in the contributions of stages 0–10 was $4.8 \times 10^{-13}$ trillion won.

The step size for central differences was $h_j = \varepsilon \times \max(|x_j|, 1)$. We used $\varepsilon = 10^{-5}$ for Tables SI14, SI15, and SI17 and for the P1 contributions in Table SI16(b). We used $\varepsilon = 10^{-6}$ for the four factors in Table SI16(a). With either step size, the contribution of P1 was +0.408900 trillion won to six decimal places when the “Other” goods market equation was omitted. For comparison in a different computing environment, the tolerances are $10^{-7}$ for the absolute difference, $10^{-6}$ for the relative difference, and $10^{-7}$ for the difference in the spectral radius.

### Does the contribution of a path change when the same equilibrium relationship is written with a different equation?

The solution of the two equations $x - y/2 = t$ and $y - x/2 = 0$ is $x = 4t/3$, $y = 2t/3$. The amounts transmitted to $y$ are $t/2$, $t/8$, $t/32$, … when the two variables are grouped separately, and their sum is $2t/3$. Adding half of the second equation to the first gives $3x/4 = t$. Then, even when the two variables are grouped separately, all of $y = 2t/3$ is obtained in the first transmission.

In our model, the demand for labor and capital equals the endowment of each in equilibrium, but it can differ in the intermediate calculation. We kept the grouping of variables and the omitted equation unchanged and changed only the equation for factor income. The contribution of P1 was +0.409 trillion won when factor income was obtained from factor demand and +0.655 trillion won when it was obtained from the endowments.

Therefore, +0.409 trillion won is the contribution assigned to P1 when the “Other” goods market equation is omitted, the income-feedback partition is applied, and factor income is obtained from factor demand. The model has to be solved again to see how much investment changes when this path is blocked.

In this way, the contributions by stage changed with the way variables are grouped, for the same change in investment. The contribution assigned to the same path also changed with the omitted equation and the form of the equations, even when the grouping of variables was unchanged.

When the contributions of paths are reported, it should be stated how the variables were grouped, which equation was omitted, and which equations were used to write the same economic relationships. It is also necessary to show how much the contributions change with these choices.

## SI3.6. Checking the calculated values and their interpretation with tables and equations

AI was used to reduce the time and cost of reviewing the interpretation of the calculated results. In the base case, the income changes, the transmission paths of the policy effect, and the data sources were divided among several AI agents, which gave the interpretation of each item with its basis. Code checked the numbers and units. An AI agent that had not taken part in the initial interpretation compared the interpretation with the calculated results, the definitions of the variables, and the data sources. The following two cases show how researchers can check the calculated values and their interpretation with the tables and equations, without AI (Fig. 3 of the main text).

### What do 1.295 trillion won and 0.409 trillion won each mean?

In the interpretation first given by an AI agent, the amount assigned to enterprise income through path P1 was 1.295 trillion won. This amount agreed with the calculated result and passed the numerical check. However, when the agent in charge of the review compared the equation and the units, it found that the two factors given at first could only give the change in the rate of return on capital. One factor was missing. It shows how much a change in the rate of return on capital affects enterprise income.

Let us check this directly in Table SI16(a). The column “Factor value” shows ①, the initial increase in Q1 income (trillion won), and ②, the response of the rate of return on capital per 1 trillion won of income (index/trillion won). When the two values are multiplied, the unit of trillion won cancels out, and the change in the index of the rate of return on capital remains. Multiplying this by ③ gives the amount assigned to enterprise income, and multiplying again by ④ gives the amount assigned to domestic real investment. The four factors were multiplied in order, following Eq. (S20), and the results were compared with the column “Cumulative result” in the table. Rounding was done only at the end of each line.

| | |
|---|---|
| ① × ② | $10.1020 \times 0.000526219 \approx +0.00532$ (change in the index) |
| ① × ② × ③ | $10.1020 \times 0.000526219 \times 243.595 \approx +1.295$ trillion won (amount for enterprise income) |
| ① × ② × ③ × ④ | $10.1020 \times 0.000526219 \times 243.595 \times 0.315774 \approx +0.409$ trillion won (amount for investment) |

Multiplying ①, ②, and ③ gives the amount assigned to enterprise income through P1 (1.295 trillion won). The change in total enterprise income is obtained by comparing the total receipts of enterprises from Eq. (S14) before and after the transfer.

Multiplying the four factors in Table SI16(a) gives P1’s contribution to domestic real investment (+0.409 trillion won). The row “Other” of Table SI16(b) shows that domestic real investment fell by 8.755 trillion won. The contribution assigned to P1 covered part of this fall.

① and ③ are obtained by solving the simultaneous equations in Eq. (S14), and ② by solving those in Eqs. (S21a) and (S21b). ④ is checked by putting the amounts in the note to Table SI16(a) into Eq. (S21). Because the benchmark investment price index is 1, $(147.304 + 24.055) \div 542.664 \approx 0.315774$.

In this case, the amount given by the AI agent was correct, but a factor was missing from its explanation of how the amount was obtained. This is why the equation and the units used to obtain a value have to be checked even when the calculated value agrees.

### Why did the net savings of Q1 households fall although their income increased?

The total receipts of Q1 households increased by 10.200 trillion won when the central government transferred 10 trillion won to them. However, their net savings fell by 4.189 trillion won. Let us examine whether this result agrees with the saving rule of the model and from which data the saving share used in this rule was obtained.

First, we obtain the difference between the policy equilibrium and the benchmark equilibrium in the row “Q1 net savings” of Table SI6(a).

$-32.594966 - (-28.405490) = -4.189476$ trillion won

Next, we obtain the increase in the row “Q1 total receipts” of the same table and apply the saving rule given after Eq. (S15).

$(-28.405490 \div 69.158) \times (79.358 - 69.158) \approx -4.189$ trillion won

The fall in net savings obtained by the two methods is the same to three decimal places, 4.189 trillion won. In Eq. (S9), net savings are total receipts minus consumption and other payments. Therefore, this amount alone does not show how much more the households borrowed.

Then, how was the saving share of Q1 households obtained? The row “Q1” of Table SI4(b) shows the net savings and total receipts in the benchmark SAM. The net savings divided by the total receipts give the average saving share of −0.411 (Table SI5). Table SI1 and SI1.2 show how the two amounts were constructed. The quintile allocation shares of income and payments were obtained from the Survey of Household Finances and Living Conditions, and consumption was divided among the quintiles with the Household Income and Expenditure Survey and other data.

The baseline model assumes that the average saving share in the benchmark year obtained in this way applies equally to additional income. For this reason, the net savings of Q1 households fell although their income increased. The regression analysis in Table SI10(a) treated Q1 and Q2 together. Therefore, we need to estimate separately how much net savings actually change when the income of Q1 households increases.

The two cases above show that, to explain a calculated result, we have to check the equation and units used to obtain the value, the source of the coefficients, and the assumptions of the model. Researchers can follow the computation chain to check this basis and review the conditions under which the explanation of the result holds.